\documentclass[10pt,letterpaper]{article}
\usepackage[T1]{fontenc}
\usepackage{lmodern}
\usepackage[margin=1in]{geometry}
\usepackage{microtype}
\usepackage{mathtools}
\usepackage{amssymb}
\usepackage{graphicx}
\graphicspath{{./}{Fig/}}
\usepackage{empheq}
\usepackage{booktabs}
\usepackage{array}
\usepackage[font=small,labelfont=bf]{caption}
\usepackage[numbers,sort&compress]{natbib}
\usepackage[hidelinks]{hyperref}
\usepackage[capitalize,nameinlink]{cleveref}
\numberwithin{equation}{section}
\makeatletter
\renewcommand{\section}{\@startsection{section}{1}{\z@}{-3.5ex \@plus -1ex \@minus -.2ex}{2.3ex \@plus .2ex}{\normalfont\Large\bfseries\raggedright}}
\renewcommand{\subsection}{\@startsection{subsection}{2}{\z@}{-3.25ex \@plus -1ex \@minus -.2ex}{1.5ex \@plus .2ex}{\normalfont\large\bfseries\raggedright}}
\makeatother

\crefname{section}{section}{sections}
\crefname{subsection}{subsection}{subsections}
\Crefname{section}{Section}{Sections}
\Crefname{subsection}{Subsection}{Subsections}
\Crefname{figure}{Figure}{Figures}
\crefname{appendix}{Appendix}{Appendices}
\Crefname{appendix}{Appendix}{Appendices}
\crefformat{equation}{#2(#1)#3}
\crefrangeformat{equation}{#3(#1)#4--#5(#2)#6}
\crefmultiformat{equation}{#2(#1)#3}{ and #2(#1)#3}{, #2(#1)#3}{, and #2(#1)#3}
\Crefformat{equation}{#2Equation~(#1)#3}
\Crefrangeformat{equation}{Equations~#3(#1)#4--#5(#2)#6}
\Crefmultiformat{equation}{Equations~#2(#1)#3}{ and #2(#1)#3}{, #2(#1)#3}{, and #2(#1)#3}

\hypersetup{
  pdftitle={Multiscale models for polar auxin transport in plants. Part 2. With-the-flux transport},
  pdfauthor={A. Farman, A. T. Dawes, and B. J. Walker}
}

\begin{document}

\begin{center}
\hrule
\vspace{14pt}
{\Large\bfseries Multiscale models for polar auxin transport in plants.\\[2pt] Part 2. With-the-flux transport\par}
\vspace{12pt}
\hrule
\vspace{14pt}
{\large Alexis Farman$^{1}$*\hspace{9pt}$\bullet$\hspace{9pt}Adriana T. Dawes$^{2}$\hspace{9pt}$\bullet$\hspace{9pt}Benjamin J. Walker$^{1}$\par}
\vspace{10pt}
$^{1}$Department of Mathematics, University College London, London WC1H 0AY, UK\par
\vspace{10pt}
$^{2}$Department of Mathematics and Department of Molecular Genetics,\\ The Ohio State University, Columbus, OH 43210, USA\par
\vspace{10pt}
{\small\ttfamily *alexis.farman.23@ucl.ac.uk\par}
\end{center}
\vspace{6pt}

\begin{abstract}
Auxin, a hormone that guides plant development, is pumped out of cells by PIN proteins, whose position on the membrane sets the direction of transport and is itself regulated by auxin. This second part of a two-part study considers the with-the-flux hypothesis, where each membrane recruits PIN proportionally to the outgoing auxin flux. Transport then reinforces itself into polarised channels, in which every cell places PIN on the membrane facing the direction of transport and almost none on the opposite membrane. Here, in Part 2, we combine direct lattice analysis with a systematic discrete-to-continuum reduction, complementing our analysis of the up-the-gradient hypothesis in Part 1. With-the-flux feedback creates an auxin threshold that separates weak, diffusive transport below it from self-sustained directed transport above it. Once polarity develops, transport can remain steady, form circulating pulses, or repeatedly reverse, depending on the conditions imposed at the boundaries of the domain. Our multiple-scales analysis identifies which parts of this behaviour admit a continuum description, which require independent PIN dynamics, and which retain essential cell-scale structure.
\end{abstract}

\begin{quote}

\end{quote}

\section{Introduction}
\label{sec:introduction}

Auxin is a plant hormone whose role in development depends largely on how it is distributed in space. Auxin maxima, gradients, and transport channels take part in processes as varied as organ initiation, branching, vascular patterning, and tropic growth \cite{woodward2005auxin}. These distributions arise in part from polar transport between cells, carried out by membrane transporter proteins called PINs. In turn, where PINs sit on the cell membrane depends on the auxin around them \cite{cieslak2022computational,adamowski2015pin}. This feedback between auxin transport and PIN polarity can amplify small differences between neighbouring cells into ordered patterns that span a whole tissue. A central question for models of polar auxin transport is therefore how such cell-level transport rules create and maintain patterns on the scale of the tissue.

\begin{figure}[h!]
    \centering
    \includegraphics[width=\linewidth]{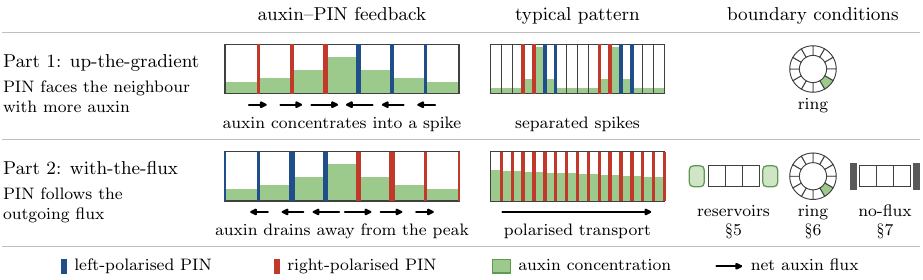}%
    \caption{\textbf{Part 1 and Part 2 differ in what recruits PIN.} In Part 1, where we investigate the up-the-gradient mechanism, PIN is recruited by the auxin concentration of the neighbouring cell, so auxin peaks grow into separated spikes, which we studied on a periodic ring. In Part 2, where we investigate the with-the-flux mechanism, PIN is recruited by the outgoing auxin flux, so auxin drains away from a peak and is typically transported in one direction through the tissue. The boundaries then influence the dynamics, so we compare three settings: fixed reservoir concentrations, a periodic ring, and no-flux boundaries. Thicker bars represent more PIN.}
    \label{fig:two_parts}
\end{figure}

Mathematical models of this feedback are often discrete compartmental systems: each cell has its own auxin concentration and membrane PIN variables, and auxin moves across the interfaces between neighbouring cells. Two main hypotheses have been proposed for how PIN polarity is regulated. In \emph{up-the-gradient} models, the subject of Part 1, cells place more PIN on the membranes facing neighbours with higher auxin concentration; in \emph{with-the-flux} models, the subject of this paper, PIN allocation is set by the outgoing auxin flux instead (\cref{fig:two_parts}). Up-the-gradient feedback typically produces separated auxin maxima \cite{jonsson2006auxin,smith2006plausible,bayer2009integration}, whereas with-the-flux feedback is associated with polarised transport channels \cite{mitchison1980model,stoma2008flux,bayer2009integration}. Each hypothesis matches observations in a different context. In the epidermis of the shoot apex, PIN points towards the auxin maxima that initiate new organs \cite{reinhardt2003regulation,heisler2005patterns}, and up-the-gradient models reproduce the resulting arrangement of organs (phyllotaxis) \cite{jonsson2006auxin,smith2006plausible}. In the tissue beneath these maxima, PIN instead points away from them, along the strands that become veins \cite{heisler2005patterns,scarpella2006control}, as with-the-flux feedback predicts, and Bayer et al.~\cite{bayer2009integration} combined both rules to model the two processes together. In both Parts, we aim to understand how local auxin--PIN feedback rules produce and sustain organised patterns, and how these patterns can be described on both the cellular and the tissue scale.

With-the-flux feedback formalises the canalisation hypothesis \cite{sachs1969polarity,sachs1981control}: a flux of auxin through a cell enhances the capacity of the cell to transport auxin in the same direction, so that an initially diffuse flow concentrates into narrow, strongly polarised files of cells that are precursors of veins. Models of with-the-flux feedback, beginning with those of Mitchison \cite{mitchison1980model,mitchison1981polar} and developed for leaf venation and the shoot apex \cite{rolland2005reviewing,feugier2005models,fujita2006pattern,stoma2008flux,bayer2009integration}, produce canals that connect sources of auxin to its sinks. Experiments show that auxin itself regulates PIN polarity in a manner consistent with with-the-flux feedback \cite{sauer2006canalization}. In these models the canals carry auxin in a definite direction, from where it enters the tissue to where it leaves. The boundaries of a tissue therefore influence the dynamics of its canals. In Part 1, by contrast, up-the-gradient patterns arose from a local instability, and the boundaries played only a secondary role.

Relating cell-level rules to tissue-scale patterns is inherently a multiscale problem. Polarity rules act at single cell interfaces, but the patterns that matter biologically typically span many cells. Since a cell is much smaller than the tissue, it can be desirable to seek a coarse-grained description. The relevant length and timescales, however, can change as a pattern develops, and can differ from one part of the tissue to another. For instance, smooth variations on the tissue scale can sharpen into polarity reversals and fronts only a few cells wide. Further, transport can carry auxin across the tissue much faster than diffusion, and the scales that govern the dynamics near an auxin threshold of polarisation differ from those away from it. A reduced model that is tailored to one stage of the dynamics, or one region of the tissue, can therefore stop being valid when the dominant length or timescale changes. This leads to the central question underlying this two-part study: how do local auxin--PIN feedback rules create and maintain organised patterns across cellular, tissue, and dynamical scales, and what effects must an accurate description retain in each regime?

Discrete and continuum models offer two complementary routes to this question. Discrete models keep the cellular structure and each PIN population explicitly, so they are well suited to behaviour that stays tied to the cell scale. They can, however, be hard to analyse, because auxin transport is coupled to reallocating PIN populations, which can lead to a large nonlinear system of equations. Simulations and bifurcation analysis of several discrete auxin transport models have uncovered rich behaviour, such as multistability and travelling waves \cite{draelants2013numerical,bakker2022scaling}. For flux-based models, Walker et al.~\cite{walker2013flux} showed that the same allocation rule gives canalised or diffuse PIN patterns, depending on the geometry and the boundary conditions. Farcot and Yuan~\cite{farcot2013} characterised the uniform steady states of such models and showed that flux-based transport alone can drive spontaneous auxin oscillations in a file of cells. Continuum models instead describe auxin and polarity on the tissue scale. They give access to the tools of nonlinear partial differential equations (PDEs) and asymptotic analysis, and extend naturally to growing or deforming tissues. Continuum, homogenised and graph-limit models of auxin transport have also been derived from several different mechanisms, including models of leaf venation \cite{chavarria2010homogenization,haskovec2019auxin}. These approaches focus on different aspects of the biology, but together they point to a wider open problem. When pattern formation passes between tissue-scale and cell-scale regimes, it is not clear in advance which features of the discrete dynamics survive coarse-graining and which depend on the cellular detail.

PIN localisation brings a second separation of scales. PIN proteins move between pools inside the cell and on the membrane, and can relocate when their surroundings change \cite{adamowski2015pin,geldner2001auxin}. If this redistribution is fast compared with changes in the auxin pattern, the membrane PIN populations can sometimes be replaced by their quasi-steady values, which greatly reduces the complexity of the model. Several auxin transport models have in effect imposed quasi-steady PIN dynamics \cite{smith2006plausible,bayer2009integration}. This quasi-steady-state approximation (QSSA) is, however, an assumption about timescales; it does not follow from coarse-graining alone. In Part 1 we found that, for up-the-gradient transport, the QSSA captures the structure of the pattern, but not how many spikes first form in that pattern, or when \cite{paper1}. For with-the-flux feedback, PIN responds to a flux that itself depends on PIN, so that its quasi-steady allocation is defined only implicitly, and whether it can replace the PIN dynamics is not obvious. Deciding when the PIN dynamics can be removed without changing the behaviour of interest is therefore part of the same multiscale question.

In this Part, we turn to a minimal one-dimensional model of with-the-flux transport: the model of Part~1, with PIN now recruited by the outgoing flux. We pose three questions analogous to those in Part~1. First, how does with-the-flux feedback organise auxin transport, and which structures appear on the tissue scale and which on the cell scale? Second, which of these structures can a coarse-grained tissue-scale description capture, and which still depend on the cellular lattice? Third, when can the PIN dynamics be removed without substantially changing the auxin dynamics? Because polarised transport has a direction, a fourth question arises that had no counterpart in Part~1, where a periodic domain sufficed: how do the boundaries of the tissue, through which auxin enters or leaves, affect the description?

To address these questions, we combine direct analysis of the discrete system with continuum reductions obtained from it by the discrete method of multiple scales \cite{Hoppensteadt1977,HallLustri2016,Agostinelli2026}, a method already used to coarse-grain pattern formation on cellular lattices \cite{ODeaKing2011}. After introducing the model in \cref{discrete_model}, we show in \cref{sec:outer_dms_independent} that, away from an auxin threshold, the reduction gives scalar continuum equations for auxin alone, diffusive below this threshold and advective above it. Near this threshold, we derive a coupled auxin--PIN system that connects these two regimes. These smooth descriptions fail where PIN polarity switches direction (\cref{sec:polarity}) and at the boundaries of the tissue, so we return to the lattice there. The boundary conditions of the continuum equations are then derived from the discrete problem rather than imposed \cite{Agostinelli2026}. We then study the dynamics in three settings that differ only at the boundaries of the tissue, shown in \cref{fig:two_parts}: fixed auxin concentrations (\cref{sec:dirichlet}), a periodic ring (\cref{sec:periodic_discrete_comparison}) and impermeable walls (\cref{sec:noflux}). This allows us to identify not only what survives coarse-graining, but also how the boundary conditions change which reduced description is appropriate, and where the PIN dynamics must be retained. Finally, \cref{sec:summary} summarises our findings, and \cref{discussion} discusses their implications in the context of the broader literature and compares them with those of Part 1 \cite{paper1}.

\section{A minimal discrete model of with-the-flux transport}
\label{discrete_model}

To directly compare with-the-flux and up-the-gradient mechanisms for auxin polarisation, we use the minimal discrete model of Part 1 \cite{paper1}, with one change: free PIN is recruited to a membrane according to the auxin flux through it, rather than the auxin concentration of the neighbouring cell.

\subsection{Discrete model development}

\begin{figure}[!ht]
    \centering
    \includegraphics[width=\linewidth]{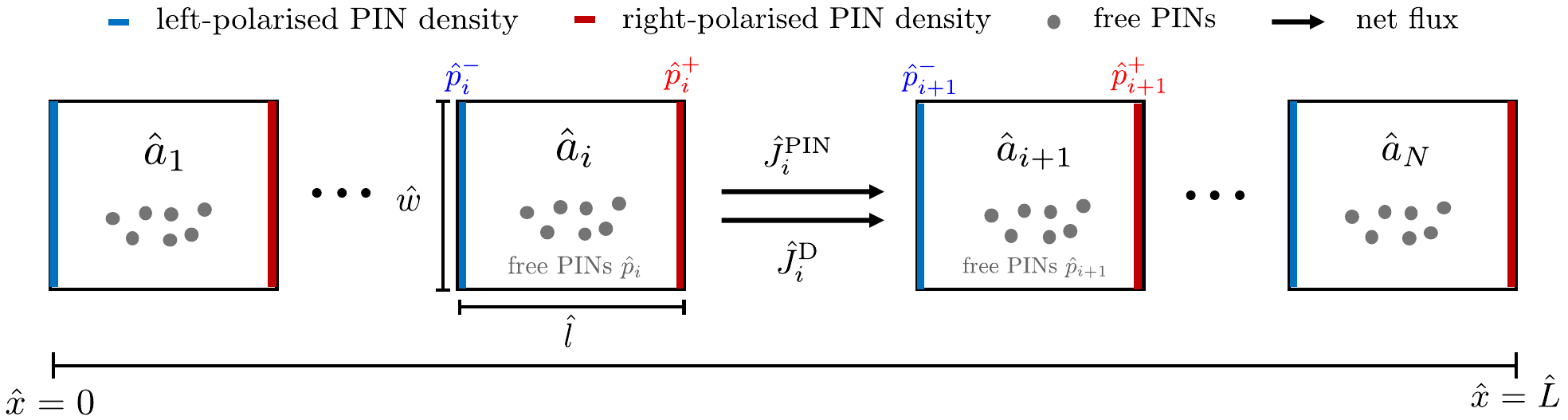}%
\caption{\textbf{Schematic of the discrete model.} Cells of length $\hat l$ and width $\hat w$ form a file of length $\hat L$. Cell $i$ contains auxin $\hat a_i$, free PIN $\hat p_i$, and membrane-bound PIN $\hat p_i^\pm$. Auxin crosses each interface through diffusive and PIN-mediated fluxes. Under the with-the-flux hypothesis, recruitment to each membrane is proportional to the outward net flux.}
\label{fig:discrete_model_schematic}
\end{figure}

Consider a one-dimensional file of $N$ cells, with index $i\in\{1,\ldots,N\}$, illustrated in \cref{fig:discrete_model_schematic}. Each cell $i$ carries four state variables: the auxin concentration $\hat{a}_i$, the allocated PINs $\hat{p}^{+}_i$ and $\hat{p}^{-}_i$ on the membranes facing cells $i+1$ and $i-1$, respectively, and the cytosolic free-PIN pool $\hat{p}_i$. We assume that the total PIN content $\hat{P} = \hat{p}_i+\hat{p}^{+}_i+\hat{p}^{-}_i$ is fixed in time and uniform across cells. Therefore, PINs cycle between the cytosolic pool and the two membranes without production or degradation, providing a minimal representation of the rapid intracellular cycling and relocalisation of PIN proteins observed experimentally \cite{geldner2001auxin,adamowski2015pin}.
We further assume that all intercellular auxin transport is captured by the effective transport laws introduced below, so we do not include the extracellular space as a separate compartment. The net auxin flux $\hat J_{i}$ from cell $i$ to cell $i+1$ is decomposed into a \textit{diffusive} component $\hat J^D$, representing passive and non-polar carrier-mediated transport, and an \textit{active} component $\hat J^\text{PIN}$ representing efflux mediated by polarly localised PIN:
\begin{equation}
\hat J_i^D=-\frac{\hat D}{\hat l}(\hat a_{i+1}-\hat a_i),
\qquad
\hat J_i^{\mathrm{PIN}}=\hat\nu(\hat p_i^+\hat a_i-\hat p_{i+1}^-\hat a_{i+1}).
\label{eq:dimensional_fluxes}
\end{equation}
Here, $\hat D$ represents passive and non-polar carrier-mediated transport, and $\hat\nu\hat P$ is the maximal effective PIN-mediated transport velocity. For cells of length $\hat l$, conservation of auxin gives
\begin{equation}\label{dimode}
   \hat{l}\frac{\mathrm{d} \hat{a}_i}{\mathrm{d} \hat{t}}= \hat{J}_{i-1} - \hat{J} _i = \frac{\hat{D}}{\hat{l}} (\hat{a}_{i-1} - 2 \hat{a}_i + \hat{a}_{i+1}) + \hat{\nu} (\hat{p}_{i-1}^+ \hat{a}_{i-1} -(\hat{p}_i^+ +\hat{p}_i^-) \hat{a}_i + \hat{p}_{i+1}^- \hat{a}_{i+1}).
\end{equation}
The auxin governing equation \eqref{dimode} is coupled to the PIN allocation and deallocation dynamics. Only these PIN dynamics differ from Part 1. Under the with-the-flux hypothesis \cite{rolland2005reviewing, stoma2008flux}, free PIN is recruited to a membrane only while auxin flows out through it, at a rate that increases with this outward flux. Membrane PIN returns to the free pool at a fixed rate $\hat\delta$. We assume linear with-the-flux recruitment: free PIN in cell $i$ is allocated to the membrane facing cell $i+1$ at the rate $\hat\gamma[\hat J_i]_+$, and to the membrane facing cell $i-1$ at the rate $\hat\gamma[-\hat J_{i-1}]_+$, where $[z]_+\coloneqq \max(z,0)$. With the free PIN $\hat p_i=\hat P-\hat p_i^+-\hat p_i^-$, the PIN equations are
\begin{equation}\label{PIN2}
    \frac{\mathrm d\hat p_i^+}{\mathrm d\hat t}=\hat\gamma\,[\hat J_i]_+\big(\hat P-\hat p_i^+-\hat p_i^-\big)-\hat\delta\hat p_i^+,\qquad
    \frac{\mathrm d\hat p_i^-}{\mathrm d\hat t}=\hat\gamma\,[-\hat J_{i-1}]_+\big(\hat P-\hat p_i^+-\hat p_i^-\big)-\hat\delta\hat p_i^- .
\end{equation}
Because recruitment to each membrane depends on the sign of the flux through it, the model is not smooth at $\hat J_i=0$. We close the model by prescribing initial conditions $\hat a_i(0)$ and $\hat p_i^\pm(0)$, and by imposing boundary conditions. These differ between the settings we consider: fixed auxin concentration (\cref{sec:dirichlet}), a periodic ring (\cref{sec:periodic_discrete_comparison}) and impermeable walls (\cref{sec:noflux}).

\subsection{Nondimensionalisation and parameter values}
\label{nondimensionalisation}

We nondimensionalise as in Part~1. Let $\hat L=N\hat l$ be the tissue length and $\hat A$ a characteristic auxin concentration. Using the macroscopic diffusive timescale $\hat T=\hat L^2/\hat D$ and the flux scale $\hat D\hat A/\hat l$, we set
\begin{equation}\label{nd_scalings}
    \hat t=\hat T\,t,\qquad \hat a_i=\hat A\,a_i,\qquad \hat p_i^\pm=\hat P\,p_i^\pm,\qquad \hat J_i=\frac{\hat D\hat A}{\hat l}\,J_i,\qquad \epsilon=\frac{\hat l}{\hat L}=\frac1N\ll1 .
\end{equation}
Substituting \eqref{nd_scalings} into \eqref{eq:dimensional_fluxes}, \eqref{dimode}, and \eqref{PIN2} gives the dimensionless system used throughout the study,
\begin{subequations}\label{eq:nd_system}
\begin{align}
    J_i &= a_i-a_{i+1}+\operatorname{Pe}\left(p_i^+a_i-p_{i+1}^-a_{i+1}\right), \label{eq:nd_flux} \\
    \epsilon^2\frac{\mathrm da_i}{\mathrm dt} &= J_{i-1}-J_i, \label{eq:auxin_conservation1} \\
    \epsilon^2\frac{\mathrm dp_i^+}{\mathrm dt} &= \gamma[J_i]_+\left(1-p_i^+-p_i^-\right)-\delta p_i^+, \\
    \epsilon^2\frac{\mathrm dp_i^-}{\mathrm dt} &= \gamma[-J_{i-1}]_+\left(1-p_i^+-p_i^-\right)-\delta p_i^-,
\end{align}
\end{subequations}
for $i=1,\dots,N$, with the free PIN $p_i=1-p_i^+-p_i^-$ and the parameter groupings
\begin{equation}\label{nd_groups}
    \operatorname{Pe}=\frac{\hat l\hat\nu\hat P}{\hat D},\qquad \gamma=\hat\gamma\hat A\hat l,\qquad \delta=\frac{\hat\delta\hat l^2}{\hat D},\qquad \kappa=\frac\delta\gamma .
\end{equation}
The P\'eclet number $\operatorname{Pe}$ measures PIN-mediated transport relative to non-polar transport, and $\kappa$ compares PIN removal with recruitment. Together they set the auxin threshold $a_c=\kappa/\operatorname{Pe}$ of \cref{sec:outer_dms_independent}. Only $\gamma$ differs from Part 1: recruitment now responds to a flux rather than to a concentration, so $\hat\gamma$ is a rate per unit flux rather than per unit concentration. In both Parts, however, $\gamma$ is the recruitment rate at the reference level (the concentration $\hat A$ in Part~1, the flux $\hat D\hat A/\hat l$ here) multiplied by the time $\hat l^2/\hat D$ that auxin takes to diffuse across a cell.

With recruitment rates in the range estimated in Part~1 \cite{paper1}, the ranges given there therefore apply to all three parameters: $0.17\lesssim\operatorname{Pe}\lesssim16.7$ and $4.6\times10^{-3}\lesssim\gamma,\delta\lesssim37$ for the reference diffusivity. Unless stated otherwise, we use the reference parameters $(\operatorname{Pe},\gamma,\delta)=(1.2,0.5,0.5)$, for which $\operatorname{Pe}^2>\delta$, and $(0.6,1,0.5)$, which has the same $a_c$ but $\operatorname{Pe}^2<\delta$. Because the flux is linear in auxin and recruitment is linear in the flux, \eqref{eq:nd_system} is unchanged when auxin is multiplied, and $\gamma$ divided, by any positive constant. Hence, $\gamma$ and the auxin level enter only through their product, and raising $\gamma$ at fixed mean auxin is equivalent to raising the auxin at fixed $\gamma$. Biologically, stronger PIN recruitment therefore has the same effect as more auxin. We work in dimensionless variables throughout.

\section{An auxin threshold separates diffusive from advective behaviour}
\label{sec:outer_dms_independent}

We first ask when the discrete auxin--PIN system \eqref{eq:nd_system} admits a scalar continuum description, and which effects of the PIN dynamics survive this reduction. To derive such an equation while retaining the effects of cell-to-cell transport, we use the discrete method of multiple scales \cite{chapman2017effective}. This method retains the cell index $i$ as an independent short-scale variable and expands any dependence on a long-scale spatial variable. Solvability conditions in the discrete variable then determine the continuum equations order by order, and show where a smooth description fails \cite{Hoppensteadt1977,HallLustri2016}. In this section, we consider the outer regions away from the boundaries of the domain, at $i=1$ and $i=N$, which are treated in \cref{sec:dirichlet,sec:noflux}.

\subsection{Discrete method of multiple scales}
\label{sec:outer_dms_steps}

To separate the cell scale from the tissue scale, we introduce the variables $x=\epsilon i$ and $T_\alpha = \epsilon^{-\alpha}t$ with $\alpha$ initially left undetermined and write
\begin{equation}\label{eq:outer_dms_two_scales}
    a_i(t)\equiv a_i(x,T_\alpha) = a_i(\epsilon i,T_\alpha),
    \qquad \text{and} \qquad
    p_i^\pm(t)\equiv p_i^\pm(x,T_\alpha) = p_i^\pm (\epsilon i,T_\alpha).
\end{equation}
A one-cell shift changes both the discrete index and the continuous coordinate:
\begin{equation}\label{eq:outer_dms_shift}
    J_{i-1}(x-\epsilon,T_\alpha)=J_{i-1} - \epsilon \partial_x J_{i-1} + \tfrac12\epsilon^2 \partial_{xx}J_{i-1} + \mathcal O(\epsilon^3),
\end{equation}
with arguments $(x,T_\alpha)$ on the right, omitted for notational brevity. We expand in asymptotic series of $\epsilon$, $a_i =a_i^{(0)}+\epsilon a_i^{(1)}+\epsilon^2a_i^{(2)}+\mathcal{O}(\epsilon^3)$, and similarly for $p^{\pm}_i$ and $J_i$, with expansion coefficients independent of $\epsilon$. We seek the outer evolution after the initial PIN adjustment, on timescales longer than $\theta\coloneqq t/\epsilon^2$, and therefore take $\alpha<2$. The initial layer, where PIN adjusts to the auxin concentration, is treated in \cref{sec:fast_initial_pin_selection}. Substituting \cref{eq:outer_dms_two_scales,eq:outer_dms_shift} into the auxin equation \eqref{eq:auxin_conservation1}, expanding in $\epsilon$ and defining the short-scale difference operator $(\mathcal Dq)_i\coloneqq q_{i-1}-q_i$,
we obtain
\begin{equation}\label{eq:outer_dms_conservation_expanded}
\begin{aligned}
    \epsilon^{2-\alpha}\left( \partial_{T_\alpha}a_i^{(0)} + \epsilon \partial_{T_\alpha}a_i^{(1)} + \cdots \right)
    ={}&\mathcal DJ^{(0)}_i+\epsilon\left[\mathcal DJ^{(1)}_i-\partial_xJ_{i-1}^{(0)}\right]\\
    &+ \epsilon^2 \left[\mathcal DJ^{(2)}_i-\partial_xJ_{i-1}^{(1)} + \frac{1}{2} \partial_{xx} J^{(0)}_{i-1}\right]+\mathcal O(\epsilon^3),
\end{aligned}
\end{equation}
with the constraint that the expansion coefficients must remain uniformly bounded in the short index throughout the outer region as $\epsilon\to0$.

\subsection{The auxin threshold and the leading-order flux}
\label{sec:outer_dms_leading}

To find which states can carry an $\mathcal O(1)$ flux, we first solve the
leading-order problem. Because $\alpha<2$, the time derivatives do not enter at $\mathcal O(1)$. Equation \eqref{eq:outer_dms_conservation_expanded} therefore gives at leading order $\mathcal DJ_i^{(0)}=0$. Hence, $J_i^{(0)}$ is independent of the short scale: $J_i^{(0)}=J^{(0)}(x,T_\alpha)$. The leading-order PIN balances are
\begin{equation}\label{eq:outer_dms_pin_leading}
    0 = \gamma[J^{(0)}]_+   \left(1-p_i^{+(0)}-p_i^{-(0)}\right)   -\delta p_i^{+(0)}, \quad  0 = \gamma[-J^{(0)}]_+   \left(1-p_i^{+(0)}-p_i^{-(0)}\right)   -\delta p_i^{-(0)}.
\end{equation}
We first consider a polarised outer region, in which $J^{(0)}\neq0$. Let $K\coloneqq |J^{(0)}|>0$ and  $\chi\coloneqq \operatorname{sgn}J^{(0)}\in\{-1,1\}$. Recruitment acts only on the membrane facing the direction of transport. We call this membrane active, and the opposite one inactive. Equations \eqref{eq:outer_dms_pin_leading} give $p^{+(0)}=K/(\kappa+K), p^{-(0)} = 0$ for $J^{(0)} > 0$ and $p^{+(0)}=0, p^{-(0)} = K/(\kappa+K)$ for $J^{(0)} < 0$, independent of the short scale $i$. Therefore, at leading order, either $p^+$ or $p^-$ is allocated throughout the polarised outer region. Substituting $p^{\pm(0)}$ into the leading-order flux relation \eqref{eq:nd_flux} produces an affine recurrence in the direction of transport,
\begin{equation}\label{eq:outer_dms_polarised_recurrence}
    a_{i+\chi}^{(0)} = r(K)a_i^{(0)}-K, \qquad r(K)\coloneqq  1+\frac{\operatorname{Pe}K}{\kappa+K}>1.
\end{equation}
The general solution along that direction is
\begin{equation}\label{eq:outer_dms_polarised_general_solution}
    a_{i+j\chi}^{(0)} = \frac{\kappa+K}{\operatorname{Pe}}+B(x,T_\alpha)\,r(K)^j.
\end{equation}
Since we require a uniformly bounded outer expansion across a macroscopic number of cells, it is not asymptotically consistent to have leading-order solutions that vary exponentially in the short scale $i$ across the outer regions. We therefore require $B(x,T_\alpha)=0$ and so $a_i^{(0)}=a(x,T_\alpha)$, independent of the short scale $i$. Next to a boundary of the domain, the geometric mode can survive and form a discrete boundary layer, which we study in \cref{sec:dirichlet_discrete_boundary_layer}. The constant part of \eqref{eq:outer_dms_polarised_general_solution} then gives $K=\operatorname{Pe}a-\kappa$ and since $K>0$, we require $a>\kappa/\operatorname{Pe}$. This gives the auxin threshold,
\begin{equation}\label{eq:outer_dms_ac_emergent}
    \boxed{
    a_c\coloneqq \frac{\kappa}{\operatorname{Pe}}
    =\frac{\delta}{\gamma\operatorname{Pe}},
    }
\end{equation}
below which a polarised branch cannot exist. The leading-order flux is then $J^{(0)}=\chi\operatorname{Pe}(a-a_c)$ and the active PIN is $1-a_c/a$ while the other vanishes. Physically, a small flux recruits PIN to the membrane through which auxin leaves. This PIN exports auxin, carrying a flux $a/a_c$ times the original one. The flux therefore reinforces itself when $a>a_c$ and dies away when $a<a_c$. Biologically, a canal can therefore persist only where auxin exceeds $a_c$. Faster PIN removal raises this level, while stronger PIN recruitment or export lowers it.

We next consider an unpolarised outer region, in which $J^{(0)}=0$. The leading-order PIN equations \eqref{eq:outer_dms_pin_leading} then give $p_i^{+(0)}=p_i^{-(0)}=0$, so flux and polarity first appear at the next order. The leading-order flux relation \eqref{eq:nd_flux} then reduces to $a_{i+1}^{(0)}=a_i^{(0)}$. Here, the leading-order auxin concentration is therefore also independent of the short scale, $a_i^{(0)}=a(x,T_\alpha)$.

Thus, the leading-order problem has two branches: an unpolarised branch, which exists at every auxin level, and polarised branches with $J^{(0)}=\pm\operatorname{Pe}(a-a_c)$, which exist only for $a>a_c$.

\subsection{Leading-order auxin transport equations}
\label{sec:outer_dms_solvability}

To find how auxin evolves in each region, we go to the next order in our expansion. For auxin to evolve, the time derivative in \eqref{eq:outer_dms_conservation_expanded} must enter at the lowest order at which the right-hand side is nonzero, and this sets $\alpha$. In a polarised outer region, $J^{(0)}$ is independent of the short scale, so $\mathcal D J_i^{(0)} = 0$. Then, the right-hand side of \eqref{eq:outer_dms_conservation_expanded} is first nonzero at order $\epsilon$. Hence, we require $\alpha=1$, so that auxin evolves on the transport time $\tau\coloneqq t/\epsilon$. The order-$\epsilon$ conservation equation is
\begin{equation}\label{eq:outer_dms_polarised_order_eps}
    \mathcal D J_i^{(1)} =a_\tau+\partial_xJ^{(0)}.
\end{equation}
The right-hand side is independent of the short scale $i$. The Fredholm Alternative Theorem (FAT) applied to $\mathcal D$ then requires it to vanish (see \cref{app:outer_dms_fredholm}), giving $a_\tau+\partial_x J^{(0)}=0$. With $J^{(0)}=\chi\operatorname{Pe}(a-a_c)$ and $\chi$ constant within a polarised outer region, this is
\begin{empheq}[box=\fbox]{equation}\label{eq:outer_dms_polarised_leading_PDE}
    a_\tau=-\chi\operatorname{Pe}\,a_x.
\end{empheq}
Thus, the leading-order profile is advected at speed $\operatorname{Pe}$ in a selected transport direction, on a timescale shorter than the diffusive time by a factor $\epsilon$.

We next consider an unpolarised outer region, where flux and membrane allocation begin at order $\epsilon$. On the transport timescale, solvability requires $a_\tau = 0$ (\cref{app:outer_dms_fredholm}), so that $J^{(1)}$ is independent of $i$. The PIN equations \eqref{eq:nd_system} then give $p^{\pm(1)}=[\pm J^{(1)}]_+/\kappa$, and the $\mathcal O(\epsilon)$ flux relation \eqref{eq:nd_flux} becomes $a_i^{(1)}-a_{i+1}^{(1)}=(1-a/a_c)J^{(1)}+a_x$. Solvability again requires the right-hand side to vanish, which gives the flux
\begin{equation}\label{eq:outer_dms_J1_unpolarised}
    J^{(1)}=-\frac{a_c}{a_c-a}\,a_x.
\end{equation}
Since $J^{(0)}=0$ and $\mathcal D J_i^{(1)} = 0$, the right-hand side of \eqref{eq:outer_dms_conservation_expanded} vanishes at order $\epsilon$ and is first nonzero at order $\epsilon^2$, through $-\partial_x J^{(1)}$. Hence $\alpha=0$, and auxin evolves on the diffusive time $t$. Conservation therefore gives
\begin{equation}\label{eq:outer_dms_unpolarised_PDE}
    \boxed{a_t =\partial_x\left(\frac{a_c}{a_c-a}\,a_x\right),}
\end{equation}
for profiles uniformly below $a_c$. The effective diffusivity $1/(1-a/a_c)$ exceeds the passive value unity and diverges as $a\to a_c$, where this outer reduction fails. This can be understood as a feedback loop: although membrane PIN is only of order $\epsilon$, each unit of flux recruits PIN that carries a further $a/a_c$ units in the same direction, and this extra flux recruits more PIN in turn. Below the auxin threshold, PIN feedback thus speeds up the spread of auxin without forming a canal.

\subsection{Finite-rate PIN relaxation enters at the next order}
\label{sec:outer_dms_polarised_correction}

In a polarised outer region, leading-order advection carries every smooth profile without changing its shape. To determine how the profile is smoothed or amplified, we must retain the $\mathcal{O}(\epsilon)$ correction terms. We write $a_i=a^{(0)}+\epsilon a^{(1)}+\mathcal O(\epsilon^2)$, where $a^{(0)}$ satisfies \eqref{eq:outer_dms_polarised_leading_PDE}. We assume that $a^{(0)}-a_c=\mathcal O(1)>0$ throughout the region and consider the rightward transport branch, with $\chi=1$. The leftward branch is obtained by reflection. As at leading order, we first solve the PIN equations in \eqref{eq:nd_system} at $\mathcal O(\epsilon)$, then substitute the result into the flux relation \eqref{eq:nd_flux}, as detailed in \cref{app:outer_dms_fredholm2}. This gives
\begin{equation}\label{eq:outer_dms_J1_decomposed}
    J^{(1)} =\operatorname{Pe}a^{(1)} -\frac{a^{(0)}}{a^{(0)}-a_c}\partial_xa^{(0)} -\frac{a_c}{\gamma a^{(0)}(a^{(0)}-a_c)} \partial_\tau a^{(0)}.
\end{equation}
The last term acts as a lag: as $a^{(0)}$ changes, the active PIN takes time to adjust to it, and this alters the flux. It comes from the time derivative in the PIN equation, so it vanishes under the QSSA, which sets that derivative to zero by imposing instantaneous PIN equilibrium. Applying the Fredholm solvability condition to the $\mathcal O(\epsilon^2)$ terms of \eqref{eq:outer_dms_conservation_expanded}, with $J^{(1)}$ from \eqref{eq:outer_dms_J1_decomposed}, gives the evolution of $a^{(1)}$. On either polarised branch, $a^{(0)}$ and $a^{(1)}$ therefore satisfy
\begin{subequations}\label{eq:outer_dms_polarised_implicit}
\begin{empheq}[box=\fbox]{align}
    a^{(0)}_\tau+\chi\operatorname{Pe}\,a^{(0)}_x &=0, \label{eq:outer_dms_polarised_a0}\\
    a^{(1)}_\tau+\chi\operatorname{Pe}\,a^{(1)}_x &=\partial_x\left[ D_{\mathrm{QSSA}}(a^{(0)})a^{(0)}_x +\chi\Theta(a^{(0)})a^{(0)}_\tau \right],
    \label{eq:outer_dms_polarised_a1}
\end{empheq}
\end{subequations}
where
\begin{equation}
    D_{\mathrm{QSSA}}(a) =1+\frac{\operatorname{Pe}}{2}+\frac{a_c}{a-a_c}, \qquad \Theta(a)=\frac{a_c}{\gamma a(a-a_c)}.
\end{equation}

The positive coefficient $D_{\mathrm{QSSA}}$ combines passive diffusion, the lattice correction to directed transport, and the reinforcement of the diffusive flux by PIN recruitment. The lag coefficient $\Theta=(a_c/a)\operatorname{Pe}/\sigma$ is proportional to the relaxation length $\operatorname{Pe}/\sigma$, the number of cells auxin travels while PIN relaxes at the rate $\sigma(a)=\gamma\operatorname{Pe}(a-a_c)$ on the timescale $\theta=t/\epsilon^2$. Substituting \eqref{eq:outer_dms_polarised_a0} into \eqref{eq:outer_dms_polarised_a1} turns the forcing into $\partial_x\big(D_{\mathrm{fin}}(a^{(0)}) a^{(0)}_x\big)$, with $D_{\mathrm{fin}}\coloneqq D_{\mathrm{QSSA}}-\operatorname{Pe} \Theta$. Since \eqref{eq:outer_dms_polarised_a0} only translates the profile, this forcing alone governs how its shape evolves. Under the QSSA, PIN adjusts instantly to auxin, so $D_{\mathrm{fin}}=D_{\mathrm{QSSA}}>0$ and the profile always smooths. In the full model, PIN takes time to adjust, and this PIN lag contributes $-\operatorname{Pe}\Theta$. As a result, $D_{\mathrm{fin}}$ is negative for some $a>a_c$ if and only if $\operatorname{Pe}^2>\delta$. There, variations in auxin grow instead of decaying. The QSSA can therefore predict smoothing where the full model amplifies variations. In Part 1, by contrast, the leading-order equation near onset already described how the pattern forms, and PIN lag entered only as a correction \cite{paper1}.

\subsection{Auxin and polarity evolve together at the auxin threshold}
\label{sec:outer_mesoscopic_inner}
\label{sec:mesoscopic_pde_analysis}

Neither of our previous descriptions of the dynamics remains valid as $a\to a_c$, with diverging diffusivity for $a<a_c$ and PIN relaxation dropping out of the leading-order balance as $\sigma\to0$ when $a>a_c$. Nevertheless, we see below that auxin and PIN still admit a continuum description in this critical limit.

To find the width of the region where both outer descriptions fail, consider a smooth auxin profile crossing $a_c$ with a nonzero, $\mathcal O(1)$ gradient. At a distance $\Delta x$ from the crossing, $a - a_c = \mathcal{O}(\Delta x)$. The active PIN on the polarised side, $1-a_c/a$, is $\mathcal O(\Delta x)$. On the unpolarised side, the membrane PIN $\epsilon[\pm J^{(1)}]_+/\kappa$, with $J^{(1)}$ from \eqref{eq:outer_dms_J1_unpolarised}, is $\mathcal O(\epsilon/\Delta x)$. These become comparable when $\Delta x=\mathcal O(\epsilon^{1/2})$, with both $a-a_c$ and membrane PIN of order $\epsilon^{1/2}$. Since $x=\epsilon i$, the region contains $\mathcal O(\epsilon^{-1/2})$ cells, allowing a continuum expansion for profiles smooth on this scale. We call this region the \textit{critical layer}. There, PIN relaxes at the rate $\sigma=\gamma\operatorname{Pe}(a-a_c)=\mathcal O(\epsilon^{1/2})$ on the timescale $\theta$, that is, on $t=\mathcal O(\epsilon^{3/2})$. Auxin, moving at order-one speed on $\tau=t/\epsilon$, crosses the region in the same time. We introduce
\begin{equation}\label{eq:critical_variables}
    \xi\coloneqq \frac{x-x_*}{\epsilon^{1/2}}, \qquad \tilde\tau\coloneqq \frac{t}{\epsilon^{3/2}},
\end{equation}
where $x_*$ is a fixed reference position near the crossing, and write
\begin{equation}\label{eq:critical_expansions}
    a_i=a_c+\epsilon^{1/2}\,u+\mathcal O(\epsilon), \qquad p_i^+-p_{i+1}^-=\epsilon^{1/2}\,M+\mathcal O(\epsilon).
\end{equation}
Applying the same discrete multiple-scales procedure with the scalings \eqref{eq:critical_expansions}, as detailed in \cref{app:critical_derivation}, gives $J_i=\epsilon^{1/2}\,\kappa M+\mathcal O(\epsilon)$, since $\operatorname{Pe}a_c=\kappa$, and
\begin{subequations}
\label{eq:critical_pde_fixed_frame}
\label{eq:mesoscopic_inner_system}
\begin{empheq}[box=\fbox]{align}
    \partial_{\tilde\tau}u &=-\kappa\,\partial_\xi M,
    \label{eq:critical_pde_fixed_frame_u}\\
    \partial_{\tilde\tau}M &=\gamma\left( -\partial_\xi u +\operatorname{Pe}uM -\kappa M|M| \right).
    \label{eq:critical_pde_fixed_frame_M}
\end{empheq}
\end{subequations}
We call \eqref{eq:mesoscopic_inner_system} the \textit{near-critical system}. Polarity carries auxin through the flux $\kappa M$, while the passive auxin gradient recruits polarity in the down-gradient direction through the term $-\partial_\xi u$. The term $\gamma\operatorname{Pe}uM$ amplifies polarity above $a_c$ and dampens it below. Its coefficient $\gamma\operatorname{Pe}u$ is the rate $\sigma=\gamma\operatorname{Pe}(a-a_c)$ of \cref{sec:outer_dms_polarised_correction}, measured on $\tilde\tau$. Depletion of free PIN limits the magnitude of polarity through $-\gamma\kappa M|M|$. The flux is therefore set by polarity, but polarity now evolves on the same timescale as auxin, rather than rapidly adjusting towards its quasi-steady value, as in the outer regions.

The near-critical system \eqref{eq:mesoscopic_inner_system} connects the two outer descriptions. Far from the crossing, $|u|$ is large, so polarity relaxes at the rate $\gamma\operatorname{Pe}|u|$, much faster than the auxin profile changes. Polarity then again adjusts to auxin quasi-steadily, and the system reduces to the limits of the outer equations near $a_c$: nonlinear diffusion \eqref{eq:outer_dms_unpolarised_PDE} below $a_c$, and directed transport \eqref{eq:outer_dms_polarised_leading_PDE} on either polarised branch above it. On the polarised side, the next term of this matching also recovers the singular part of $D_{\mathrm{fin}}$ as $a\to a_c$, $(1-\operatorname{Pe}^2/\delta)\,a_c/(a-a_c)$, including the lag contribution $\operatorname{Pe}^2/\delta$. The expansions and their overlap conditions are given in \cref{app:critical_matching}. If the evolution produces a layer only a few cells wide, this continuum expansion fails, and the layer must be resolved with the discrete equations.

We now ask what the coupled system predicts for uniform polarised transport. Its derivative terms, $-\kappa\partial_\xi M$ and $-\gamma\partial_\xi u$, carry coupled auxin--polarity signals at the speeds $\pm\sqrt{\gamma\kappa}=\pm\sqrt\delta$. Since $x-x_*=\epsilon^{1/2}\,\xi$ and $\tau=\epsilon^{1/2}\,\tilde\tau$, these speeds are measured on the same scale as the transport speed $\operatorname{Pe}$. Within this system, linearising about either uniform polarised state shows that no mode grows if and only if
\begin{equation}\label{eq:critical_pde_subcharacteristic}
    \operatorname{Pe}^2\leq\delta
\end{equation}
(\cref{app:critical_analysis}). This is the subcharacteristic condition \cite{Liu1987}: auxin, carried at speed $\operatorname{Pe}$, must not outrun the signals by which polarity adjusts to it. It is the same comparison that decides the sign of $D_{\mathrm{fin}}$ near $a_c$ (\cref{sec:outer_dms_polarised_correction}). When $\operatorname{Pe}>\sqrt\delta$, every nonzero wavenumber grows. The near-critical system identifies this instability but does not resolve the discrete short-wave cutoff or the width of the resulting nonlinear structures.

The breakdown of the scalar outer equations near $a_c$ therefore reflects a loss of timescale separation. Near $a_c$, auxin and polarity evolve together, and uniform polarised transport is stable only when polarity can keep pace with the auxin it transports, $\operatorname{Pe}^2\leq\delta$.

\section{Polarity selection and reversal}
\label{sec:polarity}

The polarised outer equation \eqref{eq:outer_dms_polarised_leading_PDE} describes transport in a prescribed direction $\chi=\pm1$. It does not determine which direction the initial data select, or what happens where regions with opposite polarities meet.

\subsection{Initial polarity selection}
\label{sec:fast_initial_pin_selection}

\begin{figure}[h!]
    \centering
    \includegraphics[width=\linewidth]{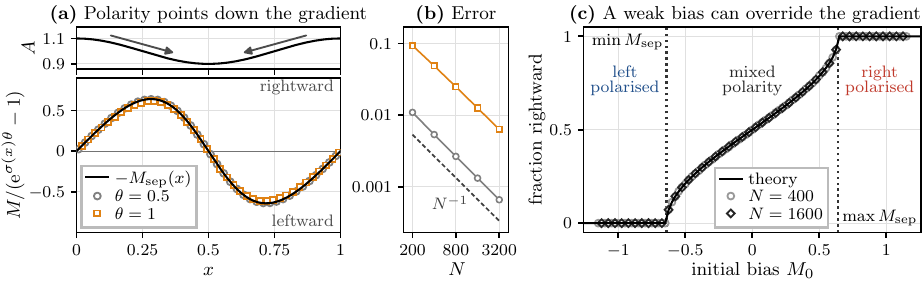}%
    \caption{\textbf{Polarity initially points down the auxin gradient, unless a weak PIN bias overrides it.} \textbf{(a)} From zero membrane PIN, the discrete polarity (markers), rescaled by $\mathrm e^{\sigma\theta}-1$, collapses onto the predicted profile $-M_{\mathrm{sep}}$ \eqref{eq:initial_M_solution_main} (line). \textbf{(b)} Away from the extrema of $A$, the maximum relative error in (a) falls as $N^{-1}$. \textbf{(c)} A uniform bias $M_0$ polarises rightward the cells where $M_0>M_{\mathrm{sep}}(x)$ (line), so outside the range of $M_{\mathrm{sep}}$ it aligns the whole ring. Here, $A(x)=1+0.1\cos(2\pi x)$, $(\operatorname{Pe},\gamma,\delta)=(2,3,3)$, $a_c=1/2$, $N=400$ in (a), $\theta=4$ and $p_i^\pm(0)=\epsilon[\pm M_0]_+$ in (c).}
    \label{fig:polarity_selection}
\end{figure}

To find which direction the initial data select, consider smooth initial auxin $a_i(0)=A(x_i)$, uniformly separated from $a_c$, and no or $\mathcal O(\epsilon)$ membrane PIN. Write $p_i^\pm=\epsilon p_i^{\pm(1)}+\mathcal O(\epsilon^2)$ and define the interfacial polarity by $p_i^+-p_{i+1}^-=\epsilon M+\mathcal O(\epsilon^2)$. Here, we reuse $M$ and the expansion coefficients of \cref{sec:outer_dms_independent}, retaining their meaning if not their precise definition. On the timescale $\theta=t/\epsilon^2 = \mathcal O(1)$, the flux $J_i=\epsilon J_i^{(1)}+\mathcal O(\epsilon^2)$ is small and neighbouring fluxes differ by $\mathcal O(\epsilon^2)$, so \eqref{eq:auxin_conservation1} gives $a_i=A(x_i)+\mathcal O(\epsilon^2)$. Auxin is therefore frozen while PIN evolves on the timescale $\theta$, and $A$ and $A_x$ act as parameters. At each fixed macroscale position $x$, a discrete multiple-scales calculation (see \cref{app:derivation_fast_ini_pin_dms}) gives the flux $ J^{(1)}=-A_x+\operatorname{Pe}AM$ and a single ODE for the interfacial polarity $M$
\begin{equation}\label{eq:initial_pin_M_main}
    M_\theta=-\gamma A_x+\sigma M, \qquad \sigma=\gamma\operatorname{Pe}(A-a_c).
\end{equation}
Since $A$ and $A_x$ are fixed, its general solution is
\begin{equation}\label{eq:initial_M_solution_main}
    M(\theta)=M_{\mathrm{sep}}+ \big[M_0-M_{\mathrm{sep}}\big]\mathrm e^{\sigma\theta}, \qquad M_{\mathrm{sep}}=\frac{\gamma A_x}{\sigma}=\frac{A_x}{\operatorname{Pe}(A-a_c)},
\end{equation}
where $M_0(x)=M(x,0)$ is the initial polarity. In \eqref{eq:initial_pin_M_main}, the source term $-\gamma A_x$ comes from PIN recruitment by the passive flux $-A_x$, and the term $\sigma M$ amplifies polarity where $A>a_c$, because recruitment then outpaces removal. For $A$ below the auxin threshold, $\sigma<0$ and the polarity relaxes towards $M_{\mathrm{sep}}$. As $A$ approaches $a_c$, $\sigma$ vanishes, $M_{\mathrm{sep}}$ diverges, and the critical layer of \cref{sec:outer_mesoscopic_inner} applies instead. For $A$ above $a_c$, $\sigma>0$ and $M_{\mathrm{sep}}$ is an unstable equilibrium of \eqref{eq:initial_pin_M_main}: polarity grows rightward if $M_0 > M_{\mathrm{sep}}$ and leftward if $M_0 < M_{\mathrm{sep}}$. In particular, from unallocated PIN ($M_0=0$), \eqref{eq:initial_M_solution_main} gives
\begin{equation}\label{eq:initial_zero_pin_selection}
    \operatorname{sgn}M=-\operatorname{sgn}A_x,
    \qquad \text{ for } \quad A>a_c,\quad A_x\ne0,\quad \theta>0.
\end{equation}
The emerging polarity therefore points down the auxin gradient, with PIN recruited to the membrane facing the neighbour with less auxin. \Cref{fig:polarity_selection}(a) compares this prediction with the discrete model: the polarity, rescaled by $\mathrm e^{\sigma\theta}-1$, agrees with $-M_{\mathrm{sep}}$, with an error of order $\epsilon$. Where $A-a_c$ and $|M_0-M_{\mathrm{sep}}|$ are bounded away from zero, the exponential growth in \eqref{eq:initial_M_solution_main} leads to $\mathcal O(1)$ membrane PIN after $\theta=\mathcal O(\log(1/\epsilon))$, that is, $t=\mathcal O(\epsilon^2\log(1/\epsilon))$, significantly faster than the typical transport time $t=\mathcal O(\epsilon)$. The direction of transport is therefore set before auxin is meaningfully being exported by PIN.

A pre-existing PIN bias of $\mathcal O(\epsilon)$ can override the gradient, because the active flux it carries, $\epsilon\operatorname{Pe}AM_0$, competes with a passive flux $-\epsilon A_x$ of the same order in $J^{(1)}$. By \eqref{eq:initial_M_solution_main}, an opposing bias must exceed $|M_{\mathrm{sep}}|=|A_x|/(\operatorname{Pe}(A-a_c))$. It must therefore be larger for steeper gradients, which drive a larger passive flux, and can be smaller at higher auxin, where the growth rate $\sigma$ that amplifies the polarity is larger. For auxin profiles entirely above $a_c$, the whole domain polarises rightward if $M_0(x)>M_{\mathrm{sep}}(x)$ for all $x$ and leftward if $M_0(x)<M_{\mathrm{sep}}(x)$ for all $x$. A consequence of this is that residual polarity from earlier transport could fix the direction of a new canal, acting as an effective memory for the system that leads to robust canalisation. \Cref{fig:polarity_selection}(c) tests this canalisation prediction by comparing the predicted and measured fractions of rightward-polarised cells as a function of a uniform initial bias $M_0$.

\subsection{Where opposite polarities meet}
\label{sec:polarity_switch_layers}
\label{sec:polarity_sources_sinks}

\begin{figure}[h!]
    \centering
    \includegraphics[width=\linewidth]{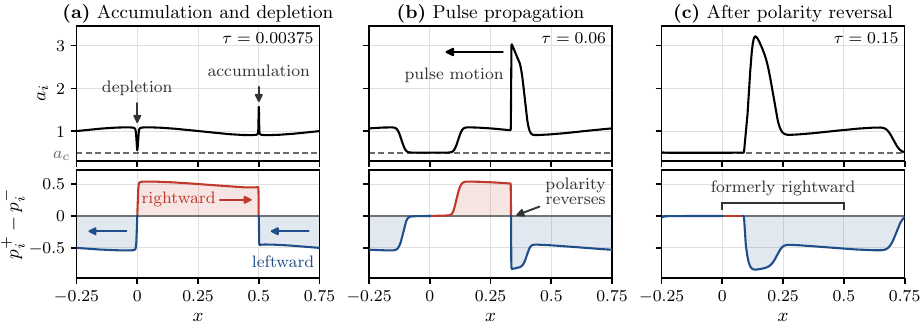}%
    \caption{\textbf{Auxin redistribution and polarity reversal.} Red and blue mark rightward and leftward polarity. \textbf{(a)} Auxin accumulates where opposite polarities converge and depletes where they diverge. \textbf{(b)} The accumulated auxin forms a pulse that moves left and reverses the rightward polarity. \textbf{(c)} The formerly rightward region has reversed or become weakly polarised. Here, $N=1600$ on a ring, set up as in \cref{fig:polarity_selection}(a), with relative noise $10^{-8}$ in the initial auxin.}
    \label{fig:polarity_reversal}
\end{figure}

From zero membrane PIN, a non-monotone auxin profile uniformly above $a_c$ initially selects opposite polarities on its rising and falling portions (\cref{fig:polarity_selection}(a)). Regions of opposite polarity then meet in diverging junctions at auxin maxima and converging junctions at auxin minima (\cref{fig:polarity_reversal}(a)). At the extrema themselves, the gradient bias $-\gamma A_x$ in \eqref{eq:initial_pin_M_main} vanishes, so no direction is selected. A single fixed-polarity outer solution therefore cannot describe the whole domain.

\Cref{fig:polarity_reversal} shows an example of polarity-merging dynamics exhibited in the discrete model, starting from the profile of \cref{fig:polarity_selection}(a), $A(x)=1+0.1\cos(2\pi x)$, perturbed by weak random noise. Auxin accumulates near the initial minimum at $x=1/2$, while depletion near the maximum at $x=0$ leaves a widening, weakly polarised region with auxin close to $a_c$ (\cref{fig:polarity_reversal}(a,b)). The noise breaks the mirror symmetry of the initial profile, so the accumulated auxin forms a single leftward-moving pulse, which enters the rightward-polarised region and reverses its polarity (\cref{fig:polarity_reversal}(b,c)). With exact symmetry, two mirror-image pulses would form instead. Initial selection therefore sets the early transport directions, but the redistribution of auxin can later reorganise them in ways that depend on perturbations too small to affect the initial selection.

A sharp polarity reversal, as in \cref{fig:polarity_reversal}(b), spans only a few cells, so its width is $\mathcal O(\epsilon)$ in $x$. Within the reversal, the fluxes into and out of each cell differ by $\mathcal O(1)$, so auxin evolves on the same timescale $\theta$ as PIN. Sharp polarity reversals are therefore inner layers that only the full discrete equations \eqref{eq:nd_system} resolve. Near $a_c$, by contrast, polarity is weak, so a reversal can spread over many cells and follow the near-critical system \eqref{eq:critical_pde_fixed_frame}.

\subsection{Summary of asymptotic descriptions}
\begin{figure}[h!]
    \centering
    \includegraphics[width=\linewidth]{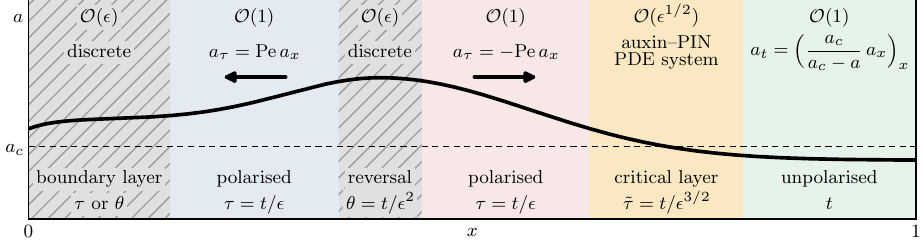}%
    \caption{\textbf{Local descriptions of auxin transport,} for a schematic auxin profile (black line), with widths not to scale. Each region shows its size, leading-order description and timescale: advection \eqref{eq:outer_dms_polarised_leading_PDE}, the near-critical system \eqref{eq:critical_pde_fixed_frame}, nonlinear diffusion \eqref{eq:outer_dms_unpolarised_PDE} or, in hatched layers a few cells wide, the discrete equations \eqref{eq:nd_system}.}
    \label{fig:conclusion}
\end{figure}

\Cref{fig:conclusion} summarises the local descriptions developed so far. Smooth polarised regions support directed transport on the timescale $\tau=t/\epsilon$, while unpolarised regions evolve diffusively on $t$. Near $a_c$, where PIN no longer relaxes quickly, auxin and polarity evolve together through the near-critical system \eqref{eq:critical_pde_fixed_frame}. Reversals confined to a few cells instead require the full discrete dynamics. The remaining question is how these local descriptions interact with the boundaries of the domain. In particular, because polarised transport is advective at leading order, boundary conditions can non-trivially influence the bulk evolution. In the following sections, we consider fixed auxin concentrations at the boundaries (\cref{sec:dirichlet}), a periodic ring (\cref{sec:periodic_discrete_comparison}), and impermeable walls (\cref{sec:noflux}), in turn.

\section{Fixed auxin at the boundaries: inflow, outflow, and bistability}
\label{sec:dirichlet}

Auxin moves between sources and sinks, so we first fix the auxin concentration at both boundaries of the domain, $a_1=A_L$ and $a_N=A_R$, as if the terminal cells were large reservoirs of auxin. We assume that these reservoirs exchange auxin only with the domain, so with-the-flux feedback recruits their PIN only to the membranes facing the domain, and $p_1^-=p_N^+=0$. The interior cells obey \eqref{eq:nd_system}. Polarised transport carries auxin in one direction, so only the upstream end of the domain can set the bulk profile. We therefore ask how the bulk meets the downstream boundary. We then investigate which transport directions the two reservoirs allow, and whether or not they are stable.

\subsection{Inflow data and the discrete outflow boundary layer}
\label{sec:dirichlet_discrete_boundary_layer}

Without loss of generality, consider rightward-polarised transport, with the bulk concentration uniformly above $a_c$. On the transport time $\tau=t/\epsilon$, the leading-order outer equation \eqref{eq:outer_dms_polarised_a0} is $a^{(0)}_\tau+\operatorname{Pe}\,a^{(0)}_x=0$. It accepts a boundary value only on the left, whereas the discrete system prescribes an additional boundary condition on the right. We therefore examine the discrete equations \eqref{eq:nd_system} near each boundary.

Assuming a boundary layer of width $\mathcal O(\epsilon)$, spanning $\mathcal O(1)$ cells, we have from \eqref{eq:nd_system} that it evolves on the fast timescale $\theta=t/\epsilon^2$. The outer, bulk concentration evolves over a longer timescale $\tau=\epsilon\theta$. Hence, provided the layer approaches its steady profile (whose linear stability we examine in \cref{sec:dirichlet_steady}), it evolves rapidly to match the outer solution to the boundary condition, and is thereafter quasi-steady. By \eqref{eq:auxin_conservation1}, this quasi-steady profile is associated with a uniform leading-order flux $f_0$ in the layer, with $f_0 = J^{(0)} > 0$ after matching into the rightward-polarised bulk. Uniform flux leads to uniform PIN allocation following \eqref{eq:outer_dms_pin_leading}, with $p_i^- = 0$ and $p_i^+=p_0 \coloneqq f_0/(\kappa+f_0)$. In the layer, the auxin concentration therefore obeys the recurrence \eqref{eq:outer_dms_polarised_recurrence} with $K = f_0$ and $r = 1 + \operatorname{Pe}p_0 > 1$. The general solution is $a_i = b_0 + Cr^i$, with $C$ independent of $i$ and $b_0=a_c + f_0/\operatorname{Pe} > a_c$ the limiting value of auxin as we enter the layer from the bulk.

At the inflow layer, the geometric mode grows as we enter the bulk. Matching requires this growing term to vanish, so that the boundary value passes directly to the bulk. The same argument applies at $\mathcal O(\epsilon)$ (see \cref{app:dirichlet_endpoint_first_order}), giving the effective inflow boundary conditions
\begin{equation}\label{eq:dirichlet_inflow_bc}
    a^{(0)}(0,\tau)=A_L,\qquad a^{(1)}(0,\tau)=0.
\end{equation}
At the outflow, the boundary layer solution instead decays as we enter the bulk. With $j=N-i$ and $A_j=a_{N-j}$, matching to the bulk sets $b_0=a^{(0)}(1^-,\tau)$, and the leading-order outflow boundary layer is
\begin{equation}\label{eq:dirichlet_leading_layer}
    A_j^{(0)}=a^{(0)}(1^-,\tau)+\big[A_R-a^{(0)}(1^-,\tau)\big]\,r^{-j},\qquad r=1+\operatorname{Pe}\Big(1-\frac{a_c}{a^{(0)}(1^-,\tau)}\Big).
\end{equation}
It connects the reservoir value $A_R$ to the bulk value delivered by the transport equation. The reservoir concentration sets the layer's amplitude, but the bulk concentration sets its decay length, $1/\log r$ cells. A higher bulk concentration drives a larger flux, which recruits more PIN and sharpens the layer. For a concentration closer to the auxin threshold $a_c$, less PIN is recruited, and the layer widens. Since $r-1=\operatorname{Pe}(1-a_c/a^{(0)}(1^-,\tau))$ is $\mathcal O(1)$ unless $a^{(0)}(1^-,\tau)$ is close to $a_c$, the layer indeed spans $\mathcal O(1)$ cells, consistent with our scalings. The inflow reservoir therefore sets the bulk, and the outflow reservoir affects only this boundary layer.

Below the auxin threshold $a_c$, the bulk is unpolarised, so its leading-order flux vanishes (\cref{sec:outer_dms_leading}). Following \eqref{eq:auxin_conservation1}, the flux also vanishes near the boundaries, so the PIN balances give $p_i^\pm=0$ there. The flux relation \eqref{eq:nd_flux} then reduces to $a_{i+1}=a_i$ at leading order, so every cell near to a boundary inherits the reservoir's concentration. Both reservoir values therefore pass directly to the continuum equation \eqref{eq:outer_dms_unpolarised_PDE} as effective boundary conditions, $a^{(0)}(0,t)=A_L$ and $a^{(0)}(1,t)=A_R$, and no boundary layers form (\cref{fig:dirichlet_regimes}(d)). Unlike dynamics above the auxin threshold, both reservoirs influence the bulk.

\subsection{Steady states and bistability}
\label{sec:dirichlet_steady}

Above, we considered a domain with an assumed direction of PIN polarity and sought solutions that connect two prescribed boundary values. Here, we ask if and when multiple steady solutions can exist for given boundary auxin levels.

\begin{figure}[h!]
    \centering
    \includegraphics[width=\linewidth]{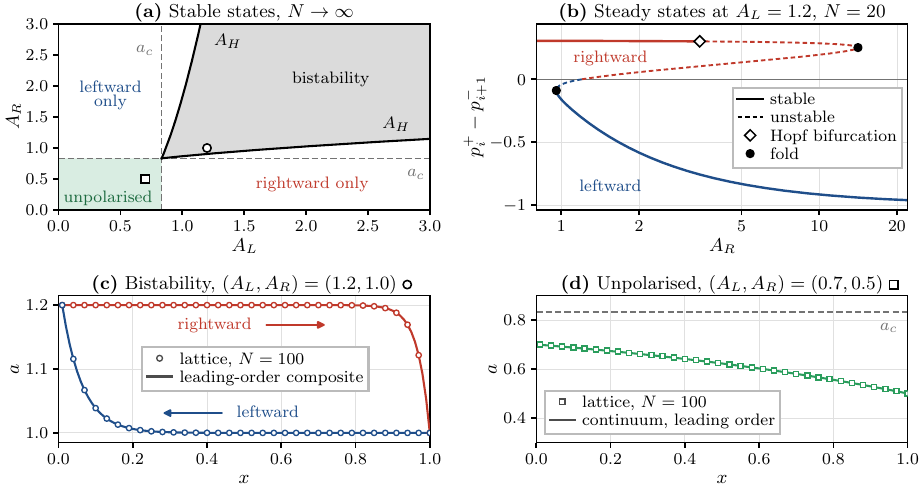}%
    \caption{\textbf{Bistability of polarised solutions with fixed reservoirs.} \textbf{(a)} Both transport directions are stable in the grey region, bounded by the stability curves $A_{\mathrm{out}}=A_H(A_{\mathrm{in}})$. The circle and square mark the reservoir concentrations used in (c) and (d), respectively. \textbf{(b)} Polarity (uniform along the domain): both directions are stable between the lower fold and the Hopf point. \textbf{(c)} Each state is a plateau at its inflow value with a boundary layer at the outflow. \textbf{(d)} Below $a_c$, auxin varies across the whole domain. Markers, discrete model (every third cell); lines, \eqref{eq:dirichlet_leading_layer} with $a^{(0)}=A_{\mathrm{in}}$ in (c) and \eqref{eq:dirichlet_unpolarised_steady} in (d). Here, $(\operatorname{Pe},\gamma,\delta)=(1.2,0.5,0.5)$, so that $a_c=5/6$.}
    \label{fig:dirichlet_regimes}
\end{figure}

When both reservoirs lie below the auxin threshold ($A_L, A_R < a_c$), the steady nonlinear diffusion equation \eqref{eq:outer_dms_unpolarised_PDE} with the effective boundary conditions derived above has the unique closed-form solution
\begin{equation}\label{eq:dirichlet_unpolarised_steady}
    a^{(0)}(x)=a_c-(a_c-A_L)^{1-x}(a_c-A_R)^x.
\end{equation}
This profile varies across the whole domain and carries auxin down the gradient imposed by the reservoirs. For every $N$, the discrete system has a single steady state (\cref{app:dirichlet_existence}), which approaches \eqref{eq:dirichlet_unpolarised_steady} as $N \to \infty$ (\cref{fig:dirichlet_regimes}(d) and \cref{app:dirichlet_largeN}).

Above the auxin threshold $a_c$, the steady solution in the bulk is a plateau at the inflow concentration, joined to the outflow concentration by the boundary layer \eqref{eq:dirichlet_leading_layer}. We write $A_{\mathrm{in}}$ and $A_{\mathrm{out}}$ for the inflow and outflow reservoir concentrations, so that $(A_{\mathrm{in}},A_{\mathrm{out}})=(A_L,A_R)$ for rightward transport and vice versa for leftward transport. Importantly, a polarised steady state requires $A_{\mathrm{in}}>a_c$, since a polarised bulk must lie above $a_c$.

If only one reservoir lies above $a_c$, then for every $N$ there is a single steady state, which carries auxin away from that reservoir (\cref{app:dirichlet_existence}). If both reservoirs lie above $a_c$, then a rightward-polarised and a leftward-polarised steady state coexist once $N$ is large enough for a boundary layer to climb from the lower reservoir concentration to the higher (\cref{fig:dirichlet_regimes}(c)). When the reservoir concentrations differ, precisely one of these states carries auxin up the gradient; we refer to this as the \emph{counter-gradient state} (blue line in \cref{fig:dirichlet_regimes}(c)). The continuum equations do not determine which of these states are stable, so we now turn to the discrete system.

In \cref{app:dirichlet_stability}, we show that a state that carries auxin down the imposed gradient is linearly stable for every $N$. In particular, when at most one reservoir lies above $a_c$, the single steady state is stable. The counter-gradient state is stable only when $A_{\mathrm{out}}$ is close enough to $A_{\mathrm{in}}$. For large $N$, \cref{app:dirichlet_stability} gives the sufficient condition $A_{\mathrm{out}}/A_{\mathrm{in}}<A_{\mathrm{in}}/a_c$. Both directions are therefore stable at least in a band around the diagonal $A_L=A_R$ of \cref{fig:dirichlet_regimes}(a), and this band widens as the reservoirs rise above $a_c$. We compute the full stability boundary numerically, from the eigenvalues of \eqref{eq:nd_system} linearised about the counter-gradient state (\cref{app:dirichlet_stability}). For large $N$, the resulting stability condition is
\begin{equation}\label{eq:dirichlet_countergradient_stability}
    a_c<A_{\mathrm{in}}<A_{\mathrm{out}}<A_H(A_{\mathrm{in}}),
\end{equation}
where $A_H(A_{\mathrm{in}})$ is the outflow reservoir concentration at which the counter-gradient state loses stability in a Hopf bifurcation, as a complex-conjugate pair of eigenvalues crosses the imaginary axis. Between the two stability boundaries $A_\mathrm{out} = A_H(A_\mathrm{in})$, both transport directions are stable for the same reservoir concentrations (grey region in \cref{fig:dirichlet_regimes}(a)). The system is therefore bistable there and auxin can be transported against the imposed gradient.

The instability of the counter-gradient state arises in the boundary layer, where auxin is highest (\cref{app:dirichlet_stability}). There, PIN and auxin export form a positive feedback loop: extra PIN on the membranes facing the outflow increases export, which in turn recruits more PIN. At the same time, the larger export drains auxin from the exporting cells, so they can export less. As auxin and PIN respond on the same fast timescale $\theta$, the two feedback mechanisms can produce oscillations. In our simulations, oscillations grow without saturating just above $A_H$. A polarity switch then sweeps across the domain from the outflow boundary (\cref{sec:polarity_switch_layers}) and reverses the direction of transport, so that auxin flows down the imposed gradient.

For finite $N$, the counter-gradient state need not exist. Its outflow boundary layer must climb from the plateau $A_{\mathrm{in}}$ to $A_{\mathrm{out}}$ within $N$ cells, and by \eqref{eq:dirichlet_leading_layer} the height above the plateau grows by a factor $r$ per cell towards the outflow. This climb fails when $A_{\mathrm{out}}$ is far above $A_{\mathrm{in}}$, or when $A_{\mathrm{in}}$ is close to $a_c$, where little PIN is recruited and $r$ is close to unity. By contrast, the state that carries auxin down the imposed gradient exists for all boundary values and every $N$ (\cref{app:dirichlet_existence}). There, diffusion carries auxin in the same direction as PIN-mediated export, whereas in the counter-gradient state, PIN must overcome diffusion. The two limits of the counter-gradient state are the folds in \cref{fig:dirichlet_regimes}(b). At each fold, the counter-gradient state meets a second, weak counter-gradient state ($\mathcal O(\epsilon)$ polarity), which is unstable in our numerical computations. As $N$ increases, the lower fold approaches $a_c$ and the upper fold moves off to infinity. The Hopf points $A_{\mathrm{out}}=A_H(A_{\mathrm{in}})$ stay fixed, because the instability arises in the outflow boundary layer, which does not change as $N$ increases. For large $N$, the bistable region is therefore determined by the stability of the outflow boundary layers, not by the folds (\cref{app:dirichlet_largeN,app:dirichlet_stability}).

The bistable region also produces hysteresis (\cref{fig:dirichlet_regimes}(b)). The rightward-polarised state remains stable for $A_R>A_L$, where it carries auxin against the imposed gradient, up to the Hopf bifurcation (diamond). Likewise, the leftward-polarised state remains stable for $A_R<A_L$, down to the lower fold. The direction of auxin transport therefore depends on the history of the auxin supply, and not only on its current level.

\subsection{A front approaching the outflow}
\label{sec:dirichlet_transient}

\begin{figure}[h!]
    \centering
    \includegraphics[width=\linewidth]{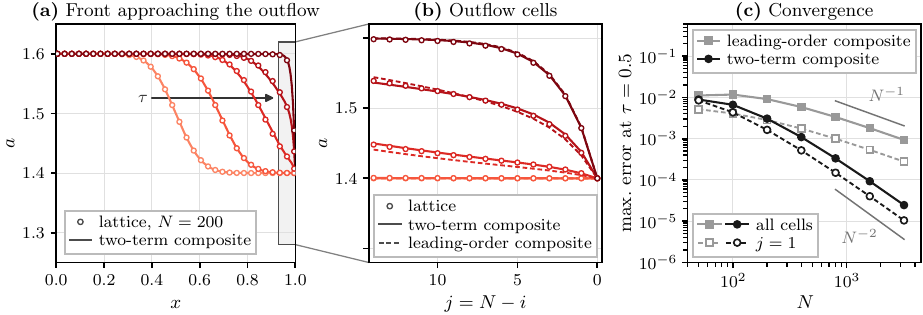}%
    \caption{\textbf{The composite solution captures the advancing front and the outflow layer.} \textbf{(a,b)} Auxin at $\tau=0$, $0.15$, $0.3$, $0.4$ and $0.6$ (red, light to dark): the composites \eqref{eq:dirichlet_composite} (lines) match the discrete model (circles), and the outflow layer forms only when the front arrives. \textbf{(c)} Maximum errors at $\tau=0.5$: $\mathcal{O}(\epsilon)$ and $\mathcal{O}(\epsilon^2)$ for the leading-order and two-term composites respectively. Here, $(\operatorname{Pe},\gamma,\delta)=(1.2,0.5,0.5)$.}
    \label{fig:dirichlet_transient}
\end{figure}

The polarised states in \cref{sec:dirichlet_steady} have a uniform bulk ($a^{(1)} = 0$) and a stationary outflow boundary layer. Here, we test the continuum model \eqref{eq:outer_dms_polarised_implicit} using a travelling front, whose gradients drive the $\mathcal O(\epsilon)$ shape correction in \eqref{eq:outer_dms_polarised_a1}. Its arrival at the outflow also tests the boundary layer's response to a changing bulk concentration. \Cref{fig:dirichlet_transient} shows a smooth front joining $A_L=1.6$ upstream to $A_R=1.4$ downstream from a smooth initial condition, with PIN initially polarised rightward. At first, the downstream concentration equals $A_R$, so the boundary layer at the outflow is negligible. As the front carries the higher concentration to the right boundary, the bulk value there rises above the fixed reservoir value, and a boundary layer develops to connect the two.

For smooth initial data and an outflow boundary layer that approaches its steady profile, we solve the continuum equations along characteristics. Define $z\coloneqq x-\operatorname{Pe}\tau$ and let $a_{\mathrm{init}}(x)=a^{(0)}(x,0)$ be the initial profile, which joins $A_L$ smoothly at $x=0$. We extend this profile by $\widetilde a_{\mathrm{init}}(z)=A_L$ for $z\le0$ and $\widetilde a_{\mathrm{init}}(z)=a_{\mathrm{init}}(z)$ for $z>0$. The leading-order equation \eqref{eq:outer_dms_polarised_a0} then carries this profile along the characteristics, on which $z$ is constant. Since $a^{(0)}_\tau=-\operatorname{Pe}a^{(0)}_x$, the right-hand side of \eqref{eq:outer_dms_polarised_a1} becomes $\partial_z[D_{\mathrm{fin}}(\widetilde a_{\mathrm{init}})\widetilde a_{\mathrm{init}}']$, with $D_{\mathrm{fin}}=D_{\mathrm{QSSA}}-\operatorname{Pe}\Theta$. This forcing is constant along each characteristic, so $a^{(1)}$ grows linearly in $\tau$. With $a^{(1)}(x,0)=0$ and \eqref{eq:dirichlet_inflow_bc}, the bulk solution is
\begin{equation}\label{eq:dirichlet_characteristics}
    a^{(0)}(x,\tau)=\widetilde a_{\mathrm{init}}(z),\qquad
    a^{(1)}(x,\tau)=\tau\,\partial_z\big[D_{\mathrm{fin}}(\widetilde a_{\mathrm{init}})\,\widetilde a_{\mathrm{init}}'\big](z).
\end{equation}
This growth does not invalidate the expansion. Every characteristic from the initial profile leaves the domain within time $1/\operatorname{Pe}$, and those entering at the inflow carry no forcing. The correction $\epsilon a^{(1)}$ therefore stays of order $\epsilon$ for all $\tau$. We form the composite solution by adding the boundary layer to this bulk solution and subtracting their common part in the overlap. In cell $i$, at $x_i$ and $j=N-i$ cells from the outflow, the composite is
\begin{equation}\label{eq:dirichlet_composite}
    \begin{aligned}
    a^{\mathrm{comp}}(x_i,\tau)={}&a^{(0)}(x_i,\tau)+\epsilon\,a^{(1)}(x_i,\tau)\\
    &+A_j^{(0)}+\epsilon A_j^{(1)}-\big[a^{(0)}(1^-,\tau)+\epsilon\big(a^{(1)}(1^-,\tau)-j\,a^{(0)}_x(1^-,\tau)\big)\big],
    \end{aligned}
\end{equation}
where $A_j^{(1)}$ is the $\mathcal O(\epsilon)$ layer correction (\cref{app:dirichlet_endpoint_first_order}). Here, $a^{(0)}$ carries the initial profile at speed $\operatorname{Pe}$ and $\epsilon a^{(1)}$ records the change of shape during transport. As shown in \cref{fig:dirichlet_transient}(a,b), this composite captures both the advancing front and the outflow boundary layer. The maximum error decreases as $\epsilon$ for the leading-order composite, and as $\epsilon^2$ for the two-term composite (\cref{fig:dirichlet_transient}(c)). The continuum model \eqref{eq:outer_dms_polarised_implicit}, with its $\mathcal{O}(\epsilon)$ correction, therefore captures how a non-uniform auxin profile evolves between auxin reservoirs.

\section{Canalisation on a periodic ring}
\label{sec:periodic_discrete_comparison}

On a periodic domain, a \emph{ring}, auxin circulates without entering or leaving the tissue, so the mean concentration $\bar a$ is conserved. With no outflow to carry them away, small variations in auxin may persist over time. We therefore ask whether a uniformly polarised ring remains stable, or whether these variations build up into a pattern.

\subsection{Only uniform steady states exist}
\label{sec:ring_steady}

At steady state, the continuum descriptions admit only uniform solutions on the ring. Below $a_c$, \eqref{eq:outer_dms_unpolarised_PDE} implies that the flux \eqref{eq:outer_dms_J1_unpolarised} is uniform. Since its diffusivity $a_c/(a_c-a)$ is positive, a nonzero flux would require $a$ strictly monotone, which periodicity forbids, so the flux vanishes and $a$ is uniform. On a polarised branch, \eqref{eq:outer_dms_polarised_implicit} implies that $a^{(0)}$ and $a^{(1)}$ are uniform, and fixing the mean gives $a^{(0)}=\bar a$ and $a^{(1)}=0$. In the near-critical system of \cref{sec:outer_mesoscopic_inner}, \eqref{eq:critical_pde_fixed_frame_u} leads to $M$ being uniform, so \eqref{eq:critical_pde_fixed_frame_M} becomes the linear equation $u_\xi=\operatorname{Pe}Mu-\kappa M|M|$, whose only periodic solution is constant.

The continuum descriptions cannot resolve patterns only a few cells wide, such as the outflow boundary layer of \cref{sec:dirichlet_discrete_boundary_layer}, so we also examine the discrete system \eqref{eq:nd_system} directly. Its only equilibria are the unpolarised state
\begin{equation}\label{eq:ring_U}
    (\mathrm U):\qquad a_i=\bar a,\qquad p_i^\pm=0,\qquad J_i=0,
\end{equation}
and, for $\bar a>a_c$, the two uniformly polarised states
\begin{equation}\label{eq:ring_P}
\begin{gathered}
    (\mathrm P^\pm):\qquad a_i=\bar a,\quad
    (p_i^+,p_i^-)=(p_*,0)\ \text{or}\ (0,p_*),\quad
    p_*=1-\frac{a_c}{\bar a},\quad J_i=\pm\operatorname{Pe}(\bar a-a_c).
\end{gathered}
\end{equation}
State (U) exists even when $\bar a>a_c$, because zero flux corresponds to no PIN recruitment, but neither outer description contains it: \eqref{eq:outer_dms_unpolarised_PDE} requires $a<a_c$, and the polarised branch requires $J^{(0)}\neq0$. A ring therefore supports steady uniform canalisation, but any pattern must evolve in time.

\subsection{PIN lag destabilises uniform canalisation}
\label{sec:ring_linear}

We now ask which of the uniform states of \cref{sec:ring_steady} are stable. Linearising the discrete system \eqref{eq:nd_system} about the unpolarised state (U) shows that it is stable for $\bar a<a_c$ and unstable above it, on a ring of any size (\cref{app:ring_discrete}). The continuum descriptions agree: the near-critical system \eqref{eq:critical_pde_fixed_frame} gives the same threshold $a_c$, and, below it, the unpolarised equation \eqref{eq:outer_dms_unpolarised_PDE} has positive diffusivity $a_c/(a_c-a)$, so perturbations of (U) decay. In the discrete model, above $a_c$, a weak PIN bias instead grows into directed transport. Polarisation alone does not, however, ensure stable uniform transport. As they circulate around the ring, small concentration variations are smoothed by diffusion but can be amplified by PIN lag.

\begin{figure}[!htbp]
    \centering
    \includegraphics[width=\linewidth]{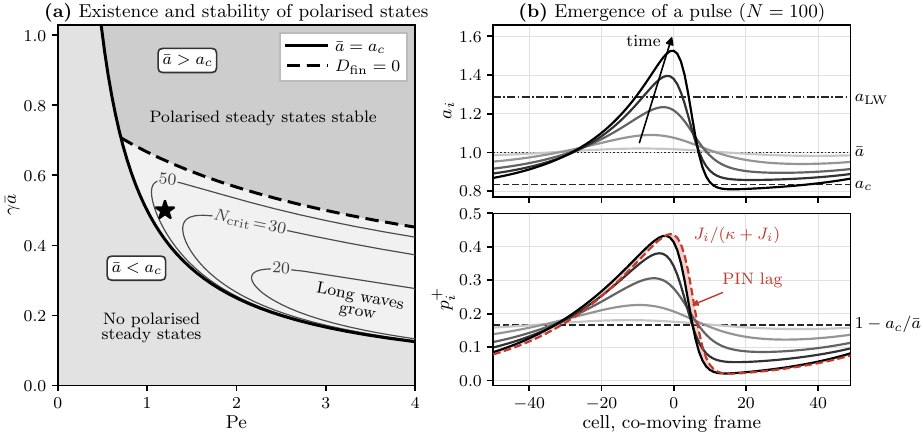}%
    \caption{\textbf{Stability of uniform canalisation and emergence of a travelling pulse.} \textbf{(a)} Long waves grow in the band $a_c<\bar a<a_{\mathrm{LW}}$ \eqref{eq:ring_unstable_interval}, so rings with $N>N_{\mathrm{crit}}$ (contours, from the lattice eigenvalues) are unstable. \textbf{(b)} For $N=100$ cells (star in (a)), a pulse grows (increasing values of time $\theta$, light to dark) as PIN $p_i^+$ lags behind its QSSA value $J_i/(\kappa+J_i)$ (red dashed, final profile). Here, $\delta=0.5$, and $(\operatorname{Pe},\gamma,\bar a)=(1.2,0.5,1)$ in (b).}
    \label{fig:ring_stability}
\end{figure}

To see how small circulating auxin variations can grow, we return to the continuum equations \eqref{eq:outer_dms_polarised_implicit} for (P$^+$); (P$^-$) follows by reflection. As in \cref{sec:dirichlet_transient}, $a^{(0)}$ depends only on the co-moving coordinate $z = x - \operatorname{Pe} \tau$, and $a^{(1)}$ grows linearly in $\tau$ along each characteristic. With fixed boundary values (\cref{sec:dirichlet}), every characteristic leaves the domain while the correction $\epsilon a^{(1)}$ is still $\mathcal O(\epsilon)$. On the ring, the profile keeps circulating, and after a time $t=\epsilon\tau=\mathcal O(1)$ the correction $\epsilon a^{(1)}$ becomes as large as the leading-order term $a^{(0)}$. Retaining $t$ as a second independent time variable in the discrete multiple-scales expansion removes this secular growth (\cref{app:ring_slow}) and leads to the slow evolution equation
\begin{equation}\label{eq:ring_slow}
    \mathcal A_t=\partial_z\big[D_{\mathrm{fin}}(\mathcal A)\,\mathcal A_z\big],
    \qquad a(x,t)=\mathcal A\big(x-\operatorname{Pe}t/\epsilon,t\big)+\mathcal O(\epsilon).
\end{equation}
Equation \eqref{eq:ring_slow} captures the slow evolution of the auxin profile, provided the profile stays above and bounded away from $a_c$ and the direction of polarisation does not change. The effective diffusivity is
\begin{equation}\label{eq:ring_Dfin}
    D_{\mathrm{fin}}(a) = \underbrace{1 + \frac{\operatorname{Pe}}{2} + \frac{a_c}{a-a_c}}_{D_{\mathrm{QSSA}}(a)} -\frac{\operatorname{Pe}}{\sigma(a)} \frac{\operatorname{Pe}a_c}{a}, \qquad \sigma(a) = \gamma\operatorname{Pe} (a-a_c).
\end{equation}
The terms of $D_{\mathrm{QSSA}}$ are positive, so they act to smooth out concentration variations, as discussed in \cref{sec:outer_dms_polarised_correction}. The remaining, negative term comes from PIN lag: membrane PIN takes time to follow changes in the auxin flux. Consider a travelling auxin pulse as in \cref{fig:ring_stability}(b). At its advancing front, auxin and flux are rising, but PIN has not yet caught up, so it lies below its QSSA value $J_i/(\kappa+J_i)$. There, cells therefore export less auxin than the QSSA predicts, and auxin accumulates at the front. Behind the crest, auxin is falling, but PIN remains above its QSSA value, so these cells keep exporting and become further depleted. PIN lag therefore amplifies the pulse, and the negative term in \eqref{eq:ring_Dfin} captures this effect, opposing the smoothing by $D_{\mathrm{QSSA}}$. Under the QSSA, PIN has no lag, so the negative term vanishes and the effective diffusivity reduces to $D_{\mathrm{QSSA}}>0$, which dampens long-wave perturbations. Any instability of uniform canalisation therefore requires a nonzero PIN response time.

Linearising \eqref{eq:ring_slow} about $\bar a$ gives the growth rate $\lambda=-D_{\mathrm{fin}}(\bar a)\ell^2$ on the slow time $t$, for a fixed nonzero macroscale wavenumber $\ell$. Long waves grow precisely when
\begin{equation}\label{eq:ring_unstable_interval}
    a_c<\bar a<a_{\mathrm{LW}}, \qquad a_{\mathrm{LW}}=\frac{\delta+\sqrt{\delta^2+8\delta(\operatorname{Pe}+2)}}{2\gamma(\operatorname{Pe}+2)}.
\end{equation}
Replacing $\gamma$ with $\delta/(\operatorname{Pe}a_c)$, \eqref{eq:ring_Dfin} becomes
\begin{equation}\label{eq:ring_near_threshold}
    D_{\mathrm{fin}}(\bar a)=\frac{a_c}{\bar a-a_c}\left(1-\frac{\operatorname{Pe}^2}{\delta}\right)+1+\frac{\operatorname{Pe}}{2}+\frac{\operatorname{Pe}^2}{\delta}\frac{a_c}{\bar a}.
\end{equation}
Only the first term can be negative, and it dominates just above the polarisation threshold $a_c$, so long waves grow for some $\bar a$ exactly when $\operatorname{Pe}^2>\delta$. This condition compares the transport speed $\operatorname{Pe}$ with the speed $\sqrt{\delta}$ at which small auxin--PIN disturbances propagate in the near-critical system (\cref{sec:outer_mesoscopic_inner}). In dimensional terms, this is $\hat\nu\hat P>\sqrt{\hat D\hat\delta}$: over the membrane-PIN removal time $1/\hat\delta$, active transport carries auxin a distance $\hat\nu\hat P/\hat\delta$, beyond the diffusive spread $\sqrt{\hat D/\hat\delta}$. Instability is nevertheless confined near $a_c$: at higher auxin concentrations, PIN relaxes faster and its destabilising lag weakens, restoring stability above $a_{\mathrm{LW}}$. Uniform canals that carry enough auxin are therefore stable, and pulses can grow from small perturbations only for $a_c<\bar a<a_{\mathrm{LW}}$.

On a ring of $N$ cells, the longest wave has wavenumber $2\pi/N$, so whether a ring is unstable depends on how short an unstable wave can be, which \eqref{eq:ring_slow} cannot tell us. Linearising the discrete system \eqref{eq:nd_system} about (P$^+$) gives three eigenvalues for each wavenumber $k$ (\cref{app:ring_discrete}). Two describe PIN relaxing on the membranes, at the rates $\delta$ and $\sigma(\bar a)$ for long waves. The third, $\mu_+(k)$, describes auxin. With $\iota^2=-1$, it has the long-wave expansion
\begin{equation}\label{eq:ring_longwave}
    \mu_+(k)=-\iota\operatorname{Pe}k-D_{\mathrm{fin}}(\bar a)k^2+\mathcal O(k^3)\qquad\text{as }k\to0,
\end{equation}
on the fast timescale $\theta=t/\epsilon^2$. This agrees with the continuum description \eqref{eq:ring_slow} for $k=\epsilon\ell$: long waves are carried at speed $\operatorname{Pe}$ and grow when $D_{\mathrm{fin}}<0$. The full dispersion relation (see \cref{app:ring_discrete}) shows that they grow only up to a critical wavenumber, $0<|k|<k_c$. Indeed, growth relies on PIN lagging behind a passing auxin bump, with too little PIN at its front and too much behind it. In this case, a small auxin bump passes through each cell before PIN can respond, leaving the PIN distribution largely unchanged. Without reinforcement, the auxin bump is smoothed out by diffusion between neighbouring cells. A ring is therefore unstable only if its longest wave, with wavenumber $2\pi/N$, lies in this band, that is, if $N>N_{\mathrm{crit}}=2\pi/k_c$, shown as contours in \cref{fig:ring_stability}(a). Closed loops shorter than $N_\text{crit}$ would therefore keep uniform canals, while longer loops can form pulses.

The slow equation \eqref{eq:ring_slow} cannot determine this short-wavelength cutoff or the subsequent nonlinear saturation of the instability. When $D_{\mathrm{fin}}<0$, \eqref{eq:ring_slow} becomes backward parabolic, predicting ever faster growth as the wavelength decreases, beyond the range of its long-wave derivation. The continuum model therefore identifies the onset of the long-wave instability, but does not provide a well-posed governing equation for the formation of travelling pulses.

\subsection{Travelling auxin pulses}
\label{sec:ring_pulses}

\begin{figure}[!htbp]
    \centering
    \includegraphics[width=\linewidth]{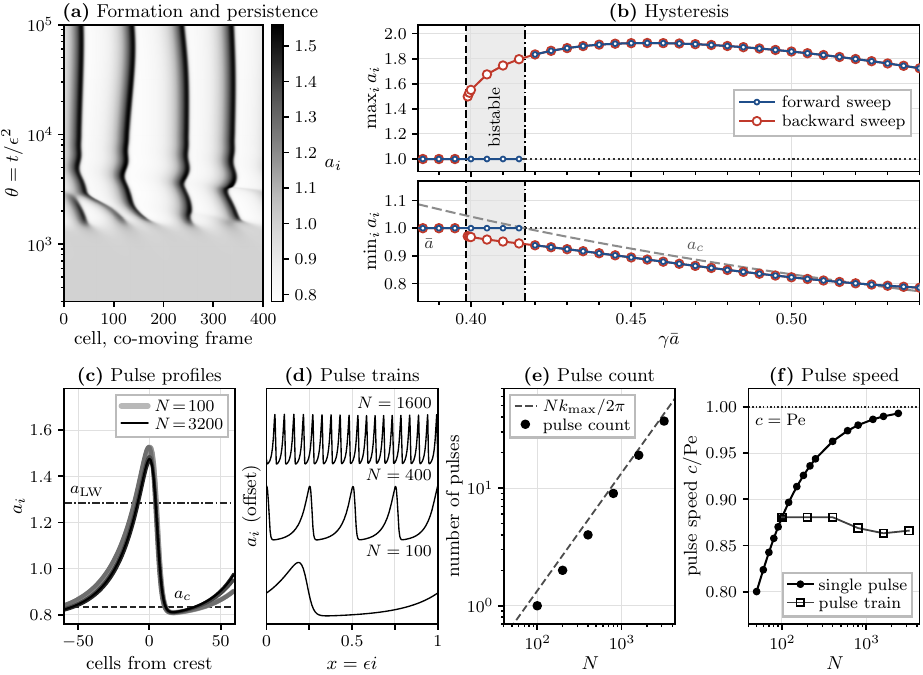}%
    \caption{\textbf{Travelling auxin pulses on a ring.} \textbf{(a)} Pulse formation on $N=400$ cells, in a co-moving frame of reference. Five pulses form and four persist. \textbf{(b)} Crest and trough of the late state on $N=400$ cells, as $\gamma$ increases and then decreases. The pulse collapses at the dashed line. Uniform states, $a_i=\bar a$, lose stability at the dash-dotted line and are dotted beyond it. \textbf{(c--e)} Crest-aligned profiles for $N=100$, $200$, \dots, $3200$ (light to dark), offset whole rings, and pulse counts, at $\theta=10^5$. The dashed line in (e) is $N$ over the fastest-growing wavelength $2\pi/k_{\max}$. \textbf{(f)} Speeds of a single pulse on a ring of $N$ cells and of the trains in (c--e). Here, $(\operatorname{Pe},\gamma,\delta,\bar a)=(1.2,0.5,0.5,1)$, except for $\gamma$, which varies in (b).}
    \label{fig:ring_pulses}
\end{figure}

The continuum equations cannot describe how the instability saturates, so we use the discrete model \eqref{eq:nd_system} on the ring to find what replaces uniform canalisation. At the reference parameters, small perturbations develop into travelling pulse trains (\cref{fig:ring_pulses}(a)). The fastest-growing admissible mode predicts the initial pulse count, but some pulses are then lost, and the spacing of the rest equalises, with no further loss over the interval shown. Across the ring sizes studied, the final spacings of approximately $84$--$100$ cells remain close to the fastest-growing wavelength of approximately $75$ cells (\cref{fig:ring_pulses}(e)), so linear instability sets a spacing that persists in the developed pattern.

Each pulse has a long rising tail and a steep falling front (\cref{fig:ring_stability}(b), \cref{fig:ring_pulses}(c)). At the reference parameters, the crest exceeds $a_{\mathrm{LW}}$ and the trough lies just below $a_c$, which suggests that growth saturates once both extremes have left the unstable interval \eqref{eq:ring_unstable_interval}. The flux stays positive throughout, so PIN keeps a single orientation, with weak allocation between pulses: canalisation persists in one direction while auxin becomes strongly nonuniform.

The scales of the pattern are set on the lattice. The pulse spacing and width are fixed numbers of cells, independent of $N$. Pulse profiles coincide for different ring sizes, and longer rings hold more pulses (\cref{fig:ring_pulses}(c--e)). Although they span many cells, the pulses are therefore cell-scale structures, with width $\mathcal O(\epsilon)$ in $x=\epsilon i$. In a tissue, their spacing would be set by the properties of the cells, not by the size of the tissue. The pulses also travel more slowly than the speed $\operatorname{Pe}$ of uniform canalisation, although a single pulse approaches it as the ring lengthens (\cref{fig:ring_pulses}(f)). On the longest rings tested, however, small perturbations split a single pulse into several.

The sweeps in \cref{fig:ring_pulses}(b) also show hysteresis. As $\gamma$ increases at fixed mean concentration, a finite-amplitude pulse appears at the auxin threshold, where $a_c = \bar a$. As $\gamma$ decreases again, the pulse persists below this threshold, coexisting with the stable unpolarised state, before disappearing. A tissue could therefore retain moving auxin pulses after its auxin level has fallen below the level needed to start them. These sweeps provide numerical evidence for bistability, but do not identify the unstable branch or establish that the pulse disappears in a saddle-node bifurcation. Unlike the stationary zero-flux spikes of Part~1, these pulses do not allow PIN to be treated as quasi-steady: each cell continually recruits and removes PIN as the wave passes, so shape, speed and PIN history must be determined together. The moderate crests and fixed cell-scale widths also supply no large-amplitude limit as $N$ increases. The stationary spike construction of Part~1 therefore does not directly extend, and we have no closed analytical prediction for the crest, the trough or the value of $\gamma$ at which the pulse disappears.

The continuum equations rest on two separations of scale, and the mature pulse trains violate both. The profile must vary over many cells, but the pulses are a fixed number of cells wide. PIN must also adjust quickly compared with the auxin variations it sees, but over the PIN relaxation time $1/\sigma$, auxin travels a distance $\operatorname{Pe}/\sigma$, comparable to the pulse width. In addition, the trough dips below $a_c$, where the polarised description no longer applies. The continuum equations therefore capture the onset of the instability and its dependence on PIN lag, but not the pulses it produces, and longer rings do not bring them within reach.

\section{Travelling pulses and reflection at impermeable walls}
\label{sec:noflux}

Dirichlet boundary conditions supply and remove auxin (\cref{sec:dirichlet}); here, we consider no-flux boundary conditions, which do neither ($J_0=J_N=0$). As on the ring, the mean concentration $\bar a$ is conserved, but auxin can no longer circulate, so uniform canalisation is impossible. Instead, the discrete model develops a pulse that repeatedly crosses the domain and reverses polarity at the boundaries (\cref{fig:noflux_onset}(c)). We ask how the boundaries change the onset of instability, how auxin spreads inside the pulse, and how the pulse is reflected.

\subsection{Steady state and oscillatory onset}
\label{sec:noflux_steady}
\label{sec:noflux_onset}

As on the ring, we begin with the steady states. Below $a_c$, a discrete boundary calculation gives $a_x=0$ at both boundaries, while for the near-critical system it gives $M=0$, from which $u_x=0$ follows (see \cref{app:noflux_endpoint}). At steady state, conservation implies a constant flux, which must therefore vanish throughout the domain. Both descriptions then give a uniform concentration and vanishing polarity, recovering
\begin{equation}\label{eq:noflux_uniform_steady}
    (\mathrm U):\qquad a=\bar a,\qquad p^\pm=0,\qquad J=0.
\end{equation}
The polarised states (P$^\pm$) of the ring are excluded because a uniformly polarised branch carries nonzero flux and cannot match a no-flux boundary condition. The same argument holds on the lattice: with $J_0=J_N=0$, steady conservation gives $J_i=0$ for every $i$, so no PIN is recruited and neighbouring cells have equal concentrations. State (U) is therefore the only steady state, for any mean concentration $\bar a$.

We next ask when (U) loses stability. On the ring, a uniform PIN bias grows into directed transport as soon as $\bar a>a_c$ (\cref{sec:ring_linear}) but, with no-flux boundaries, such a polarity would drive auxin into one of them. Linearising the discrete model about (U) (\cref{app:noflux_stability}) shows that (U) loses stability at
\begin{equation}\label{eq:noflux_stability_threshold}
    \bar a^{\mathrm{NF}}_{\mathrm{crit}} = a_c+\frac{h_1}{\gamma\operatorname{Pe}} = a_c+\frac{\pi^2}{\gamma\operatorname{Pe}N^2}+\mathcal O(N^{-4}),
\end{equation}
through the complex pair $\mu=\pm \iota \sqrt{\delta h_1}$, where $h_1 = 4\sin^2 (\pi/(2N))$. The no-flux boundaries therefore only perturb the ring threshold $a_c$, by $\mathcal O(N^{-2})$, but the instability becomes oscillatory, with waves travelling at speed $\sqrt\delta$. Biologically, closing both boundaries therefore hardly changes the auxin level at which transport starts, but transport then oscillates instead of flowing steadily.

The speed of these waves is not the one we might expect from our earlier analysis. Neither regime of \cref{sec:outer_dms_independent} gives this speed: unpolarised auxin diffuses, and polarised auxin travels at speed $\operatorname{Pe}$. The near-critical system \eqref{eq:critical_pde_fixed_frame} does carry waves at speed $\sqrt\delta$, but it was derived for a layer of spatial width $\mathcal O(\epsilon^{1/2})$ with $a_i-a_c=\mathcal O(\epsilon^{1/2})$, whereas here the whole domain lies within $\mathcal O(\epsilon^2)$ of $a_c$. We therefore repeat the derivation of \cref{sec:outer_dms_independent} about (U), with $\bar a-a_c=\epsilon^2\Lambda$, rescaling $u$ and $M$ as $a_i=a_c+\epsilon^2(\Lambda+u_i)$ and $p_i^+-p_{i+1}^-=\epsilon^2M_i$. At leading order (\cref{app:noflux_onset_continuum}),
\begin{equation}\label{eq:noflux_L0}
    u_\tau+\kappa M_x=0,\qquad M_\tau+\gamma u_x=0,
\end{equation}
\begin{figure}[!tbp]
    \centering
    \includegraphics[width=\linewidth]{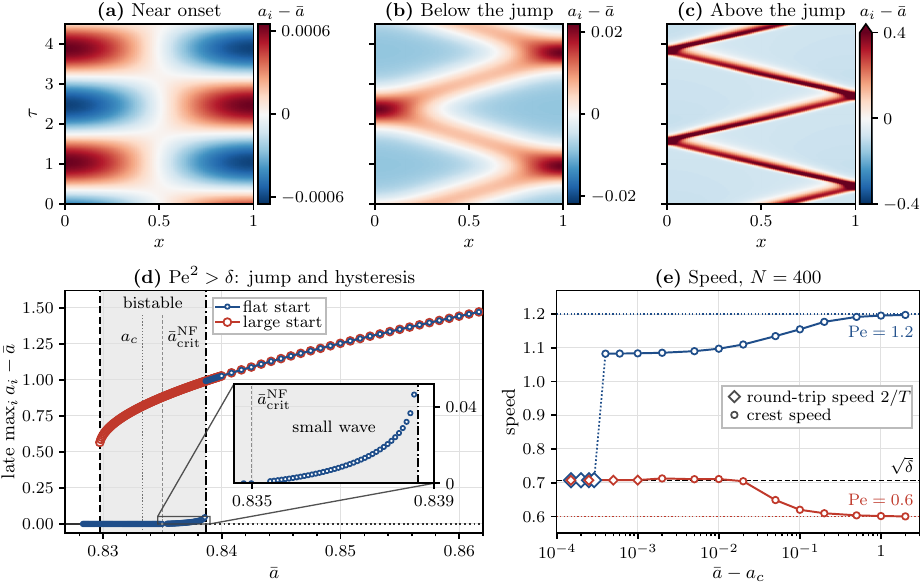}%
    \caption{\textbf{With no-flux walls, the onset is oscillatory. For $\operatorname{Pe}^2>\delta$, we have hysteresis.} \textbf{(a)} Just above the onset $\bar a^{\mathrm{NF}}_{\mathrm{crit}}$ \eqref{eq:noflux_stability_threshold}, auxin forms a standing wave. \textbf{(b)} Below the jump, a small wave bounces between the boundaries; \textbf{(c)} above it, a large pulse does the same (colour scale saturated). \textbf{(d)} A large pulse (red) persists down to the dashed line, below $a_c$, but a nearly flat start (blue; auxin perturbed by $10^{-6}$) jumps to it only at the dash-dotted line. \textbf{(e)} The speed moves from $\sqrt\delta$ towards $\operatorname{Pe}$, abruptly for $\operatorname{Pe}^2>\delta$, gradually for $\operatorname{Pe}^2<\delta$; $T$ is the period on $\tau$. Here, $N=100$ at the reference parameters, with $\bar a-a_c=0.0019$, $0.0047$ and $0.0057$ in (a--c), except $N=400$, and $\gamma\operatorname{Pe}=0.6$ in (e).}
    \label{fig:noflux_onset}%
\end{figure}%
which is \eqref{eq:critical_pde_fixed_frame} linearised about $u=0$, now derived for the whole domain.

Eliminating $M$ gives the wave equation $u_{\tau\tau}=\delta u_{xx}$, with $u_x=0$ at the boundaries. This continuum description captures reflection at the walls: the boundaries turn the coupled auxin--PIN signals into standing waves of period $2/\sqrt\delta$, as in the small oscillation of \cref{fig:noflux_onset}(a).

Beyond onset, the discrete model shows two transitions, separated by the same comparison of speeds as on the ring. For $\operatorname{Pe}<\sqrt{\delta}$, the oscillations grow continuously into sharper bouncing pulses, and their speed shifts gradually from $\sqrt{\delta}$ towards $\operatorname{Pe}$ (\cref{fig:noflux_onset}(e)). For $\operatorname{Pe}>\sqrt{\delta}$, the small-wave branch instead gives way abruptly to a large pulse, which persists as $\bar a$ is decreased, even below $a_c$, where (U) is stable (\cref{fig:noflux_onset}(d)). Therefore, as on the ring, a transport pattern needs less auxin to persist than to form.

The transitions differ because, for $\operatorname{Pe}>\sqrt{\delta}$, the subcharacteristic condition \eqref{eq:critical_pde_subcharacteristic} fails, so the uniform polarised states of the near-critical system are unstable: the nonzero response of PIN amplifies spatial variations. Consistently, a parameter survey detected hysteresis only for $\operatorname{Pe}>\sqrt{\delta}$, with larger domains needed nearer $\operatorname{Pe}=\sqrt\delta$. The coexistence of (U) with a large pulse, however, is a numerical result, not a consequence of this local instability.

\subsection{A continuum interior within the large pulse and discrete reflections at the boundaries}
\label{sec:noflux_pulse}

\begin{figure}[!tbp]
    \centering
    \includegraphics[width=\linewidth]{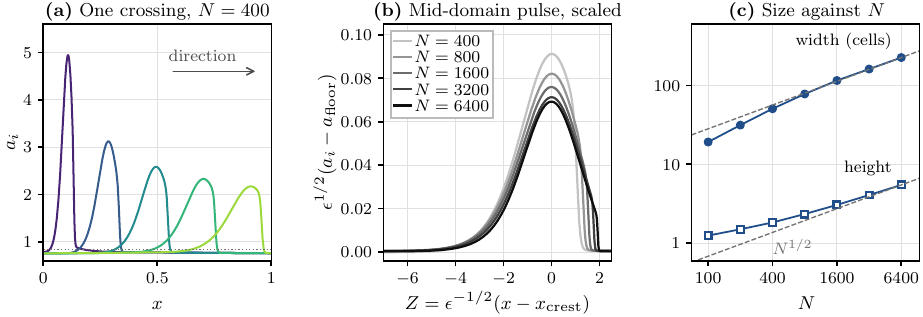}%
    \caption{\textbf{Pulse shape and scaling between no-flux boundaries.} \textbf{(a)} During one rightward crossing, the crest falls; dotted, $a_c$. \textbf{(b)} Rescaled as in \eqref{eq:noflux_bulk_scaling}, mid-domain profiles approach a common shape. \textbf{(c)} Width at half height and height above the floor, at mid-domain; dashed, $N^{1/2}$. The measured floor is the median of $a_i$ over cells farther than $0.3$ of the domain length from the crest. Here, $(\operatorname{Pe},\gamma,\delta,\bar a)=(1.2,0.5,0.5,1)$.}
    \label{fig:noflux_pulse}
\end{figure}

We now turn to the large pulse that forms beyond the onset of the oscillatory instability (\cref{fig:noflux_onset}(c)), and ask how it differs from the pulses on the ring. The ring pulses kept their shape as they travelled and were a fixed number of cells wide, which placed them outside the continuum description (\cref{sec:ring_pulses}). The pulse between no-flux boundaries instead has a long tail over which auxin rises gradually, a steep falling front, and a weakly polarised floor close to $a_c$. Its shape is not fixed: during each crossing, it spreads out and its crest falls (\cref{fig:noflux_pulse}(a)), and each reflection concentrates the auxin again into a sharper returning pulse.

In our simulations, collisions with no-flux boundaries reduce any number of pulses to one, whereas longer rings accommodate more pulses. This single pulse carries all the auxin above the floor, an excess $(\bar a-a_{\mathrm{floor}})N$ that grows in proportion to $N$, so the pulse must grow with the domain. Both its width in cells and its height above the floor grow approximately as $N^{1/2}$ at the larger tested domain sizes (\cref{fig:noflux_pulse}(c)), and rescaling both by $N^{1/2}$ brings the mid-domain profiles towards a common shape (\cref{fig:noflux_pulse}(b)). The pulse therefore spans increasingly many cells, while its width in $x=\epsilon i$, of order $\epsilon^{1/2}$, still shrinks. This separation of scales allows a continuum description of its smooth interior, where auxin is well above $a_c$.

The polarised continuum equations \eqref{eq:outer_dms_polarised_implicit} explain both the $N^{1/2}$ scaling and the spreading, once auxin is large. As $a$ grows, PIN saturates and relaxes quickly, since its rate $\sigma(a)=\gamma\operatorname{Pe}(a-a_c)$ grows with $a$. The lag term $\operatorname{Pe}\Theta$ and the term $a_c/(a-a_c)$ in $D_{\mathrm{QSSA}}$ then both vanish, and the effective diffusivity \eqref{eq:ring_Dfin} tends to the constant $D_\infty\coloneqq 1+\operatorname{Pe}/2>0$. Inside the pulse, auxin is therefore carried at speed $\operatorname{Pe}$ and spread by ordinary diffusion. A crossing takes a time of order $N/\operatorname{Pe}$ on the timescale $\theta$, during which diffusion spreads the pulse over $\mathcal O(\sqrt N)$ cells, so the excess auxin, of order $N$, gives a height of order $\sqrt N$. In the macroscale variable, we therefore write
\begin{equation}\label{eq:noflux_bulk_scaling}
    a=\epsilon^{-1/2}A^{(0)}(Z,\tau)+\mathcal O(1),\qquad Z=\frac{x-X(\tau)}{\epsilon^{1/2}},
\end{equation}
where $X(\tau)$ is the position of the pulse. Because the pulse is only $\epsilon^{1/2}$ wide, the $\mathcal O(\epsilon)$ diffusion of \eqref{eq:outer_dms_polarised_a1} enters at leading order in this frame, and a discrete multiple-scales calculation (see \cref{app:noflux_bulk}) gives
\begin{equation}\label{eq:noflux_bulk_leading}
    X_\tau=\operatorname{Pe},\qquad A^{(0)}_\tau=D_\infty A^{(0)}_{ZZ}.
\end{equation}
This description fails near the floor, where auxin is $\mathcal O(1)$ and close to $a_c$, and at the front, which stays sharp on the cell scale.

Reflection itself takes place in the last few cells before a boundary, where auxin and PIN both evolve on the timescale $\theta$. As the pulse arrives, auxin accumulates in the terminal cells, because the boundary admits no outflow, while the PIN facing the boundary loses its recruiting flux and decays. The rising concentration there opposes the incoming flux until it reverses; the reversed flux then recruits PIN on the inward-facing membranes, which reinforces the return flow and sends the pulse back (\cref{app:noflux_endpoint}). Unlike a reservoir, which lets auxin through, the cells near the boundary must store auxin and redirect transport. As this happens within only a few cells, neither a continuum description nor a quasi-steady elimination of PIN applies there, so the reflected pulse does not correspond to a straightforward boundary condition on the continuum equations, to the best of our understanding.

\section{Summary}
\label{sec:summary}

In this study, we asked how with-the-flux feedback organises auxin transport along a file of cells. We found that an auxin threshold, $a_c=\kappa/\operatorname{Pe}$, organises the dynamics (\cref{sec:outer_dms_independent}). Below it, auxin obeys a nonlinear diffusion equation on the diffusive time $t$. Above it, the domain polarises and auxin is carried at speed $\operatorname{Pe}$ on the faster time $\tau=t/\epsilon$. In both regimes, PIN is quasi-steady at leading order, because it relaxes much faster than auxin evolves. \Cref{fig:conclusion} and \cref{tab:regimes} summarise these and the other regimes we identified.

Two features of the PIN dynamics nevertheless survive this reduction. First, the direction of transport is not set by the auxin field. PIN selects it in a fast initial layer, pointing down the auxin gradient unless an opposing PIN bias is strong enough (\cref{sec:fast_initial_pin_selection}). The continuum equations then carry the selected direction as data. Second, the PIN lag decides whether a transported auxin profile smooths out or sharpens. Leading-order transport leaves the profile's shape unchanged and, at the next order, the PIN lag can overcome smoothing when $\operatorname{Pe}^2>\delta$. Both scalar descriptions fail around $a_c$. There, in a layer of spatial width $\mathcal O(\epsilon^{1/2})$, auxin and polarity evolve together and are governed by the near-critical system of \cref{sec:outer_mesoscopic_inner}.

Because polarised transport has a direction, the boundaries of the domain enter at leading order. With fixed reservoir concentrations (\cref{sec:dirichlet}), the inflow reservoir sets an auxin plateau in the bulk, and a discrete layer a few cells wide absorbs the outflow value. Matching this layer to the bulk satisfies both reservoir conditions without imposing them on the transport equation. When both reservoirs are above $a_c$, the domain supports transport in either direction. The state that carries auxin down the imposed gradient is always linearly stable, but the counter-gradient state is stable only when the reservoir concentrations are sufficiently close. It loses stability through an oscillatory instability of its rising outflow boundary layer, which the continuum equations do not capture.

On a periodic ring (\cref{sec:periodic_discrete_comparison}), only uniform steady states exist. Uniform canalisation just above $a_c$ is unstable to long waves exactly when $\operatorname{Pe}^2>\delta$, because PIN lag opposes the smoothing by diffusion. The slow continuum equation captures the onset of this instability, but not the short-wave cutoff. This cutoff comes from the lattice and sets a minimal ring size $N_{\mathrm{crit}}$ for the instability to occur. Beyond onset, the instability develops into travelling pulses of fixed width in cells, which lie outside the continuum description.

Between no-flux boundaries (\cref{sec:noflux}), auxin can no longer circulate, so uniform canalisation is impossible. The unpolarised state loses stability slightly above $a_c$, through standing auxin--PIN waves with period $2/\sqrt \delta$. Beyond onset, a single pulse bounces between the boundaries. Unlike the ring pulses, this pulse must carry all the excess auxin, so its width and height grow approximately as $N^{1/2}$. Its smooth interior therefore admits a continuum description, in which transport at speed $\operatorname{Pe}$ carries the pulse and diffusion spreads it, while its front and its reflection at each boundary remain discrete.

Hysteresis appears in all three settings. With fixed reservoirs, both transport directions can be stable, and a file keeps its transport direction as a reservoir changes slowly, even against the imposed concentration difference, until that state loses stability. On the ring, and between no-flux boundaries when $\operatorname{Pe}>\sqrt\delta$, an established pulse persists below the polarisation threshold, where the unpolarised state is stable. In each case, a transport pattern, once established, persists under conditions in which it would not form.

\begin{table}[tbp]
\centering
\caption{\textbf{Spatial regimes and reduced descriptions.} Widths are in $x=\epsilon i$, so $\mathcal O(\epsilon)$ is a fixed number of cells.}
\label{tab:regimes}
\footnotesize
\setlength{\tabcolsep}{3.5pt}
\begin{tabular}{@{}llllllll@{}}
\toprule
Region & Width & $a-a_c$ & PIN size & PIN treatment & Timescale & Reduced description & § \\
\midrule
Unpolarised outer & $\mathcal O(1)$ & $\mathcal O(1)<0$ & $\mathcal O(\epsilon)$ & Quasi-steady & $t$ & Nonlinear diffusion & §\ref{sec:outer_dms_solvability} \\
Polarised outer & $\mathcal O(1)$ & $\mathcal O(1)>0$ & $\mathcal O(1)$ & Quasi-steady & $\tau=t/\epsilon$ & Advection & §\ref{sec:outer_dms_solvability} \\
Critical layer & $\mathcal O(\epsilon^{1/2})$ & $\mathcal O(\epsilon^{1/2})$ & $\mathcal O(\epsilon^{1/2})$ & Dynamic & $\tilde\tau=t/\epsilon^{3/2}$ & Auxin--PIN PDEs & §\ref{sec:outer_mesoscopic_inner} \\
Initial PIN selection & $\mathcal O(1)$ & $\mathcal O(1)$ & $\mathcal O(\epsilon)$ & Dynamic & $\theta=t/\epsilon^2$ & Polarity ODE for PIN & §\ref{sec:fast_initial_pin_selection} \\
Polarity reversals & $\mathcal O(\epsilon)$ & $\mathcal O(1)>0$ & $\mathcal O(1)$ & Dynamic & $\theta$ & Full discrete system & §\ref{sec:polarity_switch_layers} \\
Outflow layer & $\mathcal O(\epsilon)$ & $\mathcal O(1)$ & $\mathcal O(1)$ & Quasi-steady & $\tau$ & Linear recurrence & §\ref{sec:dirichlet_discrete_boundary_layer} \\
Travelling ring pulse & $\mathcal O(\epsilon)$ & $\mathcal O(1)$ & $\mathcal O(1)$ & Dynamic & $\theta$ & Full discrete system & §\ref{sec:ring_pulses} \\
No-flux onset & $\mathcal O(1)$ & $\mathcal O(\epsilon^2)$ & $\mathcal O(\epsilon^2)$ & Dynamic & $\tau$ & Linear wave equation & §\ref{sec:noflux_onset} \\
No-flux pulse interior & $\mathcal O(\epsilon^{1/2})$ & $\mathcal O(\epsilon^{-1/2})$ & $\mathcal O(1)$ & Quasi-steady & $\tau$ & Advection--diffusion & §\ref{sec:noflux_pulse} \\
No-flux boundary & $\mathcal O(\epsilon)$ & $\mathcal O(1)$ & $\mathcal O(1)$ & Dynamic & $\theta$ & Full discrete system & §\ref{sec:noflux_pulse} \\
\bottomrule
\end{tabular}
\end{table}

\section{Discussion}
\label{discussion}

In this second of two studies, we have extended the multiscale analysis of Part 1 \cite{paper1} from up-the-gradient to with-the-flux feedback. Together, the two parts show that whether a continuum description holds is not a property of the transport rules alone: it depends on the stage of the dynamics, on the region of the tissue, and on what happens at its boundaries. In both models, continuum equations describe the dynamics where auxin varies over many cells, while the lattice must be retained where it varies over only a few cells.

The clearest contrast between the two parts concerns the elimination of PIN. In the up-the-gradient model, imposing quasi-steady PIN changed how many spikes formed far above onset, and when they formed, but neither their structure nor the pattern-forming instability. Here, imposing the QSSA changes the dynamics qualitatively. On the ring, uniform canalisation becomes stable and no travelling pulses form. PIN lag is therefore part of the mechanism that creates leading-order structures. Even the brief initial PIN transient matters, because it selects the direction of transport, which the quasi-steady balances leave undetermined. Thus, contrary to Part 1, fast PIN dynamics cannot in general be eliminated on account of their speed alone: the consequences of the QSSA depend on the PIN feedback mechanism and on the dynamical regime considered.

The boundaries of the domain also play a larger role here than in Part~1. There, a periodic domain was a natural idealisation, because up-the-gradient patterning is local. With-the-flux feedback instead carries auxin along the whole domain in one direction, so the boundary conditions enter the leading-order dynamics. How they enter the continuum description then depends on the regime that reaches them. Below the auxin threshold, boundary conditions can be imposed directly on the diffusion equation. Above it, the transport equation accepts data only at its upstream boundary, so the downstream boundary needs a discrete layer a few cells wide to match the boundary condition. When this layer is quasi-steady, as between fixed reservoirs, it can be solved exactly and matched to the bulk. When it is not, as when a pulse reaches a no-flux boundary, only the full discrete equations can resolve it.

In both parts, many of the structures that matter most are only a few cells wide. The spikes of Part 1 kept their width fixed in cells as the tissue grew, so only the lattice could describe their shape. Here, outflow layers, internal polarity reversals, ring pulses and reflections at no-flux boundaries are all leading-order discrete structures. Agreement of a continuum model at onset therefore does not establish its validity for the pattern that follows.

History dependence is a second common thread. In Part 1, spikes persisted once formed, even when active transport fell below the level needed to create them. Here, established transport directions and pulses likewise persist under conditions in which they would not form. In both models, maintaining a pattern is therefore less demanding than initiating it, so changes in auxin availability or boundary conditions need not erase an established pattern or reverse its direction. This may provide a form of robustness for auxin transport patterns.

The present study considers transport along a prescribed one-dimensional file of identical cells, with fixed cellular PIN pools and no bulk auxin production or degradation. These assumptions allow us to isolate the consequences of transport feedback, but leave several biological questions open. Introducing auxin production and degradation would test whether the observed hysteresis survives changes in local auxin supply and removal. Extending the analysis to two-dimensional tissues would allow us to investigate how polarity selection and boundary constraints influence the formation of transport paths, beyond the organisation of transport along an existing file. Within the present model, the continuum equations do not determine the nonlinear dynamics of sharp fronts and polarity reversals. Coupling discrete descriptions of these local regions to the surrounding continuum would be a natural next step towards a reduced model of auxin patterns.

To conclude, our two-part study shows that continuum descriptions can be derived systematically from cellular transport rules, but that no single description holds throughout the dynamics. Using the discrete method of multiple scales, we have derived auxin transport equations in identifiable regimes and established which features of PIN dynamics they must retain. However, the patterns that form can invalidate these reductions: smooth profiles develop sharp structures, and the separation of timescales between PIN and auxin can disappear. The fate of a tissue-wide auxin pattern can therefore rest on just a few cells, and on how quickly they reposition their PIN.

\appendix
\crefalias{section}{appendix}
\crefalias{subsection}{appendix}
\renewcommand{\theHsection}{\Alph{section}}
\makeatletter
\newcommand{\section@word}{\appendixname~}
\renewcommand{\@seccntformat}[1]{\csname #1@word\endcsname\csname the#1\endcsname\quad}
\makeatother

\section{Fredholm solvability for the outer difference equations}

\subsection{The Fredholm Alternative Theorem}
\label{app:outer_dms_fredholm}
We give the solvability calculation first used in \cref{sec:outer_dms_independent}, and then throughout this study, following the discrete Fredholm formulation of Agostinelli et al.~\cite[Appendix~A]{Agostinelli2026}. On the polarised branch, the order-$\epsilon$ conservation equation \eqref{eq:outer_dms_polarised_order_eps} is
\begin{equation}\label{eq:app_outer_dms_forcing}
    (\mathcal D J^{(1)})_i=h[a], \qquad \text{where} \qquad  (\mathcal Dv)_i \coloneqq v_{i-1}-v_i, \quad \text{and} \quad h[a]\coloneqq a_\tau+\partial_xJ^{(0)}.
\end{equation}
In this difference equation, $x$ and $\tau$ act as parameters, and $\mathcal D$ acts only on the cell index $i$. The forcing $h[a]$ is the same for every $i$, because $a$ and $J^{(0)}$ do not depend on $i$ (\cref{sec:outer_dms_leading}). To formally apply the Fredholm Alternative Theorem (FAT), we introduce the shift operator $(Ev)_i \coloneqq v_{i+1}$. With this notation, we have $\mathcal D=E^{-1}-I$, where $I$ is the identity operator. We work with $N_s$-periodic sequences, with $N_s$ fixed independently of $\epsilon$ and $N$. For such sequences, a suitable inner product is
\begin{equation}
    \langle v,w\rangle=\frac{1}{N_s}\sum_{i=0}^{N_s-1}v_i\overline{w_i}.
\end{equation}
To obtain a solvability condition via FAT, we must first determine the adjoint operator. Relabelling the index and using periodicity gives
\begin{equation}
    \langle Ev,w\rangle =\frac{1}{N_s}\sum_{i=0}^{N_s-1}v_{i+1}\overline{w_i} =\frac{1}{N_s}\sum_{i=0}^{N_s-1}v_i\overline{w_{i-1}} =\langle v,E^{-1}w\rangle.
\end{equation}
Hence, $E^*=E^{-1}$ and $\mathcal D^*=E-I$. FAT then states that $\mathcal Dv=h[a]$ has an $N_s$-periodic solution if and only if $\langle y,h[a]\rangle=0$ for every $y$ with $\mathcal D^*y=0$. Such $y$ satisfy $y_{i+1}=y_i$, so $\ker\mathcal D^*$ consists of the constant sequences, spanned by $\boldsymbol 1$. The solvability condition is therefore
\begin{equation}\label{eq:app_outer_dms_average_condition}
    0=\langle \boldsymbol 1,h[a]\rangle=h[a],
\end{equation}
that is, $a_\tau+\partial_xJ^{(0)}=0$. The same averaging condition applies to the unpolarised flux relation of \cref{sec:outer_dms_solvability} and to the higher-order conservation equations.

\subsection{The next-order correction on a polarised branch}
\label{app:outer_dms_fredholm2}

We derive \eqref{eq:outer_dms_J1_decomposed} and the $\mathcal O(\epsilon)$ PIN correction on the rightward branch, where $J^{(0)}>0$, on the transport time $\tau$. While the flux remains positive, $\epsilon\partial_\tau p_i^-=-\delta p_i^-$. The inactive PIN population therefore decays exponentially on the timescale $\theta$ and is beyond all algebraic orders in the subsequent outer expansion. At order $\epsilon$, conservation of auxin \eqref{eq:outer_dms_polarised_order_eps} and \eqref{eq:outer_dms_polarised_leading_PDE} give $\mathcal DJ^{(1)}_i=0$, so $J^{(1)}$ is independent of $i$. The order-$\epsilon$ balance of the active PIN is
\begin{equation}
    \partial_\tau p^{+(0)}=\gamma\big(1-p^{+(0)}\big)J^{(1)} -\big(\gamma J^{(0)}+\delta\big)p_i^{+(1)}.
\end{equation}
With $p^{+(0)}=1-a_c/a^{(0)}$ and $\gamma J^{(0)}+\delta=\gamma\operatorname{Pe}a^{(0)}$, where $a^{(0)}$ depends on $x$ and $\tau$ but not on $i$, this gives $p^{+(1)}$ independent of $i$,
\begin{equation}\label{eq:outer_dms_pplus1_in_J1}
    p^{+(1)}=\frac{a_c}{\operatorname{Pe}\big(a^{(0)}\big)^2}J^{(1)} -\frac{a_c}{\gamma\operatorname{Pe}\big(a^{(0)}\big)^3}\partial_\tau a^{(0)}.
\end{equation}
At order $\epsilon$, the flux relation \eqref{eq:nd_flux} gives
\begin{equation} \label{flux_order_eps}
    J^{(1)}=\big(1+\operatorname{Pe}p^{+(0)}\big)a_i^{(1)}-a_{i+1}^{(1)}-a^{(0)}_x +\operatorname{Pe}a^{(0)}p^{+(1)}.
\end{equation}
Since $J^{(1)}$, $p^{+(1)}$, and $a^{(0)}_x$ do not depend on $i$, equation \eqref{flux_order_eps} is an affine recurrence for $a_i^{(1)}$ with multiplier $1+\operatorname{Pe}p^{+(0)}>1$. As at leading order, its geometric mode $(1+\operatorname{Pe}p^{+(0)})^i$ grows exponentially in the short scale $i$ and must vanish, so $a_i^{(1)}=a^{(1)}(x,\tau)$ for every $i$. Eliminating $p^{+(1)}$ with \eqref{eq:outer_dms_pplus1_in_J1} gives
\begin{equation}
    \left(1-\frac{a_c}{a^{(0)}}\right) \left(J^{(1)}-\operatorname{Pe}a^{(1)}\right) = -\partial_x a^{(0)} -\frac{a_c}{\gamma(a^{(0)})^2}\,  \partial_\tau a^{(0)}.
\end{equation}
Dividing by the prefactor then gives \eqref{eq:outer_dms_J1_decomposed}. At order $\epsilon^2$, the conservation equation \eqref{eq:outer_dms_conservation_expanded} with $\alpha=1$ gives
\begin{equation}
    \mathcal D J_i^{(2)} = \partial_\tau a^{(1)} +\partial_x J^{(1)} -\frac12\partial_{xx}J^{(0)}.
\end{equation}
The forcing is independent of $i$, so the Fredholm solvability condition \eqref{eq:app_outer_dms_average_condition} requires it to vanish:
\begin{equation}
    \partial_\tau a^{(1)} = -\partial_x J^{(1)} +\frac12\partial_{xx}J^{(0)}.
\end{equation}
With \eqref{eq:outer_dms_J1_decomposed} and $J^{(0)}=\operatorname{Pe}(a^{(0)}-a_c)$ this is \eqref{eq:outer_dms_polarised_a1} with $\chi=1$. Repeating the calculation on the leftward branch gives \eqref{eq:outer_dms_polarised_implicit} with $\chi=-1$. The auxin and the active PIN, $p_i^{\pm}$ with $\pm$ the sign of $\chi$, are
\begin{equation}\label{eq:outer_dms_polarised_reconstruction}
\begin{aligned}
    a_i &= a^{(0)}+\epsilon\,a^{(1)}+\mathcal O(\epsilon^2),\\
    p_i^{\pm} &= 1-\frac{a_c}{a^{(0)}}+\epsilon\bigg[\frac{a_c}{\big(a^{(0)}\big)^2}\,a^{(1)} +\chi\,\frac{a_c\big(\operatorname{Pe}-\gamma a^{(0)}\big)}{\gamma\operatorname{Pe}\big(a^{(0)}\big)^2\big(a^{(0)}-a_c\big)}\,a^{(0)}_x\bigg]+\mathcal O(\epsilon^2),
\end{aligned}
\end{equation}
evaluated at $x=\epsilon i$, while the other PIN population vanishes to all algebraic orders. The first term of the PIN correction is the leading-order active PIN value, $1-a_c/a$, evaluated at the corrected concentration $a^{(0)}+\epsilon a^{(1)}$. The second, proportional to $a^{(0)}_x$, combines the quasi-steady response of PIN to the down-gradient part of the $\mathcal O(\epsilon)$ flux with PIN lag.

\section{Derivation, matching, and stability of the near-critical system}
\label{app:critical_layer_derivation}

This section gives details about the derivation and analysis of the near-critical system \eqref{eq:critical_pde_fixed_frame} in \cref{sec:outer_mesoscopic_inner} for $a$ close to $a_c$. We derive its two evolution equations, match them to the scalar outer descriptions, and establish a stability criterion for uniform states.

\subsection{Derivation from the discrete balances}
\label{app:critical_derivation}

To derive \eqref{eq:critical_pde_fixed_frame} of \cref{sec:outer_mesoscopic_inner}, we use the scaled variables \eqref{eq:critical_variables}, with $\tilde\tau=\tau/\epsilon^{1/2}$. A one-cell shift changes $(i,\xi)$ to $(i+1,\xi+\epsilon^{1/2})$, while $\epsilon^2\mathrm{d}/\mathrm{d}t=\epsilon^{1/2}\,\partial_{\tilde{\tau}}$ at a fixed cell. Retaining the short index, we expand in successive powers of $\epsilon^{1/2}$:
\begin{equation}
\begin{aligned}
    a_i&=a_c+\epsilon^{1/2}a_i^{(1)}+\epsilon a_i^{(2)}+\mathcal{O} (\epsilon^{3/2}), \\ p_i^\pm&=\epsilon^{1/2}p_i^{\pm(1)}+\epsilon p_i^{\pm(2)}+\mathcal{O} (\epsilon^{3/2}),\\ J_i&=\epsilon^{1/2}J_i^{(1)}+\epsilon J_i^{(2)}+\mathcal{O} (\epsilon^{3/2}).
\end{aligned}
\end{equation}
These coefficients, distinct from those of the outer expansions, depend on $(\xi,\tilde\tau)$ and, as in \cref{app:outer_dms_fredholm}, are periodic in the short index. At $\mathcal O(\epsilon^{1/2})$, \eqref{eq:auxin_conservation1} gives $\mathcal DJ_i^{(1)}=0$, so $J_i^{(1)}$ is independent of $i$, and the PIN balances give $p_i^{\pm(1)}=[\pm J^{(1)}]_+/\kappa$. Since $\operatorname{Pe}a_c=\kappa$, the flux relation then reduces to $a_i^{(1)}=a_{i+1}^{(1)}$. Hence, $a_i^{(1)}$ and $p_i^{\pm(1)}$ are each independent of $i$, and we write
\begin{equation}
    u=a_i^{(1)}, \qquad M=p_i^{+(1)}-p_{i+1}^{-(1)},
\end{equation}
as in \eqref{eq:critical_expansions}. The PIN balances then give $J^{(1)}=\kappa M$ and $p_i^{\pm(1)}=[\pm M]_+$. The polarity $M$ is left undetermined by $u$: both fields evolve together at the next order. At $\mathcal O(\epsilon)$, \eqref{eq:auxin_conservation1} gives $\mathcal DJ_i^{(2)}=u_{\tilde\tau}+\kappa M_\xi$, so the solvability condition \eqref{eq:app_outer_dms_average_condition} gives $u_{\tilde\tau}=-\kappa M_\xi$.

Since $p_i^{\pm(1)}=[\pm M]_+$ is not differentiable at $M=0$, we do not expand the equations for $p_i^+$ and $p_i^-$ separately. Instead, we return to the exact system \eqref{eq:nd_system} and define the interfacial polarity $d_i\coloneqq p_i^+-p_{i+1}^-$. Subtracting the PIN equations for the two membranes facing this interface and using $[J_i]_+-[-J_i]_+=J_i$ gives
\begin{equation}
    \epsilon^2\dot d_i=\gamma J_i-\delta d_i-\gamma\left([J_i]_+(p_i^++p_i^-)-[-J_i]_+(p_{i+1}^++p_{i+1}^-)\right).
\end{equation}
The terms $\gamma J_i$ and $\delta d_i$ are each $\mathcal O(\epsilon^{1/2})$, but their leading-order parts cancel, since $J^{(1)}=\kappa M$ and $\gamma\kappa=\delta$. To find what remains, we write the flux exactly as $J_i=(1+\operatorname{Pe}p_{i+1}^-)(a_i-a_{i+1})+\operatorname{Pe}a_id_i$ and use $\delta=\gamma\operatorname{Pe}a_c$, which gives
\begin{equation}
    \gamma J_i-\delta d_i=\gamma\left[(1+\operatorname{Pe}p_{i+1}^-)(a_i-a_{i+1})+\operatorname{Pe}(a_i-a_c)d_i\right].
\end{equation}
Both terms on the right-hand side are $\mathcal O(\epsilon)$, so the $\mathcal O(\epsilon)$ balance needs only the leading-order expressions $a_i-a_c=\epsilon^{1/2}u$, $d_i=\epsilon^{1/2}M$, $p_i^++p_i^-=\epsilon^{1/2}|M|$, and $a_i-a_{i+1}=\epsilon(a_i^{(2)}-a_{i+1}^{(2)}-u_\xi)$. The term $-u_\xi$ appears because neighbouring cells are a distance $\epsilon^{1/2}$ apart in $\xi$: in $a_{i+1}$, $u$ is evaluated at $\xi+\epsilon^{1/2}$, where it equals $u+\epsilon^{1/2}u_\xi+\mathcal O(\epsilon)$. The recruitment terms involving total membrane allocation contribute $-\epsilon\gamma\kappa M|M|$. The $\mathcal O(\epsilon)$ balance is therefore
\begin{equation}
    M_{\tilde{\tau}}=\gamma\left(a_i^{(2)}-a_{i+1}^{(2)}-u_\xi+\operatorname{Pe}uM-\kappa M|M|\right).
\end{equation}
The solvability condition \eqref{eq:app_outer_dms_average_condition} requires the $i$-independent forcing to vanish, which gives \eqref{eq:critical_pde_fixed_frame_M}. Because this derivation never differentiates $[\pm M]_+$, the system applies to either sign of $M$, including $M=0$.

\subsection{Matching to the scalar outer descriptions}
\label{app:critical_matching}

To support the matching statements of \cref{sec:outer_mesoscopic_inner}, we compare the near-critical system with both outer descriptions in the overlap $1\ll|u|\ll\epsilon^{-1/2}$, where $u$ is large but $a-a_c=\epsilon^{1/2} u$ is still small.

We first take $u\to-\infty$, below the auxin threshold, with $u_\xi,u_{\tilde\tau} = \mathcal{O} (1)$. The term $\gamma\operatorname{Pe}uM$ then dampens polarity at the rate $\gamma\operatorname{Pe}|u|$, so after a fast transient the polarity equation \eqref{eq:critical_pde_fixed_frame_M} is quasi-steady, with $M=\mathcal O(|u|^{-1})$ and $M|M|=\mathcal O(|u|^{-2})$. Its leading-order balance and \eqref{eq:critical_pde_fixed_frame_u} give
\begin{equation}
    M\sim\frac{u_\xi}{\operatorname{Pe}u}, \qquad u_{\tilde{\tau}}\sim-a_c\,\partial_\xi\left(\frac{u_\xi}{u}\right),
\end{equation}
assuming that the $M$ expression can be differentiated in $\xi$. With $a=a_c+\epsilon^{1/2}\,u$, these are the near-threshold limits of the unpolarised polarity $p^+-p^-=\epsilon J^{(1)}/\kappa$, with $J^{(1)}$ from \eqref{eq:outer_dms_J1_unpolarised}, and of the unpolarised auxin PDE \eqref{eq:outer_dms_unpolarised_PDE}.

Above the auxin threshold, as $u\to+\infty$, the term $\gamma\operatorname{Pe}uM$ amplifies polarity instead of dampening it, so the small polarity found below $a_c$ is unstable. Polarity grows until the depletion term $-\gamma\kappa M|M|$ balances this amplification, at $M\sim\chi u/a_c$ with $\chi=\pm1$. \Cref{eq:critical_pde_fixed_frame_u} then gives $u_{\tilde\tau}\sim-\chi\operatorname{Pe}u_\xi$. With $a=a_c+\epsilon^{1/2}\,u$, these are the near-threshold limits of the outer polarity $\chi(1-a_c/a)=\epsilon^{1/2}\,\chi u/a_c+\mathcal O(\epsilon u^2)$ and of \eqref{eq:outer_dms_polarised_leading_PDE}.

To find the next-order term, write $M=\chi u/a_c+\phi$, where $\phi$ is much smaller than $u$. We assume that $u_\xi$ and $u_{\tilde\tau}$ are bounded, and that $\phi_\xi$ and $\phi_{\tilde\tau}$ are of the same order as $\phi$. After the fast transient, the restoring term $-\gamma\operatorname{Pe}u\phi$ balances the terms in $u_\xi$ and $u_{\tilde\tau}$, so $\phi=\mathcal O(u^{-1})$. Since $M|M|=\chi M^2$, substituting $M=\chi u/a_c+\phi$ into \eqref{eq:critical_pde_fixed_frame_u} and \eqref{eq:critical_pde_fixed_frame_M} gives exactly
\begin{equation}
    u_{\tilde{\tau}}=-\chi\operatorname{Pe}u_\xi-\kappa \phi_\xi, \qquad
    \operatorname{Pe}u\phi=-u_\xi-\frac{\chi}{\gamma a_c}u_{\tilde{\tau}}-\frac{1}{\gamma}\phi_{\tilde{\tau}}-\chi\kappa \phi^2.
\end{equation}
Substituting the first into the second and keeping terms of order $u^{-1}$ in $\phi$ gives
\begin{equation}
    M=\frac{\chi u}{a_c}-\left(1-\frac{\operatorname{Pe}^2}{\delta}\right)\frac{u_\xi}{\operatorname{Pe}u}+\mathcal O(u^{-2}).
\end{equation}
The $\operatorname{Pe}^2/\delta$ term comes from $\chi u_{\tilde\tau}/a_c$ in $M_{\tilde\tau}$: the leading-order polarity changes as the profile is transported. This term vanishes under the quasi-steady-state approximation (QSSA), which sets $M_{\tilde\tau}=0$. With $a=a_c+\epsilon^{1/2}\,u$, this correction matches the gradient term of \eqref{eq:outer_dms_polarised_reconstruction} as $a\to a_c$, including the PIN lag. Substituting it into \eqref{eq:critical_pde_fixed_frame_u} gives, at the same order, $u_{\tilde\tau}+\chi\operatorname{Pe}u_\xi=a_c(1-\operatorname{Pe}^2/\delta)\,\partial_\xi(u_\xi/u)$. Its diffusivity, $a_c(1-\operatorname{Pe}^2/\delta)/u$, is the singular part of $D_{\mathrm{fin}}$ (\cref{sec:outer_dms_polarised_correction}) in critical variables.

\subsection{Stability of uniform states}
\label{app:critical_analysis}

To derive the stability condition \eqref{eq:critical_pde_subcharacteristic} of \cref{sec:outer_mesoscopic_inner}, we linearise \eqref{eq:critical_pde_fixed_frame} about uniform states, on an infinite or periodic domain in $\xi$, and seek modes proportional to $\exp(\lambda\tilde{\tau}+\iota k\xi)$, $\iota^2 = -1$, with wavenumber $k$ and growth rate $\lambda$ over time $\tilde\tau$.

We first consider the unpolarised state $(u,M)=(u_0,0)$. Its perturbations $(v,w)$ satisfy $v_{\tilde{\tau}}=-\kappa w_\xi$ and $w_{\tilde{\tau}}=-\gamma v_\xi+\gamma\operatorname{Pe}u_0w$, so that
\begin{equation}
    \lambda^2-\gamma\operatorname{Pe}u_0\lambda+\delta k^2=0.
\end{equation}
For $k\neq0$, both roots have negative real part when $u_0<0$ and positive real part when $u_0>0$, so the unpolarised state loses stability at the auxin threshold. At $k=0$, the roots are $0$ and $\gamma\operatorname{Pe}u_0$; the zero root changes the uniform auxin level. At $u_0=0$, eliminating $w$ gives the wave equation $v_{\tilde{\tau}\tilde{\tau}}=\delta v_{\xi\xi}$, with the signal speeds $\pm\sqrt\delta$ of \cref{sec:outer_mesoscopic_inner}.

We next consider a polarised state $(u,M)=(u_0,\chi u_0/a_c)$, with $u_0>0$ and $\chi=\pm1$, and write $b=\gamma\operatorname{Pe}u_0$ for the PIN relaxation rate $\sigma$ measured on $\tilde\tau$. Since the derivative of $M|M|$ there is $2u_0 /a_c$, the perturbations satisfy $v_{\tilde{\tau}}=-\kappa w_\xi$ and $w_{\tilde{\tau}}=-\gamma v_\xi+(\chi b/a_c)v-bw$, so that
\begin{equation}
    \lambda^2+b\lambda+\delta k^2+\iota \chi b\operatorname{Pe}k=0.
\end{equation}
Its roots are
\begin{equation}
    \lambda_\pm=-\frac{b}{2}\pm\sqrt{\frac{b^2}{4}-\delta k^2-\iota \chi b\operatorname{Pe}k},
\end{equation}
where the square root has non-negative real part, so $\lambda_-$ always corresponds to decay. Since $\operatorname{Re} \sqrt{\rho} = \sqrt{\left( |\rho| + \operatorname{Re} \rho \right)/2}$ for complex $\rho$, the condition $\operatorname{Re}\lambda_+\leq0$ is equivalent to
\begin{equation}
    \sqrt{\left(\frac{b^2}{4}-\delta k^2\right)^2+b^2\operatorname{Pe}^2k^2}\leq\frac{b^2}{4}+\delta k^2,
\end{equation}
and squaring both non-negative sides reduces this to $b^2k^2(\delta-\operatorname{Pe}^2)\geq0$. Thus, for every $k\neq0$, both modes decay when $\operatorname{Pe}^2<\delta$, whereas one grows when $\operatorname{Pe}^2>\delta$. At equality, the dispersion relation factors as $(\lambda+ \iota \chi\operatorname{Pe}k)(\lambda+b-\iota \chi\operatorname{Pe}k)=0$, leaving one neutral travelling mode and one damped mode. At $k=0$, the roots are $0$ and $-b$; the zero root changes the conserved mean auxin along the family of polarised states. The polarised states therefore have no growing modes precisely when \eqref{eq:critical_pde_subcharacteristic} holds.

Finally, we connect this result to the outer equations. At fixed $u_0>0$, the root that vanishes at $k=0$ is
\begin{equation}
    \lambda=-\iota \chi\operatorname{Pe}k-\frac{\delta-\operatorname{Pe}^2}{\gamma\operatorname{Pe}u_0}\,k^2+\mathcal O(k^3), \qquad k\to0.
\end{equation}
The imaginary term is transport at speed $\chi\operatorname{Pe}$, and the real term determines whether long waves decay or grow. Its coefficient is the diffusivity found by matching in \cref{app:critical_matching}, and the near-threshold limit of $D_{\mathrm{fin}}$ in critical variables:
\begin{equation}
    \lim_{\epsilon\to0}\epsilon^{1/2} D_{\mathrm{fin}}\left(a_c+\epsilon^{1/2} u_0\right) = \frac{a_c}{u_0}\left(1-\frac{\operatorname{Pe}^2}{\delta}\right) = \frac{\delta-\operatorname{Pe}^2}{\gamma\operatorname{Pe}u_0}.
\end{equation}
Long waves of the near-critical system therefore decay or grow as $D_{\mathrm{fin}}$ predicts.

\section{Derivation of the initial polarity equation}
\label{app:fast_initial_pin_dms}\label{app:derivation_fast_ini_pin_dms}

In \cref{sec:fast_initial_pin_selection}, the polarity equation \eqref{eq:initial_pin_M_main} determines which direction the initial data select. Here, we derive this equation and the corresponding flux $J^{(1)}$ from the discrete system \eqref{eq:nd_system}. To do so, we show that, on the timescale $\theta=t/\epsilon^2$, auxin remains frozen while the polarity evolves.

Away from any boundaries, we consider an initial auxin profile $a_i(0)=A(x_i)$, where $x_i=\epsilon i$, and $\mathcal O(\epsilon)$ initial membrane PIN. As in \cref{app:critical_derivation}, we describe PIN through the interfacial polarity $d_i=p_i^+-p_{i+1}^-$, and write its initial value as $d_i(0)=\epsilon M_0(x_i)+\mathcal O(\epsilon^2)$, where $M_0$ is the initial polarity of \cref{sec:fast_initial_pin_selection}. The functions $A$ and $M_0$ are smooth and do not depend on $\epsilon$, so they vary slowly from cell to cell.

As in \cref{sec:outer_dms_independent}, we apply the discrete method of multiple scales, treating $i$ and $x=\epsilon i$ as independent variables. Since membrane PIN is $\mathcal O(\epsilon)$ and neighbouring cells differ in auxin by $\mathcal O(\epsilon)$, the initial flux is $\mathcal O(\epsilon)$. While $\theta=\mathcal O(1)$, this flux changes auxin and membrane PIN by only $\mathcal O(\epsilon)$, so we expand
\begin{equation}\label{eq:app_fast_expansions}
    a_i=A(x)+\epsilon a_i^{(1)}(x,\theta)+\mathcal O(\epsilon^2), \quad d_i=\epsilon M_i(x,\theta)+\mathcal O(\epsilon^2), \quad J_i=\epsilon J_i^{(1)}(x,\theta)+\mathcal O(\epsilon^2).
\end{equation}
Here $p_i^\pm=\mathcal O(\epsilon)$, and initially $a_i^{(1)}(x,0)=0$ and $M_i(x,0)=M_0(x)$, independently of the short index. As in \cref{sec:fast_initial_pin_selection}, we reuse $M$ and the expansion coefficients of the previous sections, retaining their meaning if not their precise definition. Writing the flux \eqref{eq:nd_flux} as $J_i=(1+\operatorname{Pe}p_{i+1}^-)(a_i-a_{i+1})+\operatorname{Pe}a_id_i$ and expanding at $\mathcal{O}(\epsilon)$ gives
\begin{equation}\label{eq:app_fast_flux_recurrence}
    J_i^{(1)}=a_i^{(1)}-a_{i+1}^{(1)}-A_x+\operatorname{Pe}AM_i.
\end{equation}
Here, $-A_x$ is the passive flux down the initial auxin gradient, since $A(x)-A(x+\epsilon)=-\epsilon A_x+\mathcal O(\epsilon^2)$, and $\operatorname{Pe}AM_i$ is the active flux. Membrane PIN enters \eqref{eq:app_fast_flux_recurrence} only through $M_i$, so we only need an equation for $M_i$. As in \cref{app:critical_derivation}, we obtain it by subtracting the equation for $p_{i+1}^-$ from the equation for $p_i^+$ in \eqref{eq:nd_system}. At $\mathcal O(\epsilon)$, the auxin equation \eqref{eq:auxin_conservation1} and the equation for $M_i$ are
\begin{equation}\label{eq:app_fast_interface}
    \partial_\theta a_i^{(1)}=J_{i-1}^{(1)}-J_i^{(1)}, \qquad \partial_\theta M_i=\gamma J_i^{(1)}-\delta M_i.
\end{equation}
Substituting the flux \eqref{eq:app_fast_flux_recurrence} into \eqref{eq:app_fast_interface} gives, at each fixed $x$, a linear system of ordinary differential equations in $\theta$ for $a_i^{(1)}$ and $M_i$,
\begin{equation}\label{eq:app_fast_system}
\begin{aligned}
    \partial_\theta a_i^{(1)}&=a_{i-1}^{(1)}-2a_i^{(1)}+a_{i+1}^{(1)}+\operatorname{Pe}A\,(M_{i-1}-M_i),\\
    \partial_\theta M_i&=\gamma\big(a_i^{(1)}-a_{i+1}^{(1)}\big)-\gamma A_x+\sigma M_i,
\end{aligned}
\end{equation}
with $\sigma=\gamma\operatorname{Pe}(A-a_c)$, as in \eqref{eq:initial_pin_M_main}. Neither the coefficients of \eqref{eq:app_fast_system} nor the initial values $a_i^{(1)}(x,0)=0$ and $M_i(x,0)=M_0(x)$ depend on $i$, so we look for a solution that does not depend on $i$ either. Setting $a_i^{(1)}=0$ and $M_i=M(x,\theta)$ satisfies the first equation of \eqref{eq:app_fast_system}, and reduces the flux \eqref{eq:app_fast_flux_recurrence} and the second equation to
\begin{equation}\label{eq:app_fast_polarity}
    J^{(1)}=-A_x+\operatorname{Pe}AM, \qquad M_\theta=-\gamma A_x+\sigma M, \qquad M(x,0)=M_0(x).
\end{equation}
Since the expansion coefficients are periodic in $i$, as in \cref{app:outer_dms_fredholm}, \eqref{eq:app_fast_system} is a finite linear system of ordinary differential equations, so it has only one solution with these initial values. Therefore, $a_i^{(1)}=0$ and $M_i=M$, with $M$ given by \eqref{eq:app_fast_polarity}, is the only solution. Since $J^{(1)}$ does not depend on $i$, the fluxes into and out of each cell are equal at $\mathcal O(\epsilon)$. Hence, on the timescale $\theta = t/\epsilon^2$, auxin remains frozen, with $a_i=A(x_i)+\mathcal O(\epsilon^2)$, while the polarity obeys \eqref{eq:initial_pin_M_main}.

\section{Dirichlet boundary-layer matching}
\label{app:dirichlet_endpoint_first_order}

We derive the $\mathcal O(\epsilon)$ boundary-layer corrections used in \cref{sec:dirichlet}: the inflow condition in \eqref{eq:dirichlet_inflow_bc} and the outflow correction $A_j^{(1)}$ in the composite \eqref{eq:dirichlet_composite}. Without loss of generality, transport is rightward. We assume that the bulk stays uniformly above the auxin threshold, and that the outflow boundary layer has relaxed, on the timescale $\theta$, to its stable profile for the current bulk value.

\subsection{Boundary-layer equations at $\mathcal O(\epsilon)$}
\label{app:dirichlet_endpoint_equations}

At the inflow, $a^{(0)}(0,\tau)=A_L$ (\cref{sec:dirichlet_discrete_boundary_layer}) is constant, so the leading-order transport equation \eqref{eq:outer_dms_polarised_leading_PDE} implies $a_x^{(0)}(0,\tau)=0$. At $\mathcal O(\epsilon)$, $a_i^{(0)}=A_L$ in every cell next to the inflow, so \eqref{eq:auxin_conservation1} gives the same $J^{(1)}$ across every interface, and the flux relation \eqref{eq:nd_flux} gives
\begin{equation}
    a_{i+1}^{(1)}=r a_i^{(1)}-\Big(1-\frac{a_c}{A_L}\Big)J^{(1)}.
\end{equation}
As at leading order, its solutions are a constant plus the growing mode $r^{i-1}$, with $r=1+\operatorname{Pe}(1-a_c/A_L)>1$. Matching removes the growing mode, and $a_1=A_L$ sets the constant to zero, so $a^{(1)}(0,\tau)=0$.

At the outflow, set $j=N-i$, $A_j=a_{N-j}$, $P_j=p^+_{N-j}$, and $F_j=J_{N-j}$, with $A_0=A_R$ and $p_i^-=0$. On $\tau=t/\epsilon$, \eqref{eq:nd_system} gives, for $j\geq1$,
\begin{equation}\label{eq:app_dirichlet_endpoint_exact}
    \epsilon A_{j\tau}=F_{j+1}-F_j,\qquad
    \epsilon P_{j\tau}=\gamma F_j(1-P_j)-\delta P_j,\qquad
    F_j=(1+\operatorname{Pe}P_j)A_j-A_{j-1}.
\end{equation}
Expand $A_j=A_j^{(0)}+\epsilon A_j^{(1)}+\cdots$, and similarly for $P_j$ and $F_j$. At leading order, the conservation and PIN equations in \eqref{eq:app_dirichlet_endpoint_exact} and matching to the bulk give $b_0=a^{(0)}(1^-,\tau)$, $F_j^{(0)}=f_0=\operatorname{Pe}(b_0-a_c)$, and $P_j^{(0)}=p_0=1-a_c/b_0$, while $A_j^{(0)}$ is the layer \eqref{eq:dirichlet_leading_layer}. At $\mathcal O(\epsilon)$,
\begin{equation}\label{eq:app_dirichlet_first_balances}
    \begin{aligned}
    F_{j+1}^{(1)}-F_j^{(1)}&=A_{j\tau}^{(0)},\\
    p_{0\tau}&=\gamma(1-p_0)F_j^{(1)} -(\gamma f_0+\delta)P_j^{(1)},\\
    F_j^{(1)}&=rA_j^{(1)}-A_{j-1}^{(1)} +\operatorname{Pe}A_j^{(0)}P_j^{(1)}, \qquad A_0^{(1)}=0.
    \end{aligned}
\end{equation}
Since $\gamma f_0+\delta=\gamma\operatorname{Pe}b_0$ and $p_{0\tau}=a_cb_{0\tau}/b_0^2$, the PIN equation yields
\begin{equation}\label{eq:app_dirichlet_P1}
    P_j^{(1)} =\frac{a_c}{\operatorname{Pe}b_0^2}F_j^{(1)} -\frac{a_cb_{0\tau}}{\gamma\operatorname{Pe}b_0^3}.
\end{equation}
With $D_j\coloneqq 1-a_cA_j^{(0)}/b_0^2$ and $Q_j\coloneqq a_cb_{0\tau}A_j^{(0)}/(\gamma b_0^3)$, eliminating $P_j^{(1)}$ leaves the two recurrences
\begin{equation}\label{eq:app_dirichlet_march}
    A_j^{(1)}=\frac{A_{j-1}^{(1)}+D_jF_j^{(1)}+Q_j}{r},
    \qquad
    F_{j+1}^{(1)}=F_j^{(1)}+A_{j\tau}^{(0)}.
\end{equation}
Starting from $A_0^{(1)}=0$, \eqref{eq:app_dirichlet_march} gives $A_j^{(1)}$ and $F_{j+1}^{(1)}$ cell by cell, so the whole correction follows from $F_1^{(1)}$, the $\mathcal O(\epsilon)$ flux from the last cell into the reservoir. Matching to the $\mathcal O(\epsilon)$ bulk fixes $F_1^{(1)}$ (\cref{app:dirichlet_endpoint_matching}).

\subsection{Matching to the bulk}
\label{app:dirichlet_endpoint_matching}
\label{app:dirichlet_endpoint_numerics}

We now find $F_1^{(1)}$ by matching to the bulk. Expanded about the outflow, the bulk is
\begin{equation}\label{eq:app_dirichlet_outer_overlap}
    a^{\mathrm{out}}(1-\epsilon j,\tau) =b_0+\epsilon\big(a^{(1)}(1^-,\tau)-j\,a_x^{(0)}(1^-,\tau)\big) +\mathcal O\big(\epsilon^2(1+j^2)\big),
\end{equation}
so $A_j^{(1)}$ must approach the line $a^{(1)}(1^-,\tau)-j\,a_x^{(0)}(1^-,\tau)$ as $j\to\infty$. Far from the reservoir, $A_j^{(0)}$ approaches $b_0$, and the first recurrence in \eqref{eq:app_dirichlet_march} becomes the bulk flux relation \eqref{eq:outer_dms_J1_decomposed}. Hence, $A_j^{(1)}$ approaches this line exactly when $F_j^{(1)}$ approaches the bulk flux $J^{(1)}(1^-,\tau)+jb_{0\tau}$, with $J^{(1)}$ from \eqref{eq:outer_dms_J1_decomposed}; the term $jb_{0\tau}=-j\operatorname{Pe}a_x^{(0)}(1^-,\tau)$ comes from the leading-order flux $\operatorname{Pe}(a^{(0)}-a_c)$ and the transport equation \eqref{eq:outer_dms_polarised_leading_PDE}. Summing the second recurrence in \eqref{eq:app_dirichlet_march} gives
\begin{equation*}
    F_j^{(1)}=F_1^{(1)}+\sum_{k=1}^{j-1}A_{k\tau}^{(0)},
\end{equation*}
so the flux $j$ cells from the reservoir is the flux into the reservoir plus the rate at which the cells in between gain auxin. With $\Delta\coloneqq A_R-b_0$ and $r_\tau=\operatorname{Pe}a_cb_{0\tau}/b_0^2$, differentiating the leading-order layer \eqref{eq:dirichlet_leading_layer} gives
\begin{equation}\label{eq:app_dirichlet_A0tau}
    A_{j\tau}^{(0)} =b_{0\tau}(1-r^{-j}) -j\Delta r^{-j-1}r_\tau.
\end{equation}
Summing the geometric terms, $F_j^{(1)}$ approaches $F_1^{(1)}+(j-1)b_{0\tau}-b_{0\tau}/(r-1)-\Delta r_\tau/(r-1)^2$. Setting this equal to the bulk flux gives
\begin{equation}\label{eq:app_dirichlet_F1_initial}
    F_1^{(1)}=J^{(1)}(1^-,\tau)+\frac{r\,b_{0\tau}}{r-1}+\frac{\Delta r_\tau}{(r-1)^2}.
\end{equation}
This holds for any $a^{(1)}(1^-,\tau)$, so the outflow reservoir imposes no condition on the bulk at $\mathcal O(\epsilon)$.

\section{Dirichlet steady states and their stability}
\label{app:dirichlet_details}

The continuum equations do not determine how many steady states exist between two fixed reservoirs, or which of them are stable. We derive these results of \cref{sec:dirichlet_steady} from the discrete system \eqref{eq:nd_system} instead. Every steady state carries the same flux through every interface, so the steady profiles can be found exactly for every $N$. We use them to count the steady states (\cref{app:dirichlet_existence}), to find their limits as $N\to\infty$ (\cref{app:dirichlet_largeN}), and to bound their eigenvalues (\cref{app:dirichlet_stability}). Without loss of generality, consider rightward transport, so that $a_1=A_{\mathrm{in}}$ and $a_N=A_{\mathrm{out}}$.

\subsection{Number of steady states}
\label{app:dirichlet_existence}

We first show that exactly one steady state carries auxin down the imposed gradient for every $N$, whereas counter-gradient states need $N$ large enough. At steady state, \eqref{eq:auxin_conservation1} gives the same flux $J_i=F$ through every interface. For $F>0$, the PIN equations of \eqref{eq:nd_system} give $p_i^-=0$ and the same active PIN $p_i^+=p\coloneqq F/(\kappa+F)$ in every exporting cell, and \eqref{eq:nd_flux} becomes
\begin{equation}\label{eq:app_dirichlet_recurrence}
    a_{i+1}=ra_i-F,\qquad
    r=1+\operatorname{Pe}p.
\end{equation}
This is \eqref{eq:outer_dms_polarised_recurrence} with $K=F$ and $\chi=1$, now exact for every $N$. Its fixed point is $a_*\coloneqq F/(r-1)=a_c/(1-p)$. The recurrence takes one boundary value, $a_1=A_{\mathrm{in}}$, and the second, $a_N=A_{\mathrm{out}}$, fixes $F$:
\begin{equation}\label{eq:app_dirichlet_branch}
    a_i=a_*+(A_{\mathrm{in}}-a_*)r^{i-1},
    \qquad
    A_{\mathrm{out}}-A_{\mathrm{in}}=(A_{\mathrm{in}}-a_*)(r^{N-1}-1).
\end{equation}
For unequal reservoirs, every steady state has this form, because zero flux would give zero membrane PIN and uniform auxin.

If $A_{\mathrm{in}}>A_{\mathrm{out}}$, \eqref{eq:app_dirichlet_branch} needs $a_*>A_{\mathrm{in}}$, that is, $F>\max\{0,\operatorname{Pe}(A_{\mathrm{in}}-a_c)\}$. Both $a_*-A_{\mathrm{in}}$ and $r^{N-1}-1$ then increase with $F$, so their product increases from zero to infinity and equals $A_{\mathrm{in}}-A_{\mathrm{out}}$ for exactly one $F$. This is the only state that carries auxin down the imposed gradient, and it exists for every $N$ and any fall from $A_{\mathrm{in}}$ to $A_{\mathrm{out}}$, because diffusion and PIN-mediated export both carry auxin towards the outflow.

\begin{figure}[h!]
    \centering
    \includegraphics[width=\linewidth]{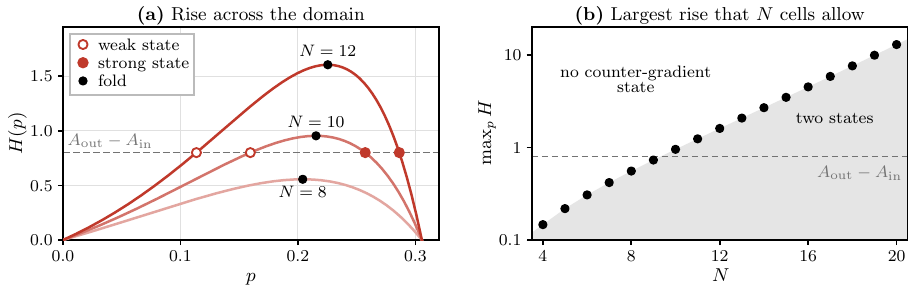}%
    \caption{\textbf{Counter-gradient states need enough cells.} \textbf{(a)} The counter-gradient states are the intersections of $H$ with the imposed rise $A_{\mathrm{out}}-A_{\mathrm{in}}$ (dashed). \textbf{(b)} The maximum of $H$ against $N$. Here, $\operatorname{Pe}=1.2$, $a_c=5/6$, $A_{\mathrm{in}}=1.2$, and $A_{\mathrm{out}}=2$.}
    \label{fig:app_dirichlet_counter_gradient}
\end{figure}

If $A_{\mathrm{out}}>A_{\mathrm{in}}$, \eqref{eq:app_dirichlet_branch} needs $a_*<A_{\mathrm{in}}$, that is, $0<p<1-a_c/A_{\mathrm{in}}$, so both reservoirs must lie above $a_c$. The second equation of \eqref{eq:app_dirichlet_branch} then reads
\begin{equation}\label{eq:app_dirichlet_counter_root}
    A_{\mathrm{out}}-A_{\mathrm{in}}=H(p)\coloneqq\left(A_{\mathrm{in}}-\frac{a_c}{1-p}\right)
            \left[(1+\operatorname{Pe}p)^{N-1}-1\right],
\end{equation}
where $H(p)$ is the rise across the domain. Here, PIN-mediated export must overcome diffusion, which limits the rise: $a_i-a_*$ grows by the factor $r$ per cell, and a large rise needs a large $p$, but a large $p$ lowers the starting height $A_{\mathrm{in}}-a_*$. Indeed, $H$ vanishes at $p=0$ and $p=1-a_c/A_{\mathrm{in}}$, and its logarithmic derivative,
\begin{equation}\label{eq:app_dirichlet_log_derivative}
    \frac{H'(p)}{H(p)}
      =-\frac{a_c}{(1-p)\big[(1-p)A_{\mathrm{in}}-a_c\big]}
        +\frac{(N-1)\operatorname{Pe}}{r-r^{2-N}},
\end{equation}
decreases strictly from $+\infty$ to $-\infty$, because both denominators are positive, the first decreases with $p$, and the second increases with $r$. Hence, $H$ has exactly one maximum, the largest rise that $N$ cells allow. The counter-gradient states are the intersections of the graph of $H$ with the horizontal line at height $A_{\mathrm{out}}-A_{\mathrm{in}}$ (\cref{fig:app_dirichlet_counter_gradient}(a)): there are two below the maximum, none above it, and the two meet at a fold when the line touches the maximum. Since $H$ increases with $N$ at every fixed $p$, so does its maximum. Therefore, each rise needs a smallest number of cells (\cref{fig:app_dirichlet_counter_gradient}(b)). These are the folds of \cref{fig:dirichlet_regimes}(b): the upper fold for rightward transport and the lower fold for leftward transport. We call the state with smaller $p$ the weak counter-gradient state, and the other the strong counter-gradient state, which is the counter-gradient state of \cref{sec:dirichlet_steady}. At every fixed $p$ in $(0,1-a_c/A_{\mathrm{in}})$, $H(p)\to\infty$ as $N\to\infty$, so both states exist for any $a_c<A_{\mathrm{in}}<A_{\mathrm{out}}$ once $N$ is large enough. As $N$ increases, the upper fold moves off to infinity, and the lower fold approaches $a_c$.

For equal reservoirs $A_L=A_R=A$, the uniform state $a_i=A$ with no membrane PIN is steady. If $A>a_c$, \eqref{eq:app_dirichlet_branch} also gives two uniform polarised states, one in each direction, with $a_*=A$.

\subsection{Limits of the steady profiles as \texorpdfstring{$N\to\infty$}{N to infinity}}
\label{app:dirichlet_largeN}

We next show that, as $N\to\infty$ with fixed reservoir concentrations, the steady profiles approach the continuum solutions of \cref{sec:dirichlet}. These are limits in $N$, not convergence in time.

In \eqref{eq:app_dirichlet_counter_root}, $H(p)\to\infty$ as $N\to\infty$ at every fixed $p$, so the strong root, which lies beyond the maximum of $H$, approaches $1-a_c/A_{\mathrm{in}}$. Then $r$ tends to its value in \eqref{eq:dirichlet_leading_layer} with $a^{(0)}(1^-,\tau)=A_{\mathrm{in}}$, and \eqref{eq:app_dirichlet_branch} gives $A_{\mathrm{in}}-a_*=(A_{\mathrm{out}}-A_{\mathrm{in}})/(r^{N-1}-1)\to0$ exponentially. With $j=N-i$, as in \eqref{eq:dirichlet_leading_layer}, the profile is $a_{N-j}=a_*+(A_{\mathrm{out}}-a_*)r^{-j}$. This profile therefore tends to the plateau $A_{\mathrm{in}}$ at fixed $x<1$, and to the outflow boundary layer \eqref{eq:dirichlet_leading_layer} at fixed $j$.

If both reservoirs lie below the auxin threshold $a_c$ and differ, the single steady state has $a_c>A_{\mathrm{in}}>A_{\mathrm{out}}$. Since $a_*-A_{\mathrm{in}}>a_c-A_{\mathrm{in}}>0$, the second equation of \eqref{eq:app_dirichlet_branch} keeps $r^{N-1}$ bounded, so $p=\mathcal O(\epsilon)$, $a_*\to a_c$, and $r^{N-1}\to(a_c-A_{\mathrm{out}})/(a_c-A_{\mathrm{in}})$. Since $r^{i-1}=(r^{N-1})^{(i-1)/(N-1)}$ and $(i-1)/(N-1)=x_i+\mathcal O(\epsilon)$, the first equation of \eqref{eq:app_dirichlet_branch} gives
\begin{equation}\label{eq:app_dirichlet_subcritical_profile}
    a_i=a_c-(a_c-A_{\mathrm{in}})^{1-x_i}(a_c-A_{\mathrm{out}})^{x_i}+\mathcal O(\epsilon),
\end{equation}
which is \eqref{eq:dirichlet_unpolarised_steady} at $x=x_i$. The discrete PIN is nonzero but only $\mathcal O(\epsilon)$, whereas the leading-order continuum state is unpolarised. The weak counter-gradient state also has $p=\mathcal O(\epsilon)$, with $(N-1)\operatorname{Pe}p\to\log[(A_{\mathrm{out}}-a_c)/(A_{\mathrm{in}}-a_c)]>0$ by \eqref{eq:app_dirichlet_counter_root}, so this state does not approach a polarised outer solution.

\subsection{Linear stability}
\label{app:dirichlet_stability}

Finally, we show that the state that carries auxin down the imposed gradient is linearly stable for every $N$, and that the strong counter-gradient state is stable when $A_{\mathrm{out}}$ is close enough to $A_{\mathrm{in}}$. On the timescale $\theta=t/\epsilon^2$, let $u_i$, $v_i$, and $f_i$ be the perturbations of $a_i$, $p_i^+$, and $J_i$ about a rightward steady state with flux $F>0$ and active PIN $p$, proportional to $\mathrm e^{\mu\theta}$, with $u_1=u_N=0$. Since the flux stays positive, no PIN is recruited to the membranes facing the inflow, so the perturbation $w_i$ of $p_i^-$ satisfies $(\mu+\delta)w_i=0$. An unstable eigenvalue has $\mu\neq-\delta$, which forces $w_i=0$. Linearising \eqref{eq:nd_system} with $w_i=0$ gives
\begin{equation}\label{eq:dirichlet_linear_problem}
    \begin{aligned}
    f_i&=ru_i-u_{i+1}+\operatorname{Pe}a_iv_i,
       &&i=1,\ldots,N-1,\\
    \mu u_i&=f_{i-1}-f_i,
       &&i=2,\ldots,N-1,\\
    (\mu+\delta+\gamma F)v_i&=\gamma(1-p)f_i,
       &&i=1,\ldots,N-1.
    \end{aligned}
\end{equation}
Eliminating $v_i$ gives
\begin{equation}\label{eq:dirichlet_flux_eliminated}
    f_i=\frac{\mu+\delta+\gamma F}{\mu+\rho_i}(ru_i-u_{i+1}),
    \qquad
    \rho_i\coloneqq\delta+\gamma F-\gamma(1-p)\operatorname{Pe}a_i,
\end{equation}
where the last term of $\rho_i$ is the PIN--export feedback of \cref{sec:dirichlet_steady}, which grows with $a_i$.
To find the sign of $\operatorname{Re}\mu$, we multiply the second equation of \eqref{eq:dirichlet_linear_problem} by $r^{1-i}\overline{u_i}$, where the overline denotes the complex conjugate, so that its left-hand side becomes $\mu r^{1-i}|u_i|^2$. Summing over $i=2,\ldots,N-1$, summing the right-hand side by parts with $u_1=u_N=0$, and using \eqref{eq:dirichlet_flux_eliminated} gives
\begin{equation}\label{eq:dirichlet_energy_identity}
    \mu\sum_{i=2}^{N-1}r^{1-i}|u_i|^2
      =-\sum_{i=1}^{N-1}r^{-i}
        \frac{\mu+\delta+\gamma F}{\mu+\rho_i}|ru_i-u_{i+1}|^2.
\end{equation}
We now show that, if every $\rho_i>0$, then every eigenvalue has negative real part. Suppose instead that $\operatorname{Re}\mu\geq0$. The real part of the left-hand side of \eqref{eq:dirichlet_energy_identity} is then positive or zero. On the right-hand side, each fraction equals $1+\gamma(1-p)\operatorname{Pe}a_i/(\mu+\rho_i)$, which has positive real part, so the real part of the right-hand side is negative or zero. Hence, both real parts are zero, which requires $ru_i=u_{i+1}$ for every $i$. Since $u_1=0$, it follows that $u_i=0$ in every cell. Then $f_i=0$ by \eqref{eq:dirichlet_flux_eliminated}, and $v_i=0$ by the third equation of \eqref{eq:dirichlet_linear_problem}. This is the trivial solution, with no perturbation, so no eigenvalue with $\operatorname{Re}\mu\geq0$ exists. Therefore, the steady state is linearly stable whenever every $\rho_i>0$, that is, whenever
\begin{equation}\label{eq:app_dirichlet_stability_bound}
    \max_{1\leq i\leq N-1}a_i
       <\frac{a_c}{(1-p)^2}=\frac{a_*^2}{a_c}.
\end{equation}
A state that carries auxin down the imposed gradient has $a_i\leq A_{\mathrm{in}}<a_*<a_*^2/a_c$, so it is stable for every $N$, as are the uniform polarised states, with $a_i=a_*$. For equal reservoirs $A<a_c$, the steady state has zero flux. Its perturbations obey \eqref{eq:app_ring_U_linear} with $\bar a=A$, which is \eqref{eq:dirichlet_linear_problem} with $F=p=0$ and the interfacial polarity $d_i$ in place of $v_i$, so \eqref{eq:app_dirichlet_stability_bound} reads $A<a_c$. Hence, the single steady state is stable whenever at most one reservoir lies above $a_c$.

The strong counter-gradient state rises towards the outflow, so $a_{N-1}<A_{\mathrm{out}}$, and $a_*\to A_{\mathrm{in}}$ as $N\to\infty$ (\cref{app:dirichlet_largeN}). For large $N$, \eqref{eq:app_dirichlet_stability_bound} therefore shows that this state is stable whenever $A_{\mathrm{out}}<A_{\mathrm{in}}^2/a_c$. Since the opposite state carries auxin down the imposed gradient, both transport directions are then stable. Conversely, an instability needs $\rho_i\leq0$, that is, $a_i\geq a_*^2/a_c$, in some cell. For large $N$, $a_*^2/a_c$ tends to $A_{\mathrm{in}}^2/a_c>A_{\mathrm{in}}$, so only cells in the outflow boundary layer, where auxin is highest, can meet this condition. The Hopf instability of \cref{sec:dirichlet_steady} is therefore driven by the outflow boundary layer, which does not change as $N$ increases. The stability boundaries $A_{\mathrm{out}}=A_H(A_{\mathrm{in}})$ in \cref{fig:dirichlet_regimes} are found from the eigenvalues of \eqref{eq:dirichlet_linear_problem}, not from equality in \eqref{eq:app_dirichlet_stability_bound}, which is only sufficient.

\section{Steady states and stability of the discrete periodic ring}
\label{app:ring_discrete}

The continuum descriptions of \cref{sec:periodic_discrete_comparison} cannot resolve patterns only a few cells wide, and cannot tell how short an unstable wave on the ring can be. We therefore derive the results of \cref{sec:periodic_discrete_comparison} from the discrete system \eqref{eq:nd_system} on a ring of $N$ cells. We show that every steady state is uniform (\cref{app:ring_steady}), that the unpolarised state (U) loses stability at the auxin threshold $a_c$ (\cref{app:ring_U_stability}), and that the uniformly polarised states (P$^\pm$) are unstable only in the interval \eqref{eq:ring_unstable_interval}, and then only on rings with $N>N_{\mathrm{crit}}$ (\cref{app:ring_P_stability}). Finally, we show that (P$^\pm$) are linearly stable under the QSSA, as used in \cref{discussion} (\cref{app:ring_qssa}). We use periodic indices, a fixed mean $\bar a=N^{-1}\sum_ia_i$, and the timescale $\theta=t/\epsilon^2$.

\subsection{Steady states}
\label{app:ring_steady}

We first show that every steady state on the ring is uniform, as stated in \cref{sec:ring_steady}. At steady state, \eqref{eq:auxin_conservation1} gives the same flux $J_i=F$ through every interface. If $F=0$, the PIN equations of \eqref{eq:nd_system} give $p_i^\pm=0$, and \eqref{eq:nd_flux} gives $a_{i+1}=a_i$. This uniform state is (U) of \eqref{eq:ring_U}, for every $\bar a$. If $F>0$, the PIN equations give $p_i^-=0$ and the same active PIN $p_i^+=p$ in every cell, and the profile satisfies the recurrence \eqref{eq:app_dirichlet_recurrence}, with $p$, $r>1$, and the fixed point $a_*$ as in \cref{app:dirichlet_existence}. Going once around the ring gives $a_{i+N}-a_*=r^N(a_i-a_*)$. Since $r^N>1$, periodicity requires $a_i=a_*$ in every cell, so $a_*=\bar a$. Since $a_*=a_c/(1-p)$, the active PIN is $p=1-a_c/\bar a$, and $p=F/(\kappa+F)$ gives $F=\operatorname{Pe}(\bar a-a_c)>0$. This uniform state is (P$^+$) of \eqref{eq:ring_P}, and reflection gives (P$^-$) for $F<0$. Therefore, no steady pattern exists, even one only a few cells wide.

\subsection{Stability of the unpolarised state}
\label{app:ring_U_stability}

We next show that (U) is linearly stable below $a_c$ and unstable above it, on a ring of any size, as stated in \cref{sec:ring_linear}. Write $a_i=\bar a+u_i$, with $u_i$ and $p_i^\pm$ small, and let $j_i$ be the flux at linear order. Recruitment is not differentiable at zero flux, but $u_i$ and the interfacial polarity $d_i=p_i^+-p_{i+1}^-$ of \cref{app:critical_derivation} satisfy a linear system, because $[j_i]_+-[-j_i]_+=j_i$:
\begin{equation}\label{eq:app_ring_U_linear}
    u_{i\theta}=j_{i-1}-j_i,\qquad
    d_{i\theta}=\gamma j_i-\delta d_i,\qquad
    j_i=u_i-u_{i+1}+\operatorname{Pe}\bar a d_i.
\end{equation}
The remaining PIN obeys $(p_i^++p_{i+1}^-)_\theta=\gamma|j_i|-\delta(p_i^++p_{i+1}^-)$, and so decays once $j_i$ decays. Hence, \eqref{eq:app_ring_U_linear} decides the stability of (U). For modes proportional to $\exp(\iota ki+\mu\theta)$, with $\iota^2=-1$ and $k=2\pi n/N$ for integer $n$, the determinant of \eqref{eq:app_ring_U_linear} gives
\begin{equation}\label{eq:ring_U_dispersion}
    \mu^2+\big[h(k)-\sigma(\bar a)\big]\mu+\delta h(k)=0,\qquad
    h(k)=4\sin^2(k/2),
\end{equation}
where $h(k)$ is the decay rate of a wave with wavenumber $k$ under diffusion alone, and $\sigma(\bar a)=\gamma\operatorname{Pe}(\bar a-a_c)$ is as in \eqref{eq:ring_Dfin}, now for any $\bar a$. For $\bar a<a_c$, $\sigma(\bar a)<0$, so both coefficients are positive for $k\neq0$, and both roots have negative real part. At $k=0$, the roots are $0$, excluded by the fixed mean, and $\sigma(\bar a)$, the growth rate of the uniform polarity mode, which is positive for $\bar a>a_c$. Hence, (U) is linearly stable for $\bar a<a_c$ and unstable for $\bar a>a_c$, on a ring of any size.

\subsection{Stability of the polarised states}
\label{app:ring_P_stability}

We now show that long waves on (P$^\pm$) grow exactly in the interval \eqref{eq:ring_unstable_interval}, and that a growing mode fits on a ring only if $N>N_{\mathrm{crit}}$, as stated in \cref{sec:ring_linear}. Without loss of generality, consider (P$^+$). Small perturbations keep the flux positive, so the perturbations of $p_i^-$ decay at the rate $\delta$ and do not depend on the others: they give only the eigenvalue $-\delta$, at every $k$. The perturbations $u_i$, $v_i$, and $f_i$ of $a_i$, $p_i^+$, and $J_i$ obey \eqref{eq:dirichlet_linear_problem}, now with periodic indices, $a_i=\bar a$, $p=p_*$, $r=1+\operatorname{Pe}p_*$, and $\gamma F=\sigma(\bar a)$. For modes proportional to $\exp(\iota ki+\mu\theta)$, the determinant of \eqref{eq:dirichlet_linear_problem} gives
\begin{equation}\label{eq:ring_P_dispersion}
    \mu^2+\big[\sigma(\bar a)+\zeta(k)\big]\mu+\big[\sigma(\bar a)+\delta\big]\zeta(k)=0,\qquad
    \zeta(k)=Ch(k)+\iota\operatorname{Pe}p_*\sin k,
\end{equation}
where $-\zeta(k)$ is the eigenvalue that a wave would have if PIN were held at $p_*$, and $C=1+\operatorname{Pe}p_*/2$ combines diffusion with the lattice correction to directed transport. At $k=0$, the roots are $0$, excluded by the fixed mean, and $-\sigma(\bar a)$. For long waves, the inactive and active PIN therefore relax at the rates $\delta$ and $\sigma(\bar a)$, and the third eigenvalue, $\mu_+(k)$, the root with $\mu_+(0)=0$, describes auxin.

Substituting $\mu_+=\mu_1k+\mu_2k^2+\mathcal O(k^3)$ and $\zeta=\iota\operatorname{Pe}p_*k+Ck^2+\mathcal O(k^3)$ into \eqref{eq:ring_P_dispersion} gives $\sigma\mu_1=-\iota(\sigma+\delta)\operatorname{Pe}p_*$ at $\mathcal O(k)$, and $\sigma\mu_2=-\mu_1^2-\iota\operatorname{Pe}p_*\mu_1-(\sigma+\delta)C$ at $\mathcal O(k^2)$. Since $\sigma+\delta=\gamma\operatorname{Pe}\bar a$, \eqref{eq:ring_P} gives $(\sigma+\delta)p_*=\sigma$, so $\mu_1=-\iota\operatorname{Pe}$. Since $(\sigma+\delta)C/\sigma=D_{\mathrm{QSSA}}(\bar a)$, $\mu_2=-D_{\mathrm{QSSA}}(\bar a)+\operatorname{Pe}^2a_c/(\sigma\bar a)=-D_{\mathrm{fin}}(\bar a)$, which gives the long-wave expansion \eqref{eq:ring_longwave}. By \eqref{eq:ring_Dfin},
\begin{equation}\label{eq:app_ring_Dsign}
    D_{\mathrm{fin}}(\bar a)
       =\frac{(\operatorname{Pe}+2)\gamma^2\bar a^2-\gamma\delta\bar a-2\delta}
              {2\gamma^2\bar a(\bar a-a_c)}.
\end{equation}
For $\bar a>a_c$, the denominator is positive. The numerator, a quadratic in $\bar a$, is negative at $\bar a=0$ and has one positive root, $a_{\mathrm{LW}}$ of \eqref{eq:ring_unstable_interval}. At $\bar a=a_c$, the numerator equals $2\delta(\delta/\operatorname{Pe}^2-1)$. Hence, $D_{\mathrm{fin}}(\bar a)<0$ exactly when $a_c<\bar a<a_{\mathrm{LW}}$, an interval that is nonempty precisely when $\operatorname{Pe}^2>\delta$.

It remains to find how short a growing mode can be, which decides whether one fits on a ring of $N$ cells. As $k$ increases, the eigenvalues vary continuously, so a mode can change from growing to decaying only at a wavenumber where the real part of an eigenvalue vanishes. There, the mode neither grows nor decays, and we call it neutral. Therefore, we look for neutral modes, $\mu=\iota\omega$ with $\omega$ real and $0<k\leq\pi$, and then ask on which side of them modes grow.

For $\mu=\iota\omega$, the real and imaginary parts of \eqref{eq:ring_P_dispersion} are two equations for $\omega$ and $k$. Writing $h$ for $h(k)$, the imaginary part gives $\omega=-(\sigma+\delta)\operatorname{Pe}p_*\sin k/(\sigma+Ch)$. Substituting this into the real part, using $\sin^2k=h(1-h/4)$, and dividing by $(\sigma+\delta)h/(\sigma+Ch)^2$ leaves one equation for $h$,
\begin{equation}\label{eq:ring_kc}
    G(h)\coloneqq C(\sigma+Ch)^2+\operatorname{Pe}^2p_*^2(Ch-\delta)(1-h/4)=0,
\end{equation}
so each neutral mode is a zero of $G$ in $0<h\leq4$. The coefficients of $h$ and $h^2$ in $G$, $2C^2\sigma+\operatorname{Pe}^2p_*^2(C+\delta/4)$ and $C(1+\operatorname{Pe}p_*)$, are positive, so $G$ increases strictly from $G(0)$ to $G(4)=C(\sigma+4C)^2>0$. Hence, $G$ has a zero in this range only if $G(0)<0$, and then exactly one. Since $G(0)=C\sigma^2-\delta\operatorname{Pe}^2p_*^2=\sigma^3D_{\mathrm{fin}}(\bar a)/(\sigma+\delta)$ has the sign of $D_{\mathrm{fin}}(\bar a)$, a neutral mode exists only when long waves grow. It is then unique, at $h=h_c$, that is, at the wavenumber $k_c=2\arcsin(\sqrt{h_c}/2)$.

The shortest mode, $k=\pi$, always decays: there, $\zeta=4C>0$, so the coefficients of \eqref{eq:ring_P_dispersion} are positive and both roots have negative real part. If $D_{\mathrm{fin}}(\bar a)\geq0$, there is no neutral mode, so every other mode decays as well. If $D_{\mathrm{fin}}(\bar a)<0$, long waves grow and the shortest mode decays, and the change can only happen at the neutral mode. Therefore, modes grow for $0<k<k_c$ and decay for $k_c<k\leq\pi$. The same holds for negative $k$, since $\mu(-k)=\overline{\mu(k)}$.

Finally, a ring of $N$ cells admits only the wavenumbers $2\pi n/N$, of which the smallest nonzero one is $2\pi/N$. Hence, the ring has a growing mode precisely when $2\pi/N<k_c$, that is, when $N>N_{\mathrm{crit}}=2\pi/k_c$. The fastest-growing wavelength $2\pi/k_{\max}$ in \cref{fig:ring_pulses}(e) is found by maximising $\operatorname{Re}\mu_+(k)$ over $0<k<k_c$.

\subsection{Stability under the QSSA}
\label{app:ring_qssa}

Finally, we show that (P$^\pm$) are linearly stable on every ring under the QSSA, as used in \cref{discussion}. Under the QSSA, the active PIN takes its quasi-steady value $p_i^+=J_i/(\kappa+J_i)$, so the term $\mu v_i$ drops from the PIN equation of \eqref{eq:dirichlet_linear_problem}, which becomes $(\sigma+\delta)v_i=\gamma(1-p_*)f_i$. Eliminating $v_i$, with $\gamma\operatorname{Pe}\bar a=\sigma+\delta$ and $(\sigma+\delta)p_*=\sigma$, gives $\sigma f_i=(\sigma+\delta)(ru_i-u_{i+1})$ and, hence, for modes proportional to $\exp(\iota ki+\mu\theta)$,
\begin{equation}\label{eq:app_ring_qssa}
    \mu_{\mathrm{QSSA}}(k)=-\frac{\sigma+\delta}{\sigma}\zeta(k)
       =-\iota\operatorname{Pe}\sin k-D_{\mathrm{QSSA}}(\bar a)h(k).
\end{equation}
Since $D_{\mathrm{QSSA}}(\bar a)>0$, every nonzero mode decays, on a ring of any size, and long waves have the diffusivity $D_{\mathrm{QSSA}}(\bar a)$ instead of $D_{\mathrm{fin}}(\bar a)$. Any linear instability of (P$^\pm$) therefore needs PIN lag.

\section{Slow evolution of a polarised profile on the ring}
\label{app:ring_slow}

On the timescale $\tau$, the leading-order equation \eqref{eq:outer_dms_polarised_a0} carries a profile around the ring without changing its shape. The correction $\epsilon a^{(1)}$ is initially small, but $a^{(1)}$ grows linearly in $\tau$ (\cref{sec:ring_linear}). Once $t=\epsilon\tau=\mathcal O(1)$, the correction becomes $\mathcal O(1)$, as large as $a^{(0)}$, and the expansion is no longer valid. We therefore need another slow time, $t$, to capture these changes, which leads to \eqref{eq:ring_slow}.

\subsection{Multiple-scales expansion}

We consider a rightward-polarised branch after the initial PIN-adjustment layer with $a^{(0)}$ above and bounded away from $a_c$. The leading-order flux is positive, so $p_i^-$ decays exponentially on the timescale $\theta$ and is absent from the algebraic outer expansion. As in \cref{sec:outer_dms_independent}, we apply the discrete method of multiple scales, with $x=\epsilon i$ and $\tau=t/\epsilon$. We treat $i$, $x$, $\tau$, and $t$ as independent variables and expand $a_i$, $p_i^+$, and $J_i$ in powers of $\epsilon$. At a fixed cell,
\begin{equation}\label{eq:app_slow_dt}
    \epsilon^2\frac{\mathrm d}{\mathrm dt}
       =\epsilon\partial_\tau+\epsilon^2\partial_t.
\end{equation}
Substituting \eqref{eq:outer_dms_shift} and \eqref{eq:app_slow_dt} into the auxin equation \eqref{eq:auxin_conservation1} and expanding in $\epsilon$, with the short-scale difference operator $(\mathcal Dq)_i=q_{i-1}-q_i$, we obtain
\begin{equation}\label{eq:app_slow_conservation}
\begin{aligned}
 \epsilon a_{i\tau}^{(0)}+\epsilon^2(a_{i\tau}^{(1)}+a_{it}^{(0)})
 =\mathcal DJ_i^{(0)}
 +\epsilon\big(\mathcal DJ_i^{(1)}-J_{i-1,x}^{(0)}\big) +\epsilon^2\big(\mathcal DJ_i^{(2)}-J_{i-1,x}^{(1)}
                  +\tfrac12J_{i-1,xx}^{(0)}\big)+\mathcal O(\epsilon^3).
\end{aligned}
\end{equation}
The slow time first enters at $\mathcal O(\epsilon^2)$, so the results of \cref{sec:outer_dms_independent} at the first two orders still hold, with $a^{(0)}$ and $a^{(1)}$ now also depending on $t$: $a_i^{(0)}=a^{(0)}$ and $a_i^{(1)}=a^{(1)}$ are independent of $i$, $J^{(0)}=\operatorname{Pe}(a^{(0)}-a_c)$, $a^{(0)}$ satisfies \eqref{eq:outer_dms_polarised_a0}, and $J^{(1)}$ is given by \eqref{eq:outer_dms_J1_decomposed}. At $\mathcal O(\epsilon^2)$, \eqref{eq:app_slow_conservation} becomes
\begin{equation}\label{eq:app_slow_order2}
    \mathcal DJ_i^{(2)}=a_\tau^{(1)}+a_t^{(0)}
                   +J_x^{(1)}-\tfrac12J_{xx}^{(0)}.
\end{equation}
Its right-hand side is independent of $i$, so \eqref{eq:app_outer_dms_average_condition} requires it to vanish, and \eqref{eq:outer_dms_J1_decomposed} then gives
\begin{equation}\label{eq:app_slow_hierarchy1}
    a_\tau^{(1)}+\operatorname{Pe}a_x^{(1)}
       =\partial_x\!\left[D_{\mathrm{QSSA}}(a^{(0)})a_x^{(0)}
                         +\Theta(a^{(0)})a_\tau^{(0)}\right]-a_t^{(0)},
\end{equation}
with $D_{\mathrm{QSSA}}$ and $\Theta$ as in \cref{sec:outer_dms_polarised_correction}. Without the term $-a_t^{(0)}$, \eqref{eq:app_slow_hierarchy1} is \eqref{eq:outer_dms_polarised_a1} with $\chi=1$. The slow time also enters the PIN equation at $\mathcal O(\epsilon^2)$, through $p_t^{+(0)}$, but this changes only $J_i^{(2)}$, which drops out of the solvability condition. As in \cref{sec:outer_dms_polarised_correction}, substituting $a_\tau^{(0)}=-\operatorname{Pe}a_x^{(0)}$ from \eqref{eq:outer_dms_polarised_a0} into the forcing gives
\begin{equation}\label{eq:app_slow_a1}
    a_\tau^{(1)}+\operatorname{Pe}a_x^{(1)}
       =\partial_x\big[D_{\mathrm{fin}}(a^{(0)})a_x^{(0)}\big]-a_t^{(0)},
    \qquad D_{\mathrm{fin}}=D_{\mathrm{QSSA}}-\operatorname{Pe}\Theta.
\end{equation}

\subsection{Slow evolution equation}

Set $z=x-\operatorname{Pe}\tau$, the co-moving coordinate of \cref{sec:ring_linear}, and define $\mathcal A$ and $\mathcal B$ in moving coordinates by
\begin{equation}\label{eq:app_slow_profile}
    a^{(0)}(x,\tau,t)=\mathcal A(z,t),\qquad
    a^{(1)}(x,\tau,t)=B(z,\tau,t).
\end{equation}
The first form is the general solution of \eqref{eq:outer_dms_polarised_a0}. For the second, the chain rule gives $a_\tau^{(1)}=B_\tau-\operatorname{Pe}B_z$ and $a_x^{(1)}=B_z$, where $B_\tau$ is taken with $z$ and $t$ fixed. The left-hand side of \eqref{eq:app_slow_a1} is therefore $B_\tau$. On the right-hand side, $\partial_x=\partial_z$ and $a_t^{(0)}=\mathcal A_t$, so \eqref{eq:app_slow_a1} becomes
\begin{equation}\label{eq:app_slow_resonant}
    B_\tau=\partial_z\big[D_{\mathrm{fin}}(\mathcal A)\mathcal A_z\big]-\mathcal A_t.
\end{equation}
The right-hand side is independent of $\tau$, so direct integration gives
\begin{equation}\label{eq:app_slow_secular_general}
    B(z,\tau,t)=B_0(z,t)+\tau\big(\partial_z\big[D_{\mathrm{fin}}(\mathcal A)\mathcal A_z\big]-\mathcal A_t\big).
\end{equation}
Unless the right-hand side of \eqref{eq:app_slow_resonant} vanishes, the correction $\epsilon B$ therefore becomes as large as the leading-order term $\mathcal A$ once $t=\epsilon\tau=\mathcal O(1)$. Removing this secular term requires
\begin{equation}\label{eq:app_slow_slow}
    \mathcal A_t=\partial_z\big[D_{\mathrm{fin}}(\mathcal A)\mathcal A_z\big].
\end{equation}
This is \eqref{eq:ring_slow}.

\section{No-flux boundaries}
\label{app:noflux}

As on the ring, we first ask when the unpolarised state (U) loses stability. On the ring, (U) gives way to uniform polarity at $a_c$, but between no-flux boundaries a uniform flux would drive auxin into a boundary. Linearising \eqref{eq:nd_system} about (U) shows that the onset instead moves by $\mathcal O(N^{-2})$ and becomes oscillatory (\cref{app:noflux_stability}). Near onset, the waves of \eqref{eq:noflux_L0} neither grow nor decay at leading order, and their growth over many reflections needs a second, slow time (\cref{app:noflux_onset_continuum}). Far above onset, a single large pulse travels between the boundaries, and its interior spans enough cells for a continuum description (\cref{app:noflux_bulk}). Finally, the boundary conditions of these continuum descriptions, and the reversal of the pulse, are set in the last few cells, where we keep the discrete model (\cref{app:noflux_endpoint}).

\subsection{Loss of stability of the unpolarised state}
\label{app:noflux_stability}

We ask when small perturbations of (U) first grow between no-flux boundaries. As on the ring, stability is decided by the auxin perturbation $u_i$ and the interfacial polarity $d_i=p_i^+-p_{i+1}^-$, which satisfy \eqref{eq:app_ring_U_linear} at linear order, now with zero flux at the boundaries, $j_0=j_N=0$. Hence, we look for standing waves with growth rate $\mu$ on the timescale $\theta$,
\begin{equation}\label{eq:app_noflux_modes}
    u_i=\hat u\cos\big[k_m(i-\tfrac12)\big]\mathrm e^{\mu\theta},\qquad
    d_i=\hat d\sin(k_m i)\mathrm e^{\mu\theta},
\end{equation}
where $k_m=m\pi/N$ with $m=1,\ldots,N-1$, and $\hat u$ and $\hat d$ are constants. Their flux is proportional to $\sin(k_mi)$, so it vanishes at both boundaries, and they span all perturbations that conserve the mean. Substituting \eqref{eq:app_noflux_modes} into \eqref{eq:app_ring_U_linear} gives the dispersion relation \eqref{eq:ring_U_dispersion} of the ring at $k=k_m$,
\begin{equation}\label{eq:noflux_dispersion}
    \mu^2+(h_m-\sigma)\mu+\delta h_m=0,\qquad h_m=4\sin^2(k_m/2),
\end{equation}
where $\sigma=\gamma\operatorname{Pe}(\bar a-a_c)$ is the net rate at which PIN feedback amplifies polarity, and $h_m$ is the rate at which diffusion smooths auxin. Both roots have negative real part when $\sigma<h_m$, so the standing wave decays, and positive real part when $\sigma>h_m$, so it grows.

Since $h_m$ increases with $m$, the longest wave, $m=1$, grows first, once $\sigma>h_1$, which gives the critical mean concentration \eqref{eq:noflux_stability_threshold}. At $\sigma=h_1$, the roots are $\mu=\pm\iota\sqrt{\delta h_1}$, so this wave oscillates, with period $2/\sqrt\delta+\mathcal O(N^{-2})$ on the timescale $\tau=\epsilon\theta$. Therefore, unlike on the ring, (U) does not lose stability to a uniform polarity, whose flux would not vanish at the boundaries, but to a standing wave, which needs slightly more auxin, by $\mathcal O(N^{-2})$, and oscillates as it grows.

\subsection{Waves near onset}
\label{app:noflux_onset_continuum}

Multiplying the two equations of \eqref{eq:noflux_L0} by $\gamma u$ and $\kappa M$, adding, and integrating shows that $\int_0^1(\gamma u^2+\kappa M^2)\,\mathrm dx$ is conserved, since the leading-order flux, $\kappa M$, vanishes at both boundaries. Therefore, the waves of \eqref{eq:noflux_L0} are neutral, and whether they grow is decided by $\mathcal O(\epsilon)$ corrections. These corrections change the amplitude only after $\mathcal O(\epsilon^{-1})$ reflections, so we need the slow time $t=\epsilon\tau$ as well as $\tau$. We ask whether small perturbations of (U) grow, so we use the discrete system linearised about (U), \eqref{eq:app_ring_U_linear}, and expand it for large $N$. Linearising neglects products of the perturbations, which are smaller than these corrections when the perturbations are much smaller than $\epsilon^2$.

We write $\bar a=a_c+\epsilon^2\Lambda$, as in \cref{sec:noflux_onset}, and set $u_i=u\big(\epsilon(i-\tfrac12)\big)$ and $d_i=M(\epsilon i)$, so that auxin sits at the cell centres, polarity at the interfaces, and the boundaries at $x=0$ and $x=1$. Each one-cell difference is then centred, so its expansion has no second-derivative term. As in \cref{sec:outer_dms_independent}, we treat $i$, $x$, $\tau$, and $t$ as independent variables, with $\partial_\theta=\epsilon\partial_\tau+\epsilon^2\partial_t$ at a fixed cell, and expand $u=u^{(0)}+\epsilon u^{(1)}+\cdots$ and $M=M^{(0)}+\epsilon M^{(1)}+\cdots$. As in \cref{app:critical_derivation}, the coefficients of the first two orders are independent of the short index $i$. At each of these orders, the auxin equation in \eqref{eq:app_ring_U_linear} shows that the flux $j_i$ is independent of $i$. Since $\gamma\operatorname{Pe}\bar a-\delta=\epsilon^2\gamma\operatorname{Pe}\Lambda$, the polarity equation reads $d_{i\theta}=\gamma(u_i-u_{i+1})+\epsilon^2\gamma\operatorname{Pe}\Lambda d_i$, which gives $u_{i+1}=u_i$. The flux $j_i=u_i-u_{i+1}+\operatorname{Pe}\bar a d_i$ then shows that $d_i$ is independent of $i$. The solvability condition \eqref{eq:app_outer_dms_average_condition} gives \eqref{eq:noflux_L0} at leading order, and
\begin{equation}\label{eq:app_noflux_wave_hierarchy}
\begin{aligned}
    u^{(1)}_\tau+\kappa M^{(1)}_x&=u^{(0)}_{xx}-u^{(0)}_t,\\
    M^{(1)}_\tau+\gamma u^{(1)}_x&=\gamma\operatorname{Pe}\Lambda M^{(0)}-M^{(0)}_t
\end{aligned}
\end{equation}
at the next order. Here, $u^{(0)}_{xx}$ comes from $u_i-u_{i+1}=-\epsilon u_x+\mathcal O(\epsilon^3)$ in the flux, and $\gamma\operatorname{Pe}\Lambda M^{(0)}$ from the last term of the polarity equation.

At the boundaries, the flux $j=\kappa M-\epsilon u_x+\mathcal O(\epsilon^2)$ vanishes at every order, since $j_0=j_N=0$ exactly in the linear problem. At leading order, this gives $M^{(0)}=0$, and the second equation of \eqref{eq:noflux_L0} then gives $u^{(0)}_x=0$. At the next order, zero flux gives $M^{(1)}=0$, and the second equation of \eqref{eq:app_noflux_wave_hierarchy} then gives $u^{(1)}_x=0$. To eliminate $M^{(1)}$, we subtract $\kappa\partial_x$ of the second equation of \eqref{eq:app_noflux_wave_hierarchy} from $\partial_\tau$ of the first. Using $\kappa M^{(0)}_x=-u^{(0)}_\tau$ from \eqref{eq:noflux_L0} and $\kappa\gamma=\delta$, this gives
\begin{equation}\label{eq:app_noflux_wave_solvability}
    (\partial_{\tau\tau}-\delta\partial_{xx})u^{(1)}
       =u^{(0)}_{xx\tau}+\gamma\operatorname{Pe}\Lambda u^{(0)}_\tau
                          -2u^{(0)}_{\tau t}.
\end{equation}
The standing waves of \cref{sec:noflux_onset} are $u^{(0)}=\operatorname{Re}[C_n(t)\mathrm e^{\iota n\pi\sqrt\delta\,\tau}]\cos(n\pi x)$, for $n=1,2,\ldots$. For each, the right-hand side of \eqref{eq:app_noflux_wave_solvability} is $\operatorname{Re}\{\iota n\pi\sqrt\delta\,[(\gamma\operatorname{Pe}\Lambda-n^2\pi^2)C_n-2C_n']\mathrm e^{\iota n\pi\sqrt\delta\,\tau}\}\cos(n\pi x)$. This forcing has the shape and frequency of a free wave of the left-hand side, with the same boundary conditions, so the response grows linearly in $\tau$ unless the coefficient of the forcing vanishes. Removing this secular term requires
\begin{equation}\label{eq:app_noflux_amplitude}
    C_n'=\tfrac12(\gamma\operatorname{Pe}\Lambda-n^2\pi^2)C_n.
\end{equation}
The first mode grows once $\Lambda>\pi^2/(\gamma\operatorname{Pe})$, which is \eqref{eq:noflux_stability_threshold} at leading order. The roots of \eqref{eq:noflux_dispersion} agree: for $m=n$ and $\sigma=\epsilon^2\gamma\operatorname{Pe}\Lambda$, they are $\mu=\pm\iota\epsilon n\pi\sqrt\delta+\tfrac12\epsilon^2(\gamma\operatorname{Pe}\Lambda-n^2\pi^2)+\mathcal O(\epsilon^3)$, which give the frequency of the standing wave on $\tau$ and the growth rate of \eqref{eq:app_noflux_amplitude} on $t$.

\subsection{Interior of a large pulse}
\label{app:noflux_bulk}

We derive \eqref{eq:noflux_bulk_leading} for the interior of a single rightward pulse away from the boundaries, where $A^{(0)}$ of \eqref{eq:noflux_bulk_scaling} is smooth and bounded away from zero. There, the flux is positive, so $p^-$ decays on the timescale $\theta$, and we set $p^-=0$. Auxin is large, so PIN is nearly saturated, and we write $a=A/\epsilon^{1/2}$ and $p^+=1-\epsilon^{1/2}\,q$, with $A=A^{(0)}+\epsilon^{1/2} A^{(1)}+\cdots$ and $q=q^{(0)}+\epsilon^{1/2} q^{(1)}+\cdots$. A one-cell shift changes $Z$ by $\epsilon^{1/2}$.

As in \cref{app:critical_derivation}, we first allow the coefficients to depend on the short index $i$. At leading order, the flux is $[(1+\operatorname{Pe})A_i^{(0)}-A_{i+1}^{(0)}]/\epsilon^{1/2}$, and \eqref{eq:auxin_conservation1} shows that this flux is independent of $i$. This recurrence for $A_i^{(0)}$ has the multiplier $1+\operatorname{Pe}>1$, so $A_i^{(0)}$ is independent of $i$, as any other solution grows exponentially in $i$. The same argument applies at the next order, so we may expand one-cell shifts in $Z$.

At a fixed cell, $\epsilon\partial_\tau a=\epsilon^{1/2} A_\tau-X_\tau A_Z$. The PIN equation and the flux become
\begin{equation}\label{eq:app_noflux_core_balance}
\begin{aligned}
    \epsilon\partial_\tau p^+ &=\epsilon X_\tau q_Z-\epsilon^{3/2}q_\tau =\gamma J\epsilon^{1/2}\,q-\delta(1-\epsilon^{1/2}\,q),\\
    J&=\frac{\operatorname{Pe}}{\epsilon^{1/2}}A-A_Z-\operatorname{Pe}Aq -\frac{\epsilon^{1/2}}2 A_{ZZ}+\mathcal O(\epsilon).
\end{aligned}
\end{equation}
At leading order, the PIN balance is $\gamma\operatorname{Pe}A^{(0)}q^{(0)}=\delta$, giving $q^{(0)}=a_c/A^{(0)}$. In \eqref{eq:auxin_conservation1}, expanding $J(Z-\epsilon^{1/2})-J(Z)$ gives
\begin{equation}
    \epsilon^{1/2} A_\tau-X_\tau A_Z
       =-\operatorname{Pe}A_Z
          +\epsilon^{1/2}\big[D_\infty A_{ZZ}+\operatorname{Pe}(Aq)_Z\big]
          +\mathcal O(\epsilon).
\end{equation}
At leading order, a nonconstant interior requires $X_\tau=\operatorname{Pe}$. At $\mathcal O(\epsilon^{1/2})$, the terms in $A^{(1)}_Z$ then cancel, and $(A^{(0)}q^{(0)})_Z=0$, since $A^{(0)}q^{(0)}=a_c$. Hence,
\begin{equation}\label{eq:app_noflux_core_heat}
    A^{(0)}_\tau=D_\infty A^{(0)}_{ZZ},
\end{equation}
which, with $X_\tau=\operatorname{Pe}$, is \eqref{eq:noflux_bulk_leading}. The PIN time derivative enters \eqref{eq:app_noflux_core_balance} only at $\mathcal O(\epsilon)$, so PIN lag does not affect \eqref{eq:app_noflux_core_heat}.

\subsection{Boundary conditions and pulse reflection}
\label{app:noflux_endpoint}

The continuum descriptions of \cref{sec:noflux} hold away from the boundaries, and their boundary conditions are set in the last few cells. There, we keep the discrete model \eqref{eq:nd_system} and match it to each continuum regime in turn. Without loss of generality, we consider the right boundary, where $J_N=0$. Summing \eqref{eq:auxin_conservation1} over the $K+1$ cells nearest to it gives
\begin{equation}\label{eq:noflux_wall_storage}
    \frac{\mathrm d}{\mathrm d\theta}\sum_{i=N-K}^{N}a_i=J_{N-K-1},
\end{equation}
so the auxin stored in these cells changes at the rate of the flux entering them. In each regime, we compare the two sides of \eqref{eq:noflux_wall_storage} for $K=\mathcal O(1)$.

We first take auxin below the auxin threshold $a_c$ near the boundary, with $a_c-a$ bounded away from zero, and use time $t$. The left-hand side of \eqref{eq:noflux_wall_storage} is then $\mathcal O(\epsilon^2)$, so the flux in the last few cells is $\mathcal O(\epsilon^2)$, and so is PIN, by the PIN equations of \eqref{eq:nd_system}. Expanding $a_i=a_i^{(0)}+\epsilon a_i^{(1)}+\cdots$ in these cells, \eqref{eq:nd_flux} gives $a_{i+1}^{(0)}=a_i^{(0)}$ and $a_{i+1}^{(1)}=a_i^{(1)}$. With $x=\epsilon i$, the unpolarised outer solution $a^{(0)}+\epsilon a^{(1)}+\cdots$, where $a^{(0)}$ satisfies \eqref{eq:outer_dms_unpolarised_PDE}, gives $a_i\sim a^{(0)}(1,t)+\epsilon[a^{(1)}(1,t)-(N-i)a^{(0)}_x(1,t)]$ for $1\ll N-i\ll\epsilon^{-1}$. Therefore, matching requires $a^{(0)}_x(1,t)=0$, and leaves the auxin concentration at the boundary free.

We next take the onset scaling of \cref{sec:noflux_onset}, in which auxin varies by $\mathcal O(\epsilon^2)$ on the timescale $\tau=\epsilon\theta$. The stored auxin, on the left-hand side of \eqref{eq:noflux_wall_storage}, then changes at a rate of $\mathcal O(\epsilon^3)$, whereas the flux on the right-hand side is $\epsilon^2\kappa M$ at leading order. Storage is too slow to balance this flux, so the flux must vanish at the boundary, which gives $M=0$. The same argument applies to the near-critical region of \cref{sec:outer_mesoscopic_inner}, where auxin varies by $\mathcal O(\epsilon^{1/2})$ on the timescale $\tilde\tau=\epsilon^{1/2}\theta$: the stored auxin changes at a rate of $\mathcal O(\epsilon)$, whereas the flux is $\epsilon^{1/2}\kappa M$ at leading order. In both cases, the auxin concentration at the boundary is left free. The condition $M=0$ is the only one needed, since \eqref{eq:noflux_L0} and \eqref{eq:critical_pde_fixed_frame} each have one incoming characteristic at each boundary. With $M=0$, the polarity equations of these two systems give a zero auxin gradient at the boundary, so the zero gradient is not a second condition.

Finally, we take a polarised pulse arriving at the boundary. If the last few cells were quasi-steady, the left-hand side of \eqref{eq:noflux_wall_storage} would vanish, and so would the flux entering them, which therefore could not match a nonzero incident flux. For $\mathcal O(1)$ concentrations near the boundary, \eqref{eq:noflux_wall_storage} balances an $\mathcal O(1)$ flux on the timescale $\theta$, on which PIN also evolves. PIN in these cells therefore depends on the past flux and on the free PIN, so it cannot be eliminated quasi-steadily. For the incident pulse, \eqref{eq:outer_dms_polarised_a0} has an outgoing characteristic at this boundary, so it takes no condition there. The reflected pulse needs data at the boundary, which are set by the discrete dynamics there rather than by a boundary condition on the continuum equations.

The last two cells show how the boundary reverses the flux. By \eqref{eq:noflux_wall_storage} with $K=0$, the incoming flux $J_{N-1}$ accumulates auxin in the boundary cell. Since $J_N=0$, the PIN equations of this cell become
\begin{equation}\label{eq:noflux_wall_pin}
    p_{N\theta}^+=-\delta p_N^+,\qquad
    p_{N\theta}^-=\gamma[-J_{N-1}]_+(1-p_N^+-p_N^-)-\delta p_N^-,
\end{equation}
so PIN facing the boundary decays, and PIN facing inwards is recruited only once $J_{N-1}<0$. The flux $J_{N-1}=(1+\operatorname{Pe}p_{N-1}^+)a_{N-1}-(1+\operatorname{Pe}p_N^-)a_N$ decreases as the stored auxin $a_N$ rises. Once $J_{N-1}<0$, \eqref{eq:noflux_wall_pin} recruits $p_N^-$, which decreases $J_{N-1}$ further and reinforces the return flow.

\end{document}